\documentclass[pdflatex,sn-basic]{sn-jnl}

\renewcommand{\addressfont}{\normalfont\fontsize{10}{12}\selectfont\titraggedcenter}

\usepackage[T1]{fontenc}
\usepackage[utf8]{inputenc}
\usepackage{microtype}

\usepackage{amsmath,amssymb,amsfonts,amsthm,mathtools}
\usepackage{braket}

\usepackage{graphicx}
\usepackage{booktabs}
\usepackage{needspace}
\usepackage{multirow}
\usepackage{adjustbox}
\usepackage{array}
\usepackage{xcolor}

\usepackage{tikz}
\usetikzlibrary{quantikz2}

\usepackage{pgfplots}
\usepackage{pgfplotstable}
\pgfplotsset{compat=1.18}
\usepgfplotslibrary{groupplots}
\usetikzlibrary{calc}

\usepackage{xurl}
\hypersetup{
    pdftitle={Learning Fermion-to-Qubit Mappings with Stochastic Invertible Circuits},
    pdfauthor={Thilo R. M\"uller, Patrick McClure, Sergii Strelchuk}
}

\theoremstyle{thmstylethree}
\newtheorem{definition}{Definition}[section]

\newtheorem{remark}{Remark}[section]
\newtheorem{proposition}{Proposition}[section]
\newtheorem{lemma}{Lemma}[section]

\renewcommand{\vec}{\mathbf}

\newcommand{\Ftwo}{\mathbb{F}_2}
\newcommand{\GL}{\mathrm{GL}}

\newcommand{\CNOT}{\operatorname{CNOT}}

\newcommand{\stdval}[1]{{\footnotesize$\pm#1$}}

\begin{document}

\title[Learning Fermion-to-Qubit Mappings]{Learning Fermion-to-Qubit Mappings\\with Stochastic Invertible Circuits}

\author[1,2]{\fnm{Thilo R.} \sur{M\"uller}}
\author[3]{\fnm{Patrick} \sur{McClure}}
\author*[1]{\fnm{Sergii} \sur{Strelchuk}}

\affil[1]{\orgdiv{Department of Computer Science}, \orgname{University of Oxford},
    \orgaddress{\city{Oxford} \postcode{OX1 3QG}, \country{UK}}}
\affil[2]{\orgdiv{Department of Computer Science, CIT}, \orgname{Technical University of Munich},
    \orgaddress{\city{Garching}, \country{Germany}}}
\affil[3]{\orgdiv{Department of Computer Science}, \orgname{Naval Postgraduate School},
    \orgaddress{\city{Monterey}, \state{CA} \postcode{93943}, \country{USA}}}

\abstract{The choice of fermion-to-qubit mapping can substantially affect the resources required to simulate a fermionic Hamiltonian on a quantum computer. We formulate mapping design as a discrete learning problem in which the encoding is tailored to the Hamiltonian and the connectivity of the target device. Starting from a reference encoding, we learn a probability distribution over finite-depth controlled-NOT (CNOT) circuits. Every sampled circuit defines an exact mapping and preserves the computational-basis representation of occupation-number states. Unbiased stochastic gradient estimation allows us to optimize non-differentiable mapping objectives, while bit-parallel propagation of Pauli operators enables efficient evaluation of large batches of candidate mappings.

We benchmark the approach on two-dimensional Fermi--Hubbard systems with up to 1,250 fermionic modes and molecular Hamiltonians containing up to 183,029 Pauli terms. The learned mappings reduce mean Pauli weight by 1.6--9.5\% across all investigated Hubbard lattice sizes and improve upon the best available reference mapping for six of seven molecules in each of two basis sets. Optimizing a connectivity-aware routing objective reduces compiled CNOT counts by 9.3--20.6\% across the four Hubbard circuit benchmarks on grid and heavy-hex layouts. The corresponding changes in two-qubit depth depend on the hardware topology. These results demonstrate that gradient-based learning over exact discrete encodings can adapt fermion-to-qubit mappings to both Hamiltonian structure and downstream circuit requirements.}

\maketitle
\begingroup
\renewcommand{\thefootnote}{\fnsymbol{footnote}}
\footnotetext[1]{Corresponding author:
  \href{mailto:sergii.strelchuk@cs.ox.ac.uk}
  {sergii.strelchuk@cs.ox.ac.uk}}
\endgroup
\begingroup
\small
\bmhead*{Author contributions}
All authors contributed to the study's conception and design. T.R.M.\ developed the stochastic invertible-circuit parameterization and ARM-based optimization framework, implemented the software and benchmark pipelines, ran the simulations, analyzed the results, and prepared the figures and tables. P.M.\ initially suggested and contributed to the development of invertible discrete representations, stochastic gradient estimation, optimization diagnostics, and auxiliary-register extensions and advised on the manuscript's framing and presentation. S.S.\ conceived and supervised the project, coordinated the collaboration, and guided the quantum-information formulation of the fermion-to-qubit mappings. T.R.M.\ drafted the initial manuscript, with contributions from P.M. and S.S. All authors critically reviewed, revised, and approved the final manuscript.

\bmhead*{Acknowledgments}
The opinions and views expressed are those of the authors alone and do not necessarily represent those of the U.S. Government, U.S. Department of War or its components, to include the Department of the Navy or the Naval Postgraduate School.
\par
\endgroup
\clearpage
    
\section{Introduction}
\label{sec:introduction}

The same fermionic Hamiltonian can be encoded on qubits in many ways. Although these encodings describe the same physical system, the resources required to simulate its dynamics can differ substantially. The choice of mapping determines how occupation and parity information are distributed among the qubits and hence the support of each Pauli term in the mapped Hamiltonian. The Jordan--Wigner transformation stores occupations directly and represents fermionic parity through strings of Pauli $Z$-operators \citep{Jordan_Wigner_1928}. The Bravyi--Kitaev transformation distributes this information hierarchically, reducing the asymptotic support of individual fermionic operators \citep{BravyiKitaev2002,Seeley_2012}. Ternary-tree constructions attain the optimal asymptotic average Majorana weight in the one-to-one setting \citep{Jiang2020TernaryTree}, while other encodings exploit geometric structure or auxiliary degrees of freedom to obtain spatially local representations for particular interaction graphs \citep{Derby_Klassen_2021,Jafarizadeh_2025}. In this work, we investigate how to learn a mapping adapted to a given Hamiltonian and the connectivity of a target device.

Even for a fixed Hamiltonian, the preferred mapping can depend on the task. In a variational calculation for LiH, an encoding tailored to the dominant electronic excitations reached chemical accuracy with four entangling layers, compared with eight under Jordan--Wigner \citep{ParellaDilme2024Entanglement}. In a separate LiH calculation assuming all-to-all connectivity, optimizing the mapping for a fixed ADAPT-VQE ansatz reduced the controlled-NOT (CNOT) count from 154 to 40 \citep{Treespilation2026}. For the same molecule, uniformly sampled local Pauli measurements gave a smaller single-shot variance in the energy estimate under Bravyi--Kitaev than under Jordan--Wigner, whereas optimizing the sampling probabilities reversed this ordering \citep{Hadfield2022Shadows}. For water in the STO-3G basis, a Hamiltonian-adapted ternary tree reduced the CNOT count of a compiled time-evolution circuit from 4620 under Jordan--Wigner to 3083 \citep{HATT}. Optimizing the labeling of a fixed tree for water reduced the depth of compiled qDRIFT circuits by $26.5\%$ on average across the starting encodings \citep{WilliamsDeLaBastida2026Depth}. In a trapped-ion experiment on the spinless Fermi--Hubbard model, a compact encoding with corner-hopping compilation used more two-qubit gates than Jordan--Wigner on a $4\times4$ lattice but fewer on a $6\times6$ lattice \citep{Nigmatullin2025Breakeven}.

This dependence on the problem and objective has motivated several approaches to automated mapping design. Within a fixed mapping family, one can reduce the Pauli weight of the mapped Hamiltonian by optimizing the mode enumeration, either through specialized enumeration schemes or by solving a quadratic assignment problem \citep{Chiew2023_algorithmic_enumeration,Chiew_2025_QAP}. The structure of a ternary tree can also be adapted to the connectivity of the target device, as in Bonsai \citep{Bonsai}, or to the Hamiltonian, as in the Hamiltonian-Adaptive Ternary Tree (HATT) mapping \citep{HATT}. Treespilation optimizes over product-preserving tree mappings using both structural and circuit-dependent objectives \citep{Treespilation2026}. A broader search space is obtained by applying a Clifford circuit to a reference encoding. The gates in this circuit can be chosen by simulated annealing to minimize the Pauli weight of the mapped Hamiltonian \citep{Yu_2025_Clifford_Heuristic}. Randomized Subsystem Descent repeatedly optimizes the mapping on selected subsets of qubits and incorporates the resulting improvements into the global mapping \citep{RandomizedSubsystemDescent2026}.

The distinction between optimizing Pauli weight and optimizing the cost of time evolution becomes particularly relevant on devices with restricted connectivity. Consider, for example, the two Pauli operators of weight four on the same $5\times5$ grid in Fig.~\ref{fig:compact_vs_dispersed}. With the synthesis procedure used here, a rotation generated by the operator with compact support uses six CNOTs, whereas the corresponding rotation for the dispersed support uses 26. Since the final support depends on the combined action of the gates in the mapping circuit, it is natural to evaluate the cost only after all selected gates have been applied. This raises the question of how to learn a mapping by gradient-based optimization when the gate choices are discrete and the objective need not be differentiable.

We formulate the search as a discrete learning problem. Any one-to-one fermion--to--qubit mapping can be expressed as a unitary transformation of a fixed one-to-one reference encoding \citep{Yu_2025_Clifford_Heuristic}. We restrict this transformation to a finite-depth CNOT circuit and associate a trainable probability with each gate in a prescribed schedule. Sampling the gate choices independently induces a distribution over complete candidate mappings. Every sampled circuit defines an exact invertible transformation and permutes computational-basis states. With the Jordan--Wigner reference used throughout our benchmarks, occupation-number states can therefore be prepared directly as computational-basis states without an additional entangling circuit. Although the gate choices are binary, the expected mapping cost is differentiable with respect to the parameters of the sampling distribution. We use the Augment-REINFORCE-Merge (ARM) estimator to obtain unbiased stochastic gradients of this expectation \citep{Yin2019arm}. We learn the distribution separately for each Hamiltonian and objective and return the lowest-cost mapping encountered during the optimization.

Evaluating complete candidate mappings repeatedly can be costly for Hamiltonians containing large numbers of Pauli terms. We therefore store the Pauli operators in a bit-packed representation and propagate them through the sampled CNOT circuits using bitwise operations. Our implementation on graphics processing units (GPUs) exploits parallelism across sampled circuits, independent CNOT operations, and packed Hamiltonian words. Since the objective enters the gradient estimator only through the cost of each sampled mapping, the same optimization procedure can be used to minimize the mean, coefficient-weighted mean, or maximum Pauli weight. For the hardware-aware benchmarks, we construct a minimum spanning tree on the support of each Pauli operator, using shortest-path distances on the target coupling graph as edge weights. We minimize the resulting routing cost as a surrogate for the number of entangling gates required to implement the corresponding Pauli rotations. We assess how reductions in this surrogate translate into changes in CNOT count and two-qubit depth by compiling a fixed first-order Trotter step on grid and heavy-hex layouts.

We benchmark the approach on two-dimensional Fermi--Hubbard lattices with up to $1250$ fermionic modes and on molecular Hamiltonians containing up to $183\,029$ Pauli terms. For each instance and metric, we compare the learned mapping with the best available reference mapping. The reduction in mean Pauli weight ranges from $1.6\%$ to $9.5\%$ across the five Hubbard lattice sizes. We also obtain a lower mean Pauli weight for six of seven molecules in each of two basis sets. On the $5\times5$ and $10\times10$ Hubbard lattices, minimizing the routing cost reduces the compiled CNOT count by $9.3\%$ to $20.6\%$ across the four combinations of lattice size and hardware topology. The effect on two-qubit depth, however, depends on the layout. For the $10\times10$ lattice, the two-qubit depth increases by $26.6\%$ relative to Jordan--Wigner on the grid and decreases by $25.4\%$ relative to the heterogeneous Bonsai mapping on the heavy-hex layout. Thus, a mapping that reduces the number of entangling gates can still increase the depth of the compiled circuit.

Sections~\ref{sec:linear_encodings}--\ref{sec:stochastic_optimization} describe the mapping family, the optimization objectives, their parallel evaluation, and the stochastic optimization procedure. Sections~\ref{sec:experimental_protocol} and~\ref{sec:results} present the experimental protocol and numerical results, followed by the discussion and conclusions in Sections~\ref{sec:discussion} and~\ref{sec:conclusion}.

\section{Mapping Formulation and Linear Reversible Transformations}
\label{sec:linear_encodings}

\subsection{Fermionic Hamiltonians and Reference Encodings}
\label{subsec:reference_encoding}

We consider a system of $N$ fermionic modes and write $[N]=\{1,\ldots,N\}$. The creation and annihilation operators $a_i^\dagger$ and $a_i$ satisfy the canonical anticommutation relations (CAR)
\begin{equation}
    \{a_i,a_j^\dagger\}
    =
    \delta_{ij}I,
    \qquad
    \{a_i,a_j\}
    =
    \{a_i^\dagger,a_j^\dagger\}
    =
    0,
\label{eq:car}
\end{equation}
where $\{A,B\} = AB + BA$ denotes the anticommutator. The occupation-number states
\begin{equation}
    \ket{\vec{f}}_{\mathrm{f}}
    =
    \ket{f_1, \ldots, f_N}_{\mathrm{f}},
    \qquad
    \vec{f} \in \Ftwo^N,
\end{equation}
form an orthonormal basis of the fermionic Fock space $\mathcal H_{\mathrm{f}}$, with $f_i \in \{0,1\}$ specifying the occupation of mode $i$.

We focus on Hermitian, number-conserving fermionic Hamiltonians with one- and two-body terms,
\begin{equation}
    H_{\mathrm f}
    =
    \sum_{i,j=1}^{N} h^{(1)}_{ij} a_i^\dagger a_j
    +
    \sum_{i,j,k,l=1}^{N}
    h^{(2)}_{ijkl}
    a_i^\dagger a_j^\dagger a_k a_l,
    \qquad
    H_{\mathrm f}=H_{\mathrm f}^\dagger,
\label{eq:number_conserving_hamiltonian}
\end{equation}
where convention-dependent numerical prefactors are absorbed into the coefficients $h^{(1)}_{ij}$ and $h^{(2)}_{ijkl}$. This class includes the molecular electronic-structure and lattice Hamiltonians considered in this work.

The Hilbert space of $N$ qubits is
\begin{equation}
    \mathcal{H}_{\mathrm{q}}
    =
    (\mathbb{C}^2)^{\otimes N},
\end{equation}
with computational-basis states
\begin{equation}
    \ket{\vec{q}}_{\mathrm{q}}
    =
    \ket{q_1, \ldots, q_N}_{\mathrm{q}},
    \qquad
    \vec{q} \in \Ftwo^N.
\end{equation}
Although $\mathcal{H}_{\mathrm{f}}$ and $\mathcal{H}_{\mathrm{q}}$ both have dimension $2^N$, their natural operator structures differ. A fermion--to--qubit mapping specifies how fermionic states, and consequently fermionic operators, are represented in the qubit Hilbert space.

\begin{definition}[One-to-one fermion--to--qubit mapping]
A one-to-one fermion--to--qubit mapping is a unitary isomorphism
\begin{equation}
    \phi: \mathcal{H}_{\mathrm{f}} \longrightarrow \mathcal{H}_{\mathrm{q}}
\end{equation}
satisfying
\begin{equation}
    \phi^\dagger\phi
    =I_{\mathcal H_{\mathrm f}},
    \qquad
    \phi\phi^\dagger
    =I_{\mathcal H_{\mathrm q}}.
\end{equation}
\end{definition}

Let $\mathcal{B}(\mathcal{H})$ denote the space of linear operators on a Hilbert space $\mathcal{H}$. An encoding $\phi$ induces the qubit representation
\begin{equation}
    \Phi_\phi(O)
    =
    \phi O \phi^\dagger,
    \qquad
    O \in \mathcal{B}(\mathcal{H}_{\mathrm{f}}).
\label{eq:induced_operator_map}
\end{equation}
In particular, we fix a reference encoding $\phi_{\mathrm{ref}}$ and write
\begin{equation}
    \Phi_{\mathrm{ref}}(O)
    =
    \phi_{\mathrm{ref}} O \phi_{\mathrm{ref}}^\dagger.
\label{eq:reference_operator_map}
\end{equation}
Applying the reference encoding to the target Hamiltonian gives
\begin{equation}
    H_{\mathrm{ref}}
    :=
    \Phi_{\mathrm{ref}} (H_{\mathrm{f}})
    =
    \sum_{\mu=1}^{T} \alpha_\mu P_\mu,
\label{eq:reference_pauli_hamiltonian}
\end{equation}
where the $P_\mu$ are distinct elements of the canonical Hermitian Pauli basis
\begin{equation}
    \widehat{\mathcal{P}}_N
    =
    \{I,X,Y,Z\}^{\otimes N},
\end{equation}
and $\alpha_\mu \in \mathbb{R} \setminus \{0\}$. For $A \in \{X,Y,Z\}$, we write $A_j$ for the corresponding Pauli operator acting on qubit $j$ and as the identity on all other qubits, i.e.,
\begin{equation}
    A_j
    :=
    I^{\otimes(j-1)}
    \otimes A
    \otimes I^{\otimes(N-j)}.
\end{equation}
We choose the reference encoding such that the fermionic vacuum is represented by the all-zero computational-basis state,
\begin{equation}
    \phi_{\mathrm{ref}}\ket{\vec{0}}_{\mathrm{f}}
    =
    \ket{\vec{0}}_{\mathrm{q}}.
\label{eq:reference_vacuum}
\end{equation}

For efficient propagation of Pauli operators, we use a binary representation of their $X$- and $Z$-components \citep{DehaeneDeMoor2003,AaronsonGottesman2004}. For $\vec{x}, \vec{z} \in \Ftwo^N$, define the integer overlap
\begin{equation}
    \langle \vec{x}, \vec{z} \rangle_{\mathbb{Z}}
    :=
    \sum_{j=1}^{N}x_j z_j
\end{equation}
and the corresponding canonical Hermitian Pauli
\begin{equation}
    \widehat P(\vec{x}, \vec{z})
    =
    i^{\langle \vec{x}, \vec{z} \rangle_{\mathbb{Z}}}
    X^{\vec{x}} Z^{\vec{z}},
\label{eq:canonical_binary_pauli}
\end{equation}
where
\begin{equation}
    X^{\vec{x}}
    :=
    \prod_{j=1}^{N} X_j^{x_j}
    =
    \bigotimes_{j=1}^{N} X^{x_j},
    \qquad
    Z^{\vec{z}}
    :=
    \prod_{j=1}^{N} Z_j^{z_j}
    =
    \bigotimes_{j=1}^{N} Z^{z_j}.
\label{eq:binary_pauli_products}
\end{equation}
The pair $(\vec{x}, \vec{z})$ uniquely specifies an element of $\widehat{\mathcal{P}}_N$. To additionally track the sign generated under Clifford conjugation, we define
\begin{equation}
    P(r, \vec{x}, \vec{z})
    =
    (-1)^r \widehat{P}(\vec{x}, \vec{z}),
    \qquad
    r \in \Ftwo.
\label{eq:signed_pauli_convention}
\end{equation}
The Pauli terms of $H_{\mathrm{ref}}$ are initialized with $r_\mu = 0$, with their signs carried by the real coefficients $\alpha_\mu$.

For completeness, the $N$-qubit Pauli group is
\begin{equation}
    \mathcal P_N
    =
    \left\{
    i^\kappa X^{\vec{ x}} Z^{\vec{z}}
    :
    \kappa \in \mathbb{Z}_4,\;
    \vec{x}, \vec{z} \in \Ftwo^N
    \right\}.
\label{eq:pauli_group_definition}
\end{equation}

\subsection{Relative Unitary Representation}
\label{subsec:relative_unitary}

Having fixed a reference mapping $\phi_{\mathrm{ref}}$, every other one-to-one fermion--to--qubit mapping can be described by a unitary transformation acting on the qubit representation \citep{Yu_2025_Clifford_Heuristic}.

\begin{proposition}[Relative unitary representation]
\label{prop:relative_unitary_form}
Let $\phi_{\mathrm{ref}}$ and $\phi$ be one-to-one fermion--to--qubit mappings. Then
\begin{equation}
    U
    :=
    \phi \phi_{\mathrm{ref}}^\dagger
\label{eq:relative_unitary_definition}
\end{equation}
is a unitary operator on $\mathcal{H}_{\mathrm{q}}$, and
\begin{equation}
    \phi
    =
    U \phi_{\mathrm{ref}}.
\label{eq:relative_unitary_encoding}
\end{equation}
The corresponding operator representations satisfy
\begin{equation}
    \Phi_\phi(O)
    =
    U \Phi_{\mathrm{ref}}(O) U^\dagger
\label{eq:relative_unitary_operator_map}
\end{equation}
for every $O \in \mathcal{B}(\mathcal{H}_{\mathrm{f}})$. Conversely, for every unitary $U$ on $\mathcal H_{\mathrm q}$, the composition $U \phi_{\mathrm{ref}}$ defines a one-to-one fermion--to--qubit mapping.
\end{proposition}

\begin{proof}
Since $\phi$ and $\phi_{\mathrm{ref}}$ are unitary,
\begin{equation}
    U U^\dagger
    =
    \phi \phi_{\mathrm{ref}}^\dagger
    \phi_{\mathrm{ref}} \phi^\dagger
    =
    I_{\mathcal{H}_{\mathrm{q}}},
    \qquad
    U^\dagger U
    =
    I_{\mathcal{H}_{\mathrm{q}}}.
\end{equation}
Equation~\eqref{eq:relative_unitary_encoding} follows directly from the definition of $U$, and
\begin{equation}
    \Phi_\phi(O)
    =
    \phi O\phi^\dagger
    =
    U \phi_{\mathrm{ref}} O\phi_{\mathrm{ref}}^\dagger U^\dagger
    =
    U \Phi_{\mathrm{ref}}(O) U^\dagger.
\end{equation}
Conversely, the composition of two unitary maps is unitary, so $U \phi_{\mathrm{ref}}$ is again a one-to-one encoding.
\end{proof}

The induced operator map is therefore a unital $*$-algebra isomorphism. In particular,
\begin{equation}
    \Phi_\phi(O_1 O_2)
    =
    \Phi_\phi(O_1) \Phi_\phi(O_2),
    \qquad
    \Phi_\phi(O^\dagger)
    =
    \Phi_\phi(O)^\dagger,
    \qquad
    \Phi_\phi(I_{\mathcal{H}_{\mathrm{f}}})
    =
    I_{\mathcal H_{\mathrm q}}.
\label{eq:operator_algebra_preservation}
\end{equation}
Consequently, algebraic relations such as the CAR are preserved under the mapping, and corresponding fermionic and qubit operators have the same spectrum and matrix elements under the mapped states.

\subsection{Efficient Pauli Extraction and Clifford Transformations}
\label{subsec:efficient_pauli_extraction}

The relative-unitary representation characterizes which transformations define valid one-to-one mappings, but does not by itself guarantee that the resulting qubit operators remain efficiently representable. In general, conjugating a single Pauli operator by an arbitrary unitary can produce an expansion containing exponentially many Pauli terms. This distinction is important for mapping optimization because the optimization objectives, which are computed from the Pauli operator representation of the transformed Hamiltonian, are repeatedly evaluated. Therefore, the action of the relative unitary on its Pauli representation must remain classically tractable.

Let $\mathcal{O} \subseteq \mathcal{B}(\mathcal{H}_{\mathrm{f}})$ denote a class of fermionic operators admitting classical descriptions of size polynomial in $N$.

\begin{definition}[Efficient Pauli extraction]
An efficiently describable mapping $\phi$ admits efficient Pauli extraction on $\mathcal{O}$ if, for every $O \in \mathcal{O}$, the nonzero coefficients in the expansion
\begin{equation}
    \Phi_\phi(O)
    =
    \sum_{P \in \widehat{\mathcal{P}}_N}
    \beta_P P
\end{equation}
can be explicitly computed in classical time polynomial in $N$ from the classical descriptions of $O$ and $\phi$.
\end{definition}

The relative-unitary form gives a simple sufficient condition for this property. Suppose that the reference representation can be extracted efficiently as
\begin{equation}
    \Phi_{\mathrm{ref}}(O)
    =
    \sum_{j=1}^{T(O)}
    \alpha_j P_j,
\label{eq:reference_extraction}
\end{equation}
with $T(O)$ polynomial in $N$. For $\phi = U \phi_{\mathrm{ref}}$,
\begin{equation}
    \Phi_\phi(O)
    =
    \sum_{j=1}^{T(O)}
    \alpha_j
    U P_j U^\dagger.
\label{eq:relative_pauli_extraction}
\end{equation}
Hence, if the Pauli expansion of each $U P_j U^\dagger$ can itself be computed in polynomial time and contains at most polynomially many terms, then $\phi$ admits efficient Pauli extraction on $\mathcal{O}$. This is a sufficient rather than necessary condition, but it provides a direct criterion for selecting tractable relative transformations.

Clifford transformations provide a particularly strong realization of this criterion because they map each Pauli operator to a single Pauli operator up to phase. Recall that an $N$-qubit unitary $C$ is Clifford if it normalizes the Pauli group,
\begin{equation}
    C \mathcal{P}_N C^\dagger
    =
    \mathcal{P}_N.
\label{eq:clifford_definition}
\end{equation}
Equivalently, $C P C^\dagger \in \mathcal{P}_N$ for every $P \in \mathcal{P}_N$. Clifford conjugation admits an efficient binary symplectic representation \citep{DehaeneDeMoor2003,AaronsonGottesman2004} and has also been used as the transformation space for fermion--to--qubit mapping optimization \citep{Yu_2025_Clifford_Heuristic}.

\begin{proposition}[Exact preservation of Pauli sparsity]
\label{prop:pauli_sparsity_preservation}
Let
\begin{equation}
    H
    =
    \sum_{\mu=1}^{T}
    \alpha_\mu P_\mu,
    \qquad
    P_\mu \in \widehat{\mathcal{P}}_N,
\end{equation}
be a Pauli expansion with distinct $P_\mu$ and nonzero real coefficients $\alpha_\mu$. For every Clifford unitary $C$,
\begin{equation}
    C H C^\dagger
    =
    \sum_{\mu=1}^{T}
    s_\mu \alpha_\mu P_\mu',
    \qquad
    s_\mu \in \{-1,1\},
    \qquad
    P_\mu' \in \widehat{\mathcal P}_N,
    \label{eq:clifford_pauli_expansion}
\end{equation}
where the $P_\mu'$ are distinct. Clifford conjugation therefore preserves both the number of nonzero Pauli terms and the multiset of their coefficient magnitudes.
\end{proposition}

\begin{proof}
Because $C$ is Clifford, conjugation maps every Hermitian Pauli operator to a Hermitian Pauli operator up to sign, so
\begin{equation}
    C P_\mu C^\dagger
    =
    s_\mu P_\mu'
\end{equation}
for some $s_\mu \in \{-1,1\}$ and $P_\mu' \in \widehat{\mathcal{P}}_N$. Conjugation by $C$ is invertible. If $P_\mu'=P_\nu'$ for two terms, then
\begin{equation}
    P_\mu
    =
    s_\mu s_\nu P_\nu.
\end{equation}
Since $P_\mu$ and $P_\nu$ are elements of the canonical Hermitian Pauli basis, this implies $P_\mu = P_\nu$. The transformed Pauli strings are therefore distinct, and their coefficient magnitudes are unchanged.
\end{proof}

Thus, whenever the reference encoding admits efficient Pauli extraction, composing it with an efficiently describable Clifford transformation preserves this property without increasing the number of Pauli terms. At the same time, Clifford conjugation can change the Pauli labels, supports, and weights of the individual terms. These degrees of freedom allow the qubit representation to be optimized for structural or hardware-dependent objectives while preserving the underlying fermionic operator algebra and the sparsity of its Pauli expansion.

\subsection{Computational-Basis Permutation Cliffords}
\label{subsec:basis_permutation_cliffords}

A general Clifford transformation preserves Pauli sparsity, but does not need to preserve the computational basis. We now restrict ourselves to Cliffords whose action on computational-basis states is a reversible permutation of their binary labels.

\begin{definition}[Computational-basis permutation unitary]
A unitary $C$ on $\mathcal{H}_{\mathrm{q}}$ is a computational-basis permutation unitary if there exists a bijection
\begin{equation}
    g: \Ftwo^N \longrightarrow \Ftwo^N
\end{equation}
such that
\begin{equation}
    C \ket {\vec{q}}_{\mathrm{q}}
    =
    \ket{g(\vec{q})}_{\mathrm{q}}
    \qquad
    \text{for every } \vec{q} \in \Ftwo^N.
\label{eq:basis_permutation_definition}
\end{equation}
\end{definition}

For a general basis-permutation unitary, $g$ may be an arbitrary reversible Boolean function. The Clifford restriction considerably narrows this class, since the induced transformation of the computational-basis labels must be affine over $\Ftwo$.

\begin{proposition}[Affine action of computational-basis permutation Cliffords]
\label{prop:affine_basis_permutation_clifford}
Let $C$ be an $N$-qubit Clifford unitary satisfying Eq.~\eqref{eq:basis_permutation_definition}. Then there exist
\begin{equation}
    G \in \GL(N, \Ftwo),
    \qquad
    \vec{a} \in \Ftwo^N,
\end{equation}
such that
\begin{equation}
    g(\vec{q})
    =
    G \vec{q} \oplus \vec{a}
    \qquad
    \text{for every } \vec{q} \in \Ftwo^N.
\label{eq:affine_basis_action}
\end{equation}
If $C$ additionally fixes the all-zero computational-basis state,
\begin{equation}
    C \ket{\vec{0}}_{\mathrm{q}}
    =
    \ket{\vec{0}}_{\mathrm{q}},
\label{eq:vacuum_preserving_relative_clifford}
\end{equation}
then $\vec{a} = \vec{0}$, and the basis action is linear,
\begin{equation}
    g(\vec{q}) = G \vec{q}.
\label{eq:linear_basis_action_from_vacuum}
\end{equation}

Conversely, every affine bijection of the form in Eq.~\eqref{eq:affine_basis_action} can be implemented by a computational-basis permutation Clifford generated by $X$ and CNOT gates. When $\vec{a} = \vec{0}$, CNOT gates alone suffice.
\end{proposition}

\begin{proof}
For each qubit $j$, $C^\dagger Z_j C$ is a Hermitian Pauli operator because $C$ is Clifford. Equation~\eqref{eq:basis_permutation_definition} furthermore implies that $C^\dagger Z_j C$ is diagonal in the computational basis. Every diagonal Hermitian Pauli operator is therefore of the form
\begin{equation}
    C^\dagger Z_j C
    =
    (-1)^{a_j} Z^{\vec{\gamma}_j}
\label{eq:diagonal_conjugated_z}
\end{equation}
for some $a_j \in \Ftwo$ and $\vec{\gamma}_j \in \Ftwo^N$.

Acting on a computational-basis state gives
\begin{equation}
    C^\dagger Z_j C\ket{\vec{q}}_{\mathrm{q}}
    =
    (-1)^{g(\vec{q})_j} \ket{\vec{q}}_{\mathrm{q}},
\end{equation}
while Eq.~\eqref{eq:diagonal_conjugated_z} gives
\begin{equation}
    C^\dagger Z_j C \ket{\vec{q}}_{\mathrm{q}}
    =
    (-1)^{a_j \oplus \vec{\gamma}_j^{\mathsf{T}} \vec{q}}
    \ket{\vec{q}}_{\mathrm{q}}.
\end{equation}
Hence
\begin{equation}
    g(\vec q)_j
    =
    \vec\gamma_j^{\mathsf{T}}\vec q
    \oplus
    a_j.
    \end{equation}
Let the $j$th row of $G$ be $\vec{\gamma}_j^{\mathsf{T}}$ and let
\begin{equation}
    \vec a=(a_1,\ldots,a_N)^{\mathsf T}.
\end{equation}
Then Eq.~\eqref{eq:affine_basis_action} follows. Since $g$ is bijective, $G$ must be invertible. If $C\ket{\vec0}_{\mathrm q}=\ket{\vec0}_{\mathrm q}$, then $g(\vec0)=\vec0$, and Eq.~\eqref{eq:affine_basis_action} implies $\vec a=\vec0$.

Conversely, let $G\in\GL(N,\Ftwo)$. Any invertible binary linear transformation can be synthesized from elementary row additions, which correspond to CNOT gates \citep{PatelMarkovHayes2008}. Hence there exists a CNOT circuit $C_G$ such that
\begin{equation}
    C_G\ket{\vec q}_{\mathrm q}
    =
    \ket{G\vec q}_{\mathrm q}.
\end{equation}
For $\vec{a}\in\Ftwo^N$, the Pauli operator $X^{\vec{a}}$ implements the binary translation $\vec{q}\mapsto\vec{q}\oplus\vec{a}$. Consequently,
\begin{equation}
    X^{\vec{a}} C_G\ket{\vec{q}}_{\mathrm{q}}
    =
    \ket{G\vec{q}\oplus\vec{a}}_{\mathrm{q}}.
\end{equation}
Both $X^{\vec{a}}$ and $C_G$ are Clifford unitaries,
which proves the converse.
\end{proof}

The affine translation in Eq.~\eqref{eq:affine_basis_action} is therefore removed precisely by requiring the relative transformation to fix the all-zero state. Since the reference encoding represents the fermionic vacuum by \(\ket{\vec0}_{\mathrm q}\), this condition ensures that the transformed encoding preserves the same vacuum representation. The resulting basis action is an invertible linear transformation over \(\Ftwo\).

\begin{remark}
We use the term \emph{computational-basis permutation} for the phase-free action in Eq.~\eqref{eq:basis_permutation_definition}. A broader class of Clifford unitaries may act as
\begin{equation}
    C\ket{\vec q}_{\mathrm q}
=
e^{i\vartheta(\vec q)}
\ket{g(\vec q)}_{\mathrm q}.
\end{equation}
The induced permutation \(g\) is still affine, because the phases cancel in \(C^\dagger Z_jC\), but such unitaries may contain additional diagonal Clifford phases. They are not part of the permutation family considered here.
\end{remark}

\subsection{Linear Reversible Search Family}
\label{subsec:linear_reversible_unitaries}

We now restrict the relative unitary to the vacuum-preserving computational-basis permutation Cliffords characterized in Proposition~\ref{prop:affine_basis_permutation_clifford}. Their basis action is specified by an invertible binary matrix
\begin{equation}
    G\in\GL(N,\Ftwo).
\end{equation}
For each such matrix, define the unitary \(C_G\) by
\begin{equation}
    C_G\ket{\vec q}_{\mathrm q}
    =
    \ket{G\vec q}_{\mathrm q}
    \qquad
    \text{for every }\vec q\in\Ftwo^N.
    \label{eq:CG_definition}
\end{equation}
Since \(G\) is invertible, \(C_G\) permutes the computational basis and can be synthesized using CNOT gates. Moreover,
\begin{equation}
    C_G\ket{\vec0}_{\mathrm q}
    =
    \ket{\vec0}_{\mathrm q},
\end{equation}
so, because the reference mapping represents the fermionic vacuum by \(\ket{\vec0}_{\mathrm q}\), the transformed mapping
\begin{equation}
    \phi_G
    =
    C_G\phi_{\mathrm{ref}}
\label{eq:phi_G_definition}
\end{equation}
preserves the same vacuum representation. The corresponding qubit Hamiltonian is
\begin{equation}
H_G
=
C_GH_{\mathrm{ref}}C_G^\dagger.
\label{eq:H_G_definition}
\end{equation}
We refer to the family \(\{\phi_G:G\in\GL(N,\Ftwo)\}\) as the linear reversible transformations of the reference encoding.

The action of \(C_G\) on Pauli operators follows directly from its action on computational-basis labels.

\begin{proposition}[Action on Pauli operators]
\label{prop:linear_pauli_action}
Let \(G\in\GL(N,\Ftwo)\) and let \(C_G\) be defined by Eq.~\eqref{eq:CG_definition}. Then
\begin{equation}
    C_GX^{\vec x}C_G^\dagger
    =
    X^{G\vec x},
    \qquad
    C_GZ^{\vec z}C_G^\dagger
    =
    Z^{G^{-\mathsf T}\vec z}.
\label{eq:linear_pauli_action}
\end{equation}
Hence, using column vectors, the binary Pauli labels transform as
\begin{equation}
    \vec x'
    =
    G\vec x,
    \qquad
    \vec z'
    =
    G^{-\mathsf T}\vec z.
\label{eq:column_symplectic_convention}
\end{equation}
The corresponding symplectic matrix is
\begin{equation}
    S_G
    =
    \begin{pmatrix}
    G & 0\\
    0 & G^{-\mathsf T}
    \end{pmatrix}.
\label{eq:block_diagonal_symplectic_matrix}
\end{equation}
\end{proposition}

\begin{proof}
For every computational-basis state \(\ket{\vec q}_{\mathrm q}\),
\begin{equation}
    C_GX^{\vec x}C_G^\dagger\ket{\vec q}_{\mathrm q}
    =
    C_GX^{\vec x}\ket{G^{-1}\vec q}_{\mathrm q}
    =
    \ket{\vec q\oplus G\vec x}_{\mathrm q},
\end{equation}
which proves the first identity. Similarly,
\begin{equation}
    C_GZ^{\vec z}C_G^\dagger\ket{\vec q}_{\mathrm q}
    =
    (-1)^{\vec z^{\mathsf T}G^{-1}\vec q}
    \ket{\vec q}_{\mathrm q}
    =
    (-1)^{(G^{-\mathsf T}\vec z)^{\mathsf T}\vec q}
    \ket{\vec q}_{\mathrm q},
\end{equation}
which proves the second. These identities give the block diagonal matrix in Eq.~\eqref{eq:block_diagonal_symplectic_matrix}.
\end{proof}

The block-diagonal form shows that linear reversible transformations do not mix the binary \(X\)- and \(Z\)-components of a Pauli operator. They can nevertheless change their supports substantially through \(G\) and \(G^{-\mathsf T}\). Moreover, when the transformed operator is expressed using the canonical Hermitian convention of Eq.~\eqref{eq:canonical_binary_pauli}, an additional sign may arise from the change in its canonical phase. We therefore propagate the sign together with the binary Pauli labels in the exact CNOT update rules introduced in Section~\ref{subsec:exact_cnot_propagation}.

\subsection{Mapping Optimization Problem}
\label{subsec:discrete_mapping_problem}

The linear reversible family reduces the design of a fermion--to--qubit encoding to the choice of an invertible binary transformation \(G\in\GL(N,\Ftwo)\) acting relative to the fixed reference encoding. Let
\begin{equation}
    \operatorname{Cost}(H;\xi)\in\mathbb R
\end{equation}
denote a scalar objective evaluated from a qubit Hamiltonian \(H\), where \(\xi\) collects any additional fixed information required by the objective, such as a hardware coupling graph or a logical-to-physical placement. We define the mapping objective
\begin{equation}
    \mathcal L(G)
    =
    \operatorname{Cost}
    \!\left(
    H_G;\xi
    \right)
    =
    \operatorname{Cost}
    \!\left(
    C_GH_{\mathrm{ref}}C_G^\dagger;\xi
    \right).
\label{eq:loss_G}
\end{equation}
The unrestricted optimization problem within the linear reversible family is therefore
\begin{equation}
G^\star
\in
\operatorname*{arg\,min}_{G\in\GL(N,\Ftwo)}
\mathcal L(G).
\label{eq:unrestricted_GL_problem}
\end{equation}

However, direct optimization over \(\GL(N,\Ftwo)\) is not the parameterization used by our method. Instead, we represent the relative transformation by an ordered finite-depth CNOT circuit presented in the next section.

\section{Circuit Parameterization and Exact Pauli Propagation}
\label{sec:circuit_evaluation}

The preceding section formulated the search for fermion--to--qubit mappings as an optimization over linear reversible transformations $G \in \GL(N, \Ftwo)$. To obtain a structured parametrization of this search space, we represent $G$ as a finite-depth circuit of elementary CNOT transformations. This circuit representation can equivalently be viewed as a factorization of the global linear map into a sequence of sparse local transformations. It guarantees invertibility by construction, provides a controllable finite search space, and reduces the action of $G$ on the binary Pauli representation to a sequence of exact local updates. Organizing the candidate CNOTs into matchings further exposes independent updates, which can subsequently be evaluated in parallel.

\subsection{From Linear Reversible Maps to CNOT Circuits}
\label{subsec:linear_maps_to_cnot_circuits}

For a linear reversible mapping, the Pauli support vectors transform as
\begin{equation}
    \vec{x}'
    =
    G \vec{x},
    \qquad
    \vec{z}'
    =
    G^{-\mathsf{T}} \vec{z},
\label{eq:linear_action_recalled}
\end{equation}
as established in Eq.~\eqref{eq:column_symplectic_convention}. Collecting the support vectors of the $T$ Pauli terms into matrices
\begin{equation}
    X, Z \in \Ftwo^{N \times T},
\end{equation}
gives the corresponding Hamiltonian-level transformation
\begin{equation}
    X' = G X,
    \qquad
    Z' = G^{-\mathsf{T}}Z.
\label{eq:dense_hamiltonian_transformation}
\end{equation}

Equation~\eqref{eq:dense_hamiltonian_transformation} provides a conceptually simple representation of the mapping action, but it does not exploit any structure in $G$. A generic dense implementation applies the global binary transformations associated with $G$ and $G^{-\mathsf{T}}$ to the complete set of Pauli terms whenever the candidate mapping changes. For $T$ Pauli terms, this requires $O(N^2T)$ elementary binary operations on the support arrays, while the action of $G^{-\mathsf{T}}$ must either be constructed explicitly or maintained alongside that of $G$.

A CNOT circuit instead retains the elementary-row-operation structure of the transformation. Applying a single CNOT gate corresponds to a single binary row addition and therefore changes only two rows of the symplectic representation. If a candidate circuit contains $M$ such gates, its support action can be propagated gate by gate in $O(MT)$ elementary binary operations. The circuit representation thus avoids repeatedly applying global dense transformations and realizes the forward and inverse-transpose actions through the same sequence of local conjugation rules.

This representation also provides a direct way to control the search space. Rather than treating the entries of $G$ as independent optimization variables, we specify which elementary row additions may occur, their order, and how often the schedule is repeated. Restricting the number of repetitions reduces the number of discrete variables and the cost of candidate evaluation at the price of restricting the subset of $\GL(N,\Ftwo)$ explored by the optimizer.

\subsection{Matching-Layer CNOT Circuit Family}
\label{subsec:matching_layer_cnot_family}

We structure the CNOT circuit as an ordered sequence of matching layers. Let
\begin{equation}
    G_{\mathrm{ans}}
    =
    \bigl([N], E_{\mathrm{ans}}\bigr)
\label{eq:ansatz_graph}
\end{equation}
denote the undirected ansatz graph. Its edges specify the qubit pairs on which candidate CNOTs may act. The ansatz graph is part of the definition of the search space. We partition the edge set into $L$ matchings,
\begin{equation}
    E_{\mathrm{ans}}
    =
    \bigcup_{\ell=1}^{L} E_\ell,
    \qquad
    E_\ell \cap E_{\ell'} = \varnothing,
    \quad
    \forall \, \ell \neq \ell',
\label{eq:matching_partition}
\end{equation}
where the edges within each $E_\ell$ are pairwise vertex-disjoint. Thus, every allowed edge occurs in exactly one matching, and the corresponding CNOT gates within each matching act on disjoint pairs of qubits.

For each matching $E_\ell$, fix a deterministic orientation of its edges and define the two directed micro-layers
\begin{equation}
    \begin{aligned}
    \mathcal M_{\ell, \rightarrow}
    &=
    \left\{
    \CNOT_{u \rightarrow v}:
    \{u,v\} \in E_\ell
    \right\},
    \\
    \mathcal M_{\ell, \leftarrow}
    &=
    \left\{
    \CNOT_{v \rightarrow u}:
    \{u,v\} \in E_\ell
    \right\}.
    \end{aligned}
\label{eq:directed_matching_layers}
\end{equation}
These layers contain the same undirected edges with opposite CNOT orientations. Since $E_\ell$ is a matching, the CNOTs within either micro-layer act on disjoint pairs of qubits.

One \emph{ansatz round} traverses the fixed ordered sequence
\begin{equation}
    \mathcal M_{1,\rightarrow},
    \mathcal M_{1,\leftarrow},
    \mathcal M_{2,\rightarrow},
    \mathcal M_{2,\leftarrow},
    \ldots,
    \mathcal M_{L,\rightarrow},
    \mathcal M_{L,\leftarrow}.
\label{eq:one_matching_round}
\end{equation}
The complete schedule repeats this round $D$ times, giving $2LD$ directed micro-layers in total. We refer to $D$ as the \emph{ansatz depth}, since it counts the number of complete repetitions of the prescribed layer schedule.

The matching decomposition thereby imposes a fixed structure on the circuit search space. In each round, every allowed edge occurs once in each CNOT orientation, while the ordering of the directed micro-layers is fixed. Flattening the $D$ rounds gives an ordered list
\begin{equation}
    (g_1, g_2, \ldots, g_M)
\end{equation}
of candidate CNOTs. With both orientations included,
\begin{equation}
    M
    =
    2 D |E_{\mathrm{ans}}|.
\label{eq:number_matching_schedule_parameters}
\end{equation}
A binary mask
\begin{equation}
    \vec{b}
    =
    (b_1, \ldots, b_M)
    \in
    \{0,1\}^M
\end{equation}
selects which candidate gates are active and defines
\begin{equation}
    C(\vec{b})
    =
    g_M^{b_M} \cdots g_2^{b_2} g_1^{b_1},
\label{eq:ordered_circuit_mask}
\end{equation}
where $g_1$ is applied first.

Let $A_j \in \GL(N,\Ftwo)$ denote the elementary binary matrix induced by $g_j$. The binary transformation associated with the mask is then
\begin{equation}
    G(\vec{b})
    =
    A_M^{b_M} \cdots A_2^{b_2} A_1^{b_1},
\label{eq:mask_matrix_factorization}
\end{equation}
so that
\begin{equation}
    C(\vec{b})\ket{\vec{q}}_{\mathrm{q}}
    =
    \ket{G(\vec{b})\vec{q}}_{\mathrm{q}}.
\label{eq:mask_binary_matrix}
\end{equation}
Every mask therefore defines the valid encoding
\begin{equation}
    \phi_{\vec{b}}
    =
    C(\vec{b}) \phi_{\mathrm{ref}}.
\label{eq:mask_encoding}
\end{equation}
The circuit parametrization is generally redundant, since different masks can induce the same transformation $G(\vec{b})$. The optimization is performed over the masks, while $G(\vec{b})$ and $\phi_{\vec{b}}$ are determined by the selected mask.

For a fixed ansatz graph and matching schedule, the transformations accessible with $D$ rounds form
\begin{equation}
    \mathcal{G}_D
    =
    \left\{
    G(\vec{b}):
    \vec{b} \in \{0,1\}^{M}
    \right\}
    \subseteq
    \GL(N,\Ftwo).
\label{eq:depth_restricted_family}
\end{equation}
The families are nested because an additional round can be disabled completely,
\begin{equation}
    \mathcal{G}_D
    \subseteq
    \mathcal{G}_{D+1}.
\label{eq:nested_circuit_families}
\end{equation}

If $G_{\mathrm{ans}}$ is connected and both CNOT orientations are available on every edge, the corresponding elementary row additions generate the linear reversible group. Any finite sequence of these generators can be realized within sufficiently many repetitions of the fixed schedule by disabling all unused gates. Consequently,
\begin{equation}
    \bigcup_{D \geq 1}\mathcal{G}_D
    =
    \GL(N,\Ftwo).
\label{eq:union_depth_families}
\end{equation}
Thus, in the unbounded-depth limit, the circuit family can realize every element of the linear reversible group, while any finite-$D$ optimization is restricted to the corresponding family $\mathcal G_D$.

The matching schedule is chosen according to the structure of $G_{\mathrm{ans}}$. For a line graph, alternating even and odd edges gives the usual brickwall schedule. Rectangular grids admit the horizontal--vertical checkerboard decomposition, while irregular sparse graphs are partitioned into matchings using a deterministic greedy construction. For complete graphs, we use a round-robin decomposition into disjoint matchings. These constructions all instantiate the same matching-layer circuit family defined above. Their explicit edge sets, ordering conventions, and directed micro-layer schedules are given in Appendix~\ref{app:ansatz_matching_schedules}.

The matching structure has a second role beyond defining the search space. CNOTs in the same directed micro-layer act on disjoint qubit pairs and therefore update disjoint rows of the Pauli representation. This independence will later allow all gates within one micro-layer to be propagated concurrently.

\subsection{Exact CNOT Propagation}
\label{subsec:exact_cnot_propagation}

Consider a CNOT with control $c$ and target $d$. In the column-vector convention of Eq.~\eqref{eq:column_symplectic_convention}, conjugation updates the support vectors according to
\begin{equation}
x_d
\leftarrow
x_d\oplus x_c,
\qquad
z_c
\leftarrow
z_c\oplus z_d,
\label{eq:cnot_support_update}
\end{equation}
while all other components are unchanged. Applying these updates gate by gate is exactly equivalent to the global transformation
\begin{equation}
    \vec x
    \mapsto
    G(\vec b)\vec x,
    \qquad
    \vec z
    \mapsto
    G(\vec b)^{-\mathsf T}\vec z,
\end{equation}
but avoids explicitly constructing either matrix.

For the signed Pauli convention in Eq.~\eqref{eq:signed_pauli_convention}, a CNOT can additionally change the sign of the canonical Hermitian Pauli string. The sign bit therefore updates as
\begin{equation}
r
\leftarrow
r\oplus
x_cz_d
\left(
x_d\oplus z_c\oplus 1
\right),
\label{eq:cnot_sign_update}
\end{equation}
where all quantities on the right-hand side are evaluated before the gate update. For example,
\begin{equation}
\CNOT
(Y\otimes Y)
\CNOT^\dagger
=
-X\otimes Z.
\end{equation}
The support is transformed correctly by Eq.~\eqref{eq:cnot_support_update} alone, whereas exact reconstruction of the Hamiltonian also requires Eq.~\eqref{eq:cnot_sign_update}.

The optimization objectives introduced later depend on Pauli supports and, where applicable, coefficient magnitudes. Since CNOT conjugation does not change $|\alpha_\mu|$, repeated loss evaluation requires only the support transformation. Exact sign propagation is performed when the selected deterministic circuit is materialized as the final mapped Hamiltonian, with the resulting sign absorbed into the coefficient,
\begin{equation}
\alpha_\mu'
=
(-1)^{r_\mu'}\alpha_\mu.
\label{eq:output_coefficient_sign}
\end{equation}

The matching structure is compatible with these local update rules. CNOTs in one directed micro-layer have disjoint controls and targets, so their support updates are mutually independent and may be applied concurrently. Different micro-layers remain ordered because the input to a later layer can depend on the transformation produced by earlier layers.

\subsection{Logical and Packed Hamiltonian Representations}
\label{subsec:packed_representation}

At the mathematical level, the Pauli Hamiltonian is represented by binary support arrays
\begin{equation}
    X, Z
    \in
    \Ftwo^{N\times T},
    \qquad
    R \in \Ftwo^T,
\label{eq:logical_arrays}
\end{equation}
where
\begin{equation}
    X_{q \mu} = x_{\mu,q},
    \qquad
    Z_{q \mu} = z_{\mu,q},
    \qquad
    R_\mu = r_\mu.
\end{equation}
Each column corresponds to one Pauli term and each row to one qubit. These arrays define the logical binary representation independently of a particular implementation.

For repeated candidate evaluation, we additionally use a bit-packed representation of the support arrays. Let $W$ denote the number of bits in a machine word and define
\begin{equation}
    K
    =
    \left\lceil \frac{T}{W} \right\rceil.
\label{eq:number_packed_words}
\end{equation}
We pack the term dimension while retaining the qubit dimension explicitly. With
\begin{equation}
    \mathbb U_W
    =
    \{0, \ldots, 2^W-1\},
\end{equation}
the packed support arrays are
\begin{equation}
    \widetilde X, \widetilde Z
    \in
    \mathbb U_W^{N\times K}.
\label{eq:packed_arrays}
\end{equation}
For $q \in \{1, \ldots, N\}$ and $k \in \{1, \ldots, K\}$, their entries are
\begin{align}
    \widetilde X_{qk}
    &=
    \sum_{s=0}^{W-1}
    X_{q,(k-1)W+s+1} \, 2^s,
    \\
    \widetilde Z_{qk}
    &=
    \sum_{s=0}^{W-1}
    Z_{q, (k-1)W+s+1} \, 2^s,
\label{eq:packing_definition}
\end{align}
where $X_{q,t} = Z_{q,t} = 0$ for $t > T$, corresponding to zero padding of the unused positions in the final packed word.

The packing follows the access pattern of the CNOT propagation. A CNOT $c \rightarrow d$ modifies two qubit rows across all Hamiltonian terms, and Eq.~\eqref{eq:cnot_support_update} becomes
\begin{equation}
    \widetilde X_{d,k}
    \leftarrow
    \widetilde X_{d,k}
    \oplus
    \widetilde X_{c,k},
    \qquad
    \widetilde Z_{c,k}
    \leftarrow
    \widetilde Z_{c,k}
    \oplus
    \widetilde Z_{d,k},
\label{eq:packed_support_update}
\end{equation}
independently for every $k$. A single machine-word exclusive OR (XOR) therefore applies the corresponding Pauli update to as many as $W$ Hamiltonian terms simultaneously.

The packed arrays are stored in a qubit-first memory layout, with the word index $k$ contiguous within each qubit row. This organization matches the access pattern of Eq.~\eqref{eq:packed_support_update}. Propagating a CNOT requires only the rows associated with its control and target qubits, and the corresponding $K$ packed words can be updated independently. The layout therefore differs from the abstract logical representation in Eq.~\eqref{eq:logical_arrays}. It is an implementation choice that supports efficient repeated local propagation without changing the represented Pauli operator.

The repeated optimization path propagates only $\widetilde{X}$ and $\widetilde{Z}$. Exact sign propagation is required only when the selected circuit is materialized as the final mapped Hamiltonian. Together, the matching-layer circuit structure and the packed representation expose the independent local operations used by the parallel objective evaluator in Sec.~\ref{sec:parallel_objective_evaluation}.

\section{Optimization Objectives}
\label{sec:optimization_objectives}

The quality of a fermion--to--qubit mapping inherently depends on the computational task for which the mapped Hamiltonian is used. Structural properties of the mapped Hamiltonian are inexpensive to compute and provide useful indicators of the implementation complexity, but do not determine the complete resource cost, because the final cost of a complete quantum simulation workflow additionally depends on the quantum algorithm used, hardware connectivity, logical-to-physical placement, circuit synthesis, operator ordering, compiler configuration, and more. We therefore consider objectives at different levels of abstraction and distinguish between structural objectives, hardware-dependent surrogates, and compiled workflow metrics. Structural objectives characterize the mapped Hamiltonian independently of a target device, while hardware-aware objectives additionally account for the spatial distribution of Pauli supports on a fixed connectivity graph. Workflow-level circuit metrics are used to assess the resulting mappings under a fixed downstream implementation.

\subsection{Pauli Supports and Structural Objectives}
\label{subsec:structural_objectives}

Let
\begin{equation}
    H = \sum_{\mu=1}^{T}\alpha_\mu P_\mu
\label{eq:objective_pauli_hamiltonian}
\end{equation}
be a Hermitian Pauli Hamiltonian with $\alpha_\mu \in \mathbb{R} \setminus\{0\}$ and distinct nonidentity Pauli strings $P_\mu$. Identical Pauli strings are combined during Hamiltonian preprocessing, and the identity contribution is excluded from the support-based objectives defined below. The corresponding preprocessing conventions are specified in Appendix~\ref{app:benchmark_conventions}.

For a Pauli string
\begin{equation}
    P_\mu
    =
    \bigotimes_{q=1}^{N}P_{\mu,q},
    \qquad
    P_{\mu,q}\in\{I,X,Y,Z\},
\end{equation}
we define its support and Pauli weight as
\begin{equation}
    S(P_\mu)
    =
    \operatorname{supp}(P_\mu)
    =
    \{q\in[N]:P_{\mu,q}\neq I\},
    \qquad
    w(P_\mu)=|S(P_\mu)|.
\label{eq:support_and_weight}
\end{equation}
We use
\begin{equation}
    c_{\mathrm{PW}}(P) = w(P)
\label{eq:per_term_pauli_weight_cost}
\end{equation}
as the basic structural cost of an individual Pauli term.

Pauli weight provides a device-independent measure of operator locality. In standard parity-based implementations of an isolated Pauli rotation, the required entangling-gate count grows linearly with the number of qubits in the support under unrestricted connectivity. Pauli weight therefore provides a simple and inexpensive proxy for implementation complexity that can be evaluated directly from the mapped Hamiltonian. However, it only records the cardinality of the support, and not how the participating qubits are distributed
on a particular hardware connectivity graph.

We consider three Hamiltonian-level structural objectives. The mean Pauli weight,
\begin{equation}
    \overline{w}(H)
    =
    \frac{1}{T}
    \sum_{\mu=1}^{T} w(P_\mu),
\label{eq:mean_pauli_weight}
\end{equation}
characterizes the typical support size of the Pauli terms in the Hamiltonian.
The maximum Pauli weight,
\begin{equation}
    w_{\max}(H)
    =
    \max_{1 \leq \mu \leq T} w(P_\mu),
\label{eq:max_pauli_weight}
\end{equation}
instead captures the largest individual support. Finally, the coefficient-weighted mean Pauli weight is
\begin{equation}
    \overline{w}_{|\alpha|}(H)
    =
    \frac{
    \sum_{\mu=1}^{T} |\alpha_\mu| w(P_\mu)
    }{
    \sum_{\mu=1}^{T} |\alpha_\mu|
    }.
\label{eq:coefficient_weighted_pauli_weight}
\end{equation}
It gives greater weight to terms with larger Hamiltonian coefficients and is equivalently the expected Pauli weight when terms are sampled with probability proportional to $|\alpha_\mu|$, as in qDRIFT \citep{Campbell2019qDRIFT}.

The total Pauli weight satisfies
\begin{equation}
    \sum_{\mu=1}^{T} w(P_\mu)
    =
    T \, \overline{w}(H).
\label{eq:total_mean_relation}
\end{equation}
Proposition~\ref{prop:pauli_sparsity_preservation} shows that $T$ is invariant under every mapping considered here. Therefore, total and mean Pauli weight induce the same ranking and are not treated as separate objectives.

\subsection{Hardware Graph, Placement, and Support Geometry}
\label{subsec:hardware_graph_placement}

Pauli weight determines the size of an operator support, but not its spatial distribution on a device. Under restricted connectivity, two Pauli strings with the same weight can therefore require different routing effort if their supports occupy geometrically different regions of the hardware graph. To distinguish these cases, we augment the support description with a fixed hardware connectivity graph and logical-to-physical placement.

Let
\begin{equation}
    G_{\mathrm{hw}} = (V,E)
\label{eq:hardware_graph}
\end{equation}
be a connected, undirected hardware connectivity graph, where the vertices represent physical qubits and an edge indicates an available two-qubit interaction. A logical-to-physical placement is an injective map
\begin{equation}
    \pi : [N] \hookrightarrow V.
\label{eq:placement_definition}
\end{equation}
For a Pauli string $P$, its placed support is
\begin{equation}
    S_\pi(P)
    =
    \{\pi(q) : q \in S(P)\}
    \subseteq V.
\label{eq:placed_support}
\end{equation}
The placement is held fixed while candidate fermion--to--qubit mappings are compared. It is therefore distinct both from the ordering of the fermionic modes and from the fermion--to--qubit encoding itself.

For vertices $u,v \in V$, let
\begin{equation}
    d_{G_{\mathrm{hw}}}(u,v)
\label{eq:hardware_shortest_path_distance}
\end{equation}
denote their shortest-path distance in the hardware graph. These pairwise distances define the metric closure of a support set $S \subseteq V$. For $|S| \geq 2$, we define
\begin{equation}
    \tau_{G_{\mathrm{hw}}}(S)
    =
    \min_{T_S \in \mathcal{T}(S)}
    \sum_{\{u,v\} \in E(T_S)}
    d_{G_{\mathrm{hw}}}(u,v),
\label{eq:support_mst_weight}
\end{equation}
where $\mathcal{T}(S)$ denotes the set of spanning trees with vertex set $S$. We set $\tau_{G_{\mathrm{hw}}}(S)=0$ for $|S| \leq 1$.

The quantity $\tau_{G_{\mathrm{hw}}}(S)$ is the weight of a minimum spanning tree (MST) on the metric closure of the support vertices. Panels (a) and (b) of Fig.~\ref{fig:mst_metric_construction} illustrate the construction. It therefore measures the cost of connecting the support through the shortest-path geometry of the hardware graph rather than only its cardinality. In particular, equal-weight Pauli strings can have different values of $\tau_{G_{\mathrm{hw}}}$ when one support is more spatially dispersed than the other. In the following subsection, we show how this terminal-connection cost leads to an explicit routing construction for an isolated Pauli rotation and thereby to the hardware-aware objective used in this work.

\begin{remark}[Hardware-quality-weighted routing]
The hardware graph can be extended to incorporate differences in the quality of the available two-qubit interactions by assigning a positive cost $\omega(e)$ to each hardware edge. The shortest-path distance in Eq.~\eqref{eq:hardware_shortest_path_distance} is then replaced by
\begin{equation}
    d_{G_{\mathrm{hw}},\omega}(u,v)
    =
    \min_{\gamma : u \leadsto v}
    \sum_{e \in \gamma} \omega(e),
\label{eq:weighted_shortest_path_metric}
\end{equation}
and the support MST is constructed with respect to this weighted metric.

The edge cost may encode calibration-dependent information about the underlying hardware. For example, if $p_e$ denotes the success probability assigned to a two-qubit interaction on edge $e$, choosing
\begin{equation}
    \omega(e) = -\log p_e
\end{equation}
converts an independent multiplicative success model along a path into an additive routing cost. Other choices could penalize two-qubit gate duration, calibrated error rates, or combinations of several hardware characteristics. Direction-dependent native interactions could analogously be represented by a directed weighted connectivity graph. The resulting objective measures routing cost in the units defined by $\omega$ and is not, in general, an exact prediction of the fidelity or execution cost of the compiled circuit.
\end{remark}

\subsection{Minimum-Spanning-Tree Routing Cost}
\label{subsec:mst_routing_interpretation}

\begin{figure}[t]
    \centering
    \IfFileExists{Fig1.pdf}{\includegraphics[width=\linewidth]{Fig1.pdf}}{\includegraphics[width=\linewidth]{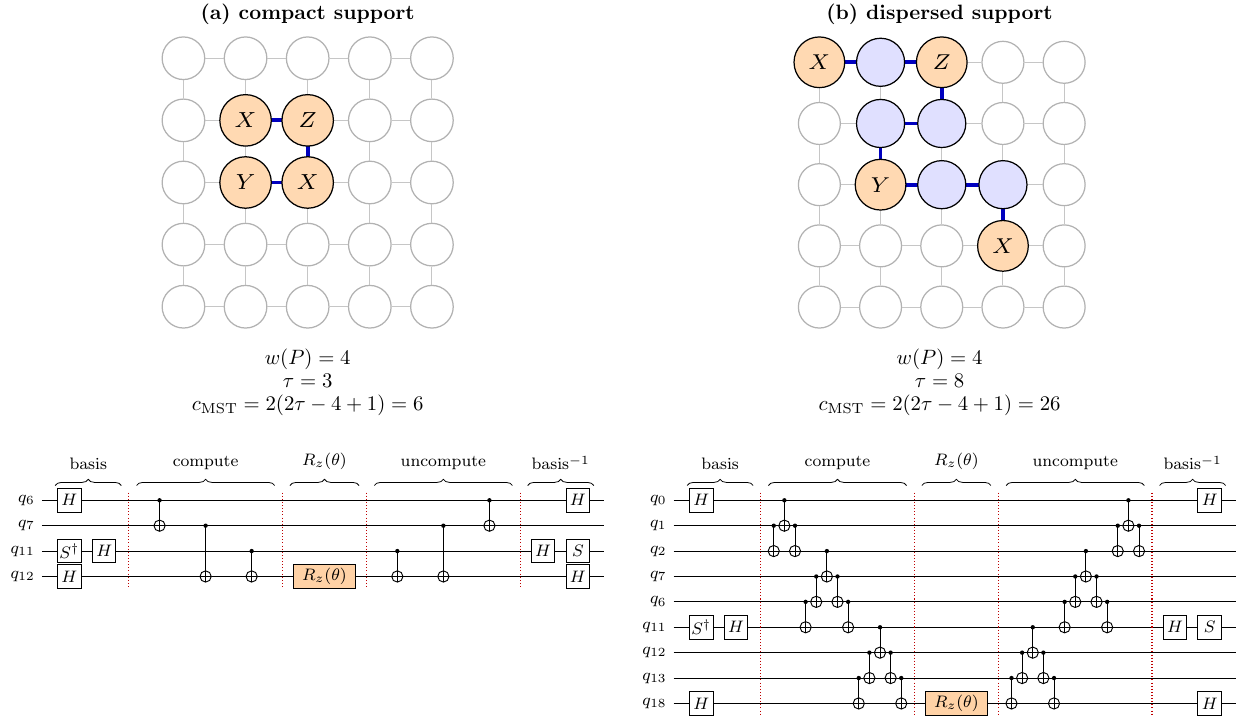}}
    \caption{Effect of the support geometry on the routing cost of an isolated Pauli rotation $U_P(\theta)=e^{-i\theta P/2}$. Both examples have $w(P)=4$ on the same $5\times5$ grid, numbered by $q_{5y+x}$ at coordinates $(x,-y)$. Here, $\tau\equiv\tau_{G_{\mathrm{hw}}}(S_\pi(P))$ and $c_{\mathrm{MST}}\equiv c_{\mathrm{MST}}(P;G_{\mathrm{hw}},\pi)$. \textbf{(a)} The compact support $\{q_6,q_7,q_{11},q_{12}\}$ is connected by three edges, giving $\tau=3$ and $c_{\mathrm{MST}}=6$. The circuit gathers parity at $q_{12}$ with three CNOTs and reverses them after $R_z(\theta)$. \textbf{(b)} The dispersed support $\{q_0,q_2,q_{11},q_{18}\}$ has $\tau=8$, giving $c_{\mathrm{MST}}=26$. The chosen routing tree follows $q_0-q_1-q_2-q_7-q_6-q_{11}-q_{12}-q_{13}-q_{18}$, with five intermediate vertices (blue). Its circuit gathers parity at $q_{18}$ with 13 CNOTs and then reverses them. Routing vertices may start in arbitrary states; uncomputation restores all qubits apart from the intended Pauli rotation. These constructions attain the stated upper bounds without implying optimal CNOT counts over all possible implementations.}
    \label{fig:compact_vs_dispersed}
\end{figure}

The support geometry introduced above becomes operationally relevant when implementing Pauli rotations. Consider an isolated rotation
\begin{equation}
    U_P(\theta)
    =
    e^{-i\theta P/2}.
\label{eq:pauli_rotation}
\end{equation}
After local basis changes, a standard implementation accumulates the parity of the qubits in the support of $P$ onto one qubit, applies a single-qubit rotation, and subsequently uncomputes the parity. Under unrestricted connectivity, every support qubit can interact directly with the chosen root. On a sparse hardware graph, however, additional routing vertices may be required to connect the support, such that Pauli operators of equal weight can incur substantially different routing costs depending on whether their supports are spatially compact or dispersed, as illustrated in Fig.~\ref{fig:compact_vs_dispersed}.

We therefore seek a connected subgraph of $G_{\mathrm{hw}}$ that contains all vertices in $S_\pi(P)$ and supports such a parity-gathering circuit. The metric-closure minimum spanning tree defined in Eq.~\eqref{eq:support_mst_weight} provides a tractable construction: its edges determine pairs of support vertices to be connected by shortest paths in the hardware graph. This does not in general solve the minimum-Steiner-tree problem on $G_{\mathrm{hw}}$, but it yields an efficiently computable routing structure and an explicit upper bound on the resulting CNOT cost.

\begin{lemma}[Parity gathering on a routing tree]
\label{lem:tree_parity_gathering}
Let $R$ be a tree with $n$ vertices and let $S \subseteq V(R)$ contain $k$ support vertices. Choosing a root $r \in S$, the parity of the support vertices can be accumulated at $r$ using
\begin{equation}
    2n-k-1
\label{eq:compute_cnot_count}
\end{equation}
CNOT gates on the edges of $R$. Applying the single-qubit rotation at the root and reversing the parity circuit therefore gives a compute--rotate--uncompute implementation using
\begin{equation}
    2(2n-k-1)
\label{eq:full_tree_gadget_count}
\end{equation}
CNOT gates.
\end{lemma}

The construction is obtained by first propagating the values of intermediate routing vertices toward the support and then accumulating the resulting support parity toward the root. The corresponding proof is given in
Appendix~\ref{app:tree_parity_gathering_proof}.

For $|S|\geq 2$, let $T_S$ be a minimum spanning tree in Eq.~\eqref{eq:support_mst_weight}. For every edge $\{u,v\} \in E(T_S)$, select a shortest path between $u$ and $v$ in $G_{\mathrm{hw}}$ using a fixed tie-breaking rule. Let $H_S$ denote the union of these paths and let $R_S$ be any spanning tree of $H_S$.

\begin{proposition}[Support-MST routing bound]
\label{prop:support_mst_bound}
The routing tree $R_S$ contains all support vertices and satisfies
\begin{equation}
    |E(R_S)|
    \le
    \tau_{G_{\mathrm{hw}}}(S),
    \qquad
    |V(R_S)|
    \le
    \tau_{G_{\mathrm{hw}}}(S)+1.
\label{eq:routing_tree_size_bound}
\end{equation}
Consequently, the compute--rotate--uncompute construction of
Lemma~\ref{lem:tree_parity_gathering} requires at most
\begin{equation}
    2\left(
    2\tau_{G_{\mathrm{hw}}}(S) - |S| + 1
    \right)
\label{eq:mst_cnot_upper_bound}
\end{equation}
CNOT gates.
\end{proposition}
\begin{proof}
See Appendix~\ref{app:support_mst_routing_bound_proof}.
\end{proof}

\begin{figure*}[ht]
  \centering
  \resizebox{\textwidth}{!}{\begin{tikzpicture}[font=\small,
 hwedge/.style={line width=0.35pt,draw=gray!45},
 activepath/.style={line width=1.4pt,draw=blue!70!black,line cap=round},
 metricedge/.style={line width=0.35pt,draw=gray!55},
 qnode/.style={circle,draw=gray!65,fill=white,minimum size=4.6mm,inner sep=0pt},
 tnode/.style={circle,draw=black,fill=orange!30,minimum size=5.6mm,inner sep=0pt,font=\scriptsize},
 snode/.style={circle,draw=black,fill=blue!14,minimum size=5.6mm,inner sep=0pt},
 panel/.style={font=\bfseries\footnotesize},annot/.style={font=\scriptsize,align=center}]
\foreach \prefix/\shift in {a/0,c/10.8}{
 \begin{scope}[xshift=\shift cm,x=0.75cm,y=0.75cm]
 \foreach \x in {0,...,4}{\foreach \y in {0,...,4}{
  \node[qnode] (\prefix-\x-\y) at (\x,-\y) {};
 }}
 \foreach \x in {0,...,3}{\foreach \y in {0,...,4}{
  \draw[hwedge] (\prefix-\x-\y) -- (\prefix-\the\numexpr\x+1\relax-\y);
 }}
 \foreach \x in {0,...,4}{\foreach \y in {0,...,3}{
  \draw[hwedge] (\prefix-\x-\y) -- (\prefix-\x-\the\numexpr\y+1\relax);
 }}
 \end{scope}
}
\node[panel,anchor=west] at (-0.25,0.65) {(a) placed support};
\node[panel,anchor=west] at (5.0,0.65) {(b) terminal MST};
\node[panel,anchor=west] at (10.55,0.65) {(c) routing construction};
\foreach \x/\y/\p in {0/0/X,2/0/Z,1/2/Y,3/3/X}{\node[tnode] at (a-\x-\y) {$\p$};}
\node[annot] at (1.5,-3.9) {$S_\pi(P)=\{\pi(q):P_q\neq I\}$\\$k=|S_\pi(P)|=4$};
\begin{scope}[xshift=5.2cm]
 \node[tnode] (A) at (0,0) {$X$};
 \node[tnode] (B) at (2.1,0) {$Z$};
 \node[tnode] (C) at (0.55,-1.75) {$Y$};
 \node[tnode] (D) at (2.65,-2.65) {$X$};
 \draw[metricedge] (A)--(D);
 \draw[metricedge] (A)--(C);
 \draw[metricedge] (B)--(D);
 \draw[activepath] (A)--(B);
 \draw[activepath] (B)--(C);
 \draw[activepath] (C)--(D);
 \path (A)--node[above=2pt,font=\scriptsize,inner sep=1pt] {$2$}(B);
 \path (A)--node[left=2pt,font=\scriptsize,inner sep=1pt] {$3$}(C);
 \path (A)--node[pos=0.67,above right=2pt,font=\scriptsize,inner sep=1pt] {$6$}(D);
 \path (B)--node[right=3pt,yshift=-2pt,font=\scriptsize,inner sep=1pt] {$3$}(C);
 \path (B)--node[right=3pt,font=\scriptsize,inner sep=1pt] {$4$}(D);
 \path (C)--node[below=3pt,font=\scriptsize,inner sep=1pt] {$3$}(D);
 \node[annot] at (1.35,-3.9) {$\tau_{G_{\rm hw}}(S_\pi(P))$\\$=2+3+3=8$};
\end{scope}
\draw[activepath] (c-0-0)--(c-1-0)--(c-2-0);
\draw[activepath] (c-2-0)--(c-2-1)--(c-1-1)--(c-1-2);
\draw[activepath] (c-1-2)--(c-2-2)--(c-3-2)--(c-3-3);
\foreach \x/\y in {1/0,2/1,1/1,2/2,3/2}{\node[snode] at (c-\x-\y) {};}
\foreach \x/\y/\p in {0/0/X,2/0/Z,1/2/Y,3/3/X}{\node[tnode] at (c-\x-\y) {$\p$};}
\node[annot] at (12.3,-3.9) {$c_{\rm MST}(P;G_{\rm hw},\pi)$\\$=2(2\tau-k+1)=26$};
\end{tikzpicture}
  }
  \caption{Construction of the terminal-MST routing surrogate for a single Pauli term. \textbf{(a)} The nonidentity factors of the Pauli string define the placed support $S_\pi(P)$ on the hardware connectivity graph $G_{\rm{hw}}$. In this example $k=|S_\pi(P)|=4$. \textbf{(b)} Pairwise shortest-path distances on $G_{\rm{hw}}$ define the metric closure of the support. A minimum spanning tree of this metric closure (blue) has total weight $\tau_{G_{\rm{hw}}}(S_\pi(P))=8$. \textbf{(c)} The selected terminal-MST edges are expanded into shortest paths on the hardware graph, introducing intermediate routing vertices where necessary. The resulting construction gives the unit-edge CNOT upper bound $c_{\rm{MST}}(P; G_{\rm{hw}},\pi) = 2(2\tau_{G_{\rm{hw}}}(S_\pi(P)) - |S_\pi(P)|+1)=26$ for the corresponding compute--rotate--uncompute Pauli rotation.}
  \label{fig:mst_metric_construction}
\end{figure*}
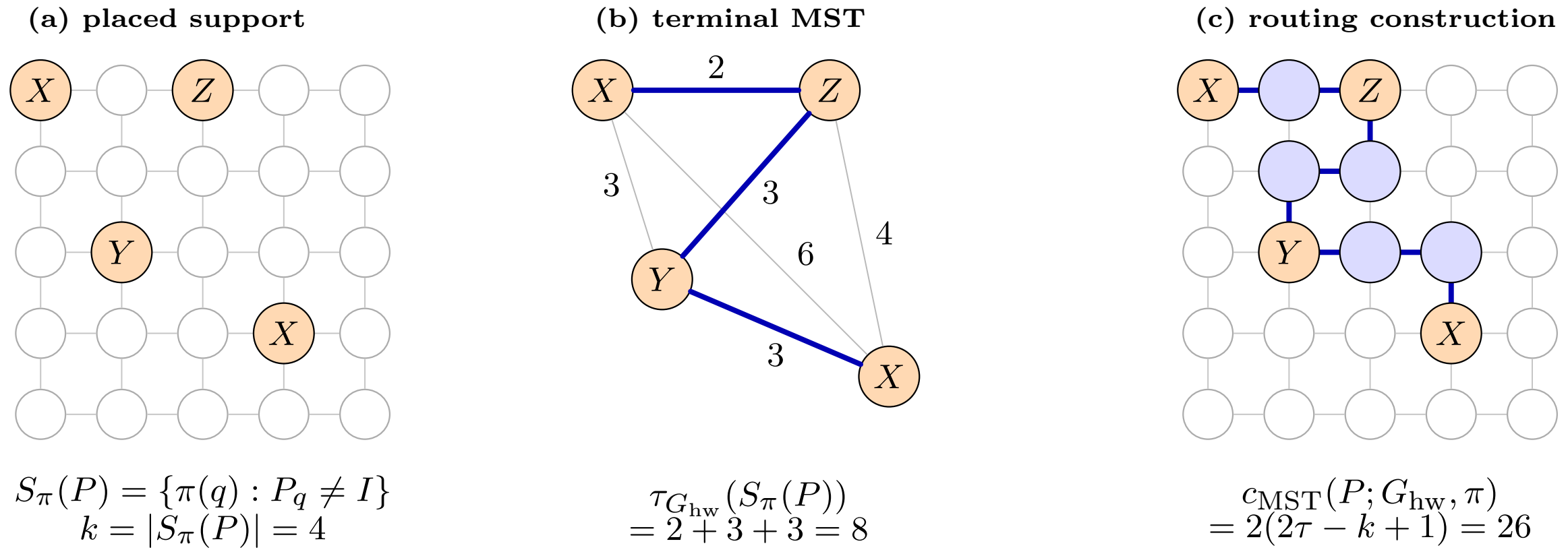

For unit edge costs, we therefore define the per-term minimum-spanning-tree routing cost as
\begin{equation}
    c_{\mathrm{MST}}(P; G_{\mathrm{hw}},\pi)
    =
    \begin{cases}
        0,
        & |S_\pi(P)| \leq 1,\\[4pt]
        2\left(
        2\tau_{G_{\mathrm{hw}}}(S_\pi(P)) - |S_\pi(P)| + 1
        \right),
        & |S_\pi(P)| \geq 2.
    \end{cases}
\label{eq:support_mst_cost}
\end{equation}
Figure~\ref{fig:mst_metric_construction} (c) shows the expansion of the selected terminal-MST edges into shortest paths on $G_{\mathrm{hw}}$. Their union forms a connected routing subgraph that contains the complete support, from which a routing tree can be extracted. Equation~\eqref{eq:mst_cnot_upper_bound} therefore provides a constructive upper bound on the CNOT count of the corresponding compute--rotate--uncompute implementation. The resulting $c_{\mathrm{MST}}$ should be interpreted as a hardware-aware surrogate for the cost of an isolated Pauli rotation, rather than as the exact CNOT count produced by an arbitrary synthesis or compilation procedure.

The relation to Pauli weight becomes explicit for a nonempty support on a fully connected hardware graph. In this case,
\begin{equation}
    d_{G_{\mathrm{hw}}}(u,v)=1
    \qquad
    (u \neq v),
\end{equation}
and hence
\begin{equation}
    \tau_{G_{\mathrm{hw}}}(S)
    =
    |S|-1.
\end{equation}
Equation~\eqref{eq:support_mst_cost} therefore reduces to
\begin{equation}
    c_{\mathrm{MST}}(P;G_{\mathrm{hw}},\pi)
    =
    2\bigl(w(P)-1\bigr).
\label{eq:complete_graph_mst_cost}
\end{equation}
Thus, under unrestricted connectivity, the routing objective reduces to the standard entangling-gate count of the parity-based implementation of an isolated Pauli rotation. On sparse hardware, it additionally penalizes the spatial dispersion of the support and can therefore distinguish Pauli strings with identical weight but different hardware locality.

The term-wise routing cost can be aggregated over the Hamiltonian using the same conventions as the structural Pauli-weight objective. We define the uniformly averaged MST cost as
\begin{equation}
    \overline{c}_{\mathrm{MST}}(H; G_{\mathrm{hw}}, \pi)
    =
    \frac{1}{T}
    \sum_{\mu=1}^{T}
    c_{\mathrm{MST}}(P_\mu; G_{\mathrm{hw}}, \pi),
\label{eq:unweighted_hamiltonian_mst}
\end{equation}
and the coefficient-weighted form as
\begin{equation}
    \overline{c}_{\mathrm{MST}, |\alpha|}(H; G_{\mathrm{hw}}, \pi)
    =
    \frac{
        \sum_{\mu=1}^{T}
        |\alpha_\mu|
        c_{\mathrm{MST}}(P_\mu; G_{\mathrm{hw}}, \pi)
    }{
        \sum_{\mu=1}^{T} |\alpha_\mu|
    }.
\label{eq:weighted_hamiltonian_mst}
\end{equation}
Thus, both the structural and hardware-aware objectives separate naturally into a per-term cost and a reduction over Hamiltonian terms.

\section{Parallel Evaluation of the Optimization Objectives}
\label{sec:parallel_objective_evaluation}

The optimization loop repeatedly evaluates the cost function for different candidate circuit masks. Each evaluation requires the same reference Hamiltonian to be transformed according to the corresponding candidate circuit, and the selected objective to be computed from the resulting qubit Hamiltonian. The circuit parameterization and packed representation are chosen jointly with this repeated evaluation in mind. Matching layers decompose the transformation into independent CNOT updates on disjoint qubit pairs, while packing the Hamiltonian along the term dimension decomposes each update into independent machine-word operations. Evaluating multiple candidate masks introduces a third independent dimension. We can therefore separate the cost function computation for candidate mappings into a common batched propagation stage and an objective-specific reduction stage.

This decomposition is independent of a particular execution backend. For our numerical experiments, we realize it on CUDA-capable GPUs. This section describes the general device-independent execution model and its available parallelism.

\subsection{Parallel Matching-Layer Propagation}
\label{subsec:parallel_matching_propagation}

The first stage of each cost-function evaluation applies the candidate CNOT circuit to the packed support representation of the reference Hamiltonian. Because the circuit is factorized into directed matching micro-layers, this propagation can be organized as a sequence of parallel local CNOT updates.

Consider one directed micro-layer $\mathcal M_\ell$ containing $m_\ell$ candidate CNOTs. Since the gates in $\mathcal M_\ell$ act on disjoint qubit pairs, their updates affect disjoint rows of the packed support arrays. For each gate, Eq.~\eqref{eq:packed_support_update} can furthermore be applied independently to each of the $K$ packed words. Hence, the work domain for propagating one candidate circuit through micro-layer $\ell$ is
\begin{equation}
    (j,k)
    \in
    [m_\ell] \times [K],
\label{eq:single_candidate_gate_word_domain}
\end{equation}
corresponding to $m_\ell K$ mutually independent gate--word updates. Different directed micro-layers must nevertheless be applied sequentially, since the input to a later layer may depend on support data modified by an earlier one.

Packing provides an additional form of bit-level parallelism within each local support update associated with a fixed CNOT and packed-word index. A single bitwise operation on one $W$-bit machine word simultaneously applies the corresponding support update to as many as $W$ Pauli terms. Thus, the matching decomposition exposes independent work across gates and packed words, while the packed representation allows each local update to process multiple Hamiltonian terms at once.

Repeated objective evaluation requires the same propagation for multiple candidate masks and thus introduces a third independent dimension. Let
\begin{equation}
    \mathbf b^{(\nu)}
    \in
    \{0,1\}^{M},
    \qquad
    \nu\in[B_{\mathrm{eval}}],
\end{equation}
denote $B_{\mathrm{eval}}$ circuit masks evaluated together. Since candidate mappings are mutually independent, the work domain of micro-layer $\ell$ becomes
\begin{equation}
    (\nu,j,k)
    \in
    [B_{\mathrm{eval}}]
    \times
    [m_\ell]
    \times
    [K],
\label{eq:candidate_gate_word_domain}
\end{equation}
and therefore contains $B_{\mathrm{eval}} \, m_\ell \, K$ independent local updates. Candidate batching thus extends the parallel work exposed by the matching-layer and packed representations without changing the sequential ordering of the micro-layers.

\begin{figure}[t]
    \centering
    \IfFileExists{Fig3.pdf}{\includegraphics[width=0.82\linewidth]{Fig3.pdf}}{\includegraphics[width=0.82\linewidth]{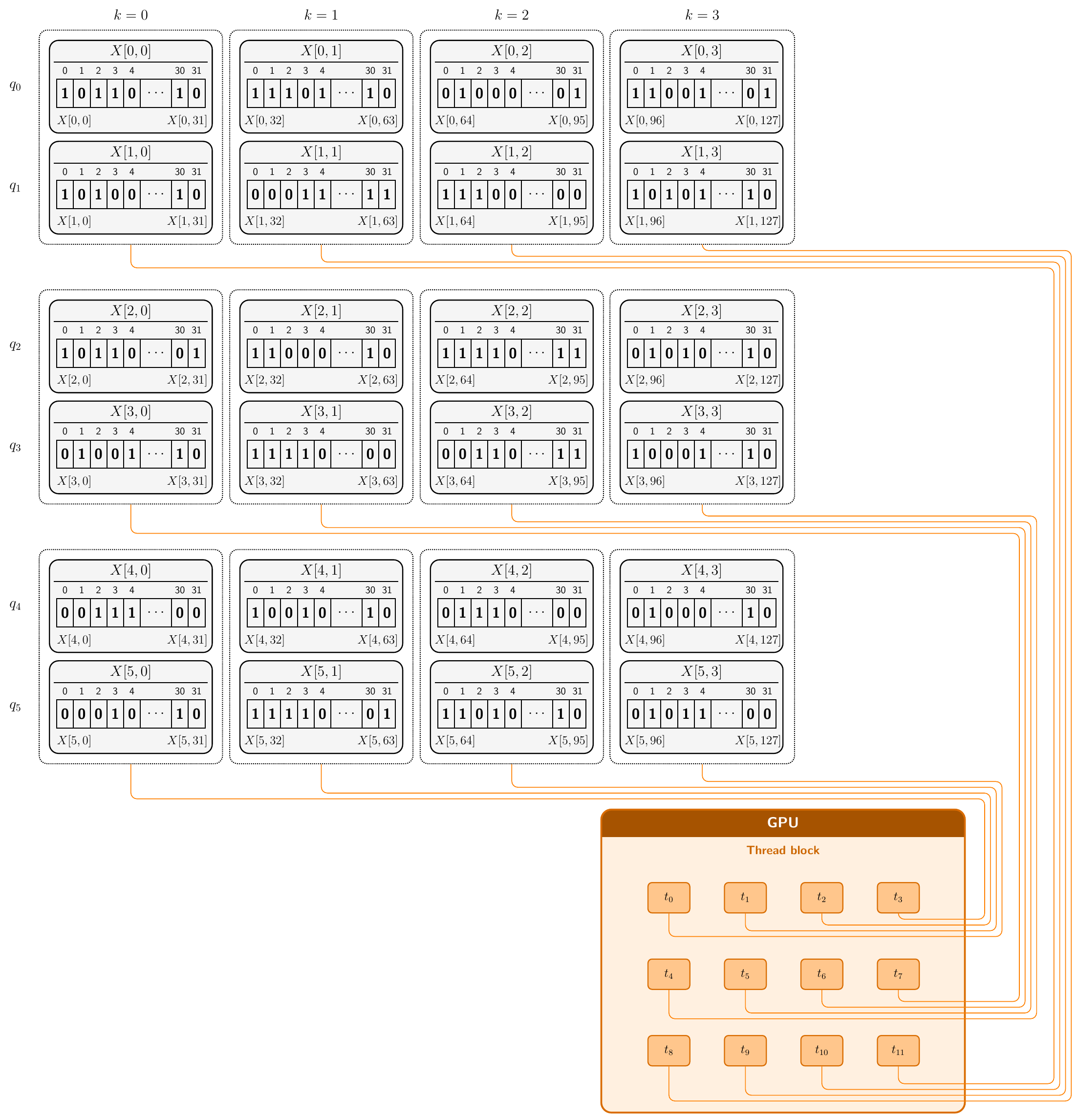}}
    \caption{Qubit-first packed layout used by the GPU evaluator. Each word stores support bits for $W$ Pauli terms at a fixed qubit index. Neighboring threads process neighboring word indices.}
    \label{fig:memory_layout}
\end{figure}

The resulting three-dimensional work domain is naturally suited to single-instruction, multiple-thread (SIMT) architectures. The qubit-first packed layout introduced in Sec.~\ref{subsec:packed_representation} and illustrated in Fig.~\ref{fig:memory_layout} aligns the memory representation with this work decomposition: the word index $k$ is contiguous within each qubit row, so processing elements assigned to consecutive word indices access consecutive locations in the corresponding control and target rows. On GPU architectures, this access pattern permits the corresponding global-memory access to be coalesced.

For a schedule containing $M$ candidate CNOT positions, propagation of one circuit mask performs
\begin{equation}
    O\left(
    M
    \left\lceil\frac{T}{W}\right\rceil
    \right)
\label{eq:packed_propagation_complexity}
\end{equation}
machine-word updates. Since $M=2D|E_{\mathrm{ans}}|$, the corresponding work for a $D$-round matching schedule is
\begin{equation}
O\left(
D|E_{\mathrm{ans}}|
\left\lceil\frac{T}{W}\right\rceil
\right).
\end{equation}
These bounds describe the total propagation work rather than the parallel execution time. The directed micro-layers remain sequential and, therefore, determine the propagation critical path.

\subsection{Objective-Specific Reductions}
\label{subsec:parallel_objective_reductions}

After the complete circuit schedule has been propagated, the resulting support arrays are reduced according to the objectives defined in Sec.~\ref{sec:optimization_objectives}.

For the structural objectives, the evaluator first constructs the exact per-term Pauli weights
\begin{equation}
\left\{
w\!\left(P_\mu^{(\nu)}\right)
\right\}_{\mu=1}^{T}
\end{equation}
for every candidate $\nu$. Their mean, maximum, or coefficient-weighted mean is then evaluated according to Eqs.~\eqref{eq:mean_pauli_weight}--\eqref{eq:coefficient_weighted_pauli_weight}. The coefficient magnitudes are invariant under the CNOT transformations and are therefore fixed throughout the candidate evaluation.

For the hardware-aware objective, the shortest-path distances associated with the fixed hardware graph and placement are precomputed before repeated evaluation. Each propagated Pauli support is then reduced to its term-wise MST routing cost using the construction of Sec.~\ref{subsec:mst_routing_interpretation}, followed by the corresponding Hamiltonian-level aggregation. Candidate--term pairs are independent during this reduction, although the MST computation requires the support geometry rather than only its cardinality and is therefore more expensive than the structural reductions.

The evaluator thereby maps a collection of discrete circuit masks directly to their exact objective values,
\begin{equation}
\left(
\vec b^{(1)},\ldots,\vec b^{(B_{\mathrm{eval}})}
\right)
\longmapsto
\left(
\mathcal L(\vec b^{(1)}),\ldots,
\mathcal L(\vec b^{(B_{\mathrm{eval}})})
\right).
\label{eq:parallel_loss_evaluator}
\end{equation}
These values form the interface to the optimization procedure described in the next section.

\section{Stochastic Optimization over Circuit Masks}
\label{sec:stochastic_optimization}

\subsection{Distribution over Exact Circuits}
\label{subsec:stochastic_circuit_distribution}

The deterministic problem associated with a circuit schedule is
\begin{equation}
\min_{\vec b\in\{0,1\}^M}\mathcal L(\vec b),
\qquad
\mathcal L(\vec b)
=
\operatorname{Cost}
\left(
C(\vec b)H_{\mathrm{ref}}C(\vec b)^\dagger;\xi
\right).
\label{eq:discrete_mask_problem}
\end{equation}
The gate mask is discrete, so $\mathcal L$ has no derivative with respect to $\vec b$.

We associate a logit $\theta_j\in\mathbb R$ with every candidate gate and set
\begin{equation}
p_j
=
\sigma(\theta_j)
=
\frac{1}{1+e^{-\theta_j}}.
\label{eq:gate_probability}
\end{equation}
The factorized Bernoulli distribution over masks is
\begin{equation}
p_\theta(\vec b)
=
\prod_{j=1}^{M}
p_j^{b_j}(1-p_j)^{1-b_j}.
\label{eq:factorized_bernoulli_distribution}
\end{equation}
The mask distribution induces distributions over the matrices $G(\vec b)$ and encodings $\phi_{\vec b}$ through Eq.~\eqref{eq:mask_binary_matrix}.

The stochastic objective is
\begin{equation}
\mathcal J(\theta)
=
\mathbb E_{\vec b\sim p_\theta}
\left[
\mathcal L(\vec b)
\right]
=
\sum_{\vec b\in\{0,1\}^M}
\mathcal L(\vec b)
\prod_{j=1}^{M}
p_j^{b_j}(1-p_j)^{1-b_j}.
\label{eq:expected_stochastic_objective}
\end{equation}
Every forward evaluation is performed on an exact CNOT circuit. The continuous parameters describe only the sampling distribution.

\begin{proposition}[Relation to the discrete problem]
\label{prop:stochastic_discrete_relation}
Assume that $\mathcal L$ is finite on $\{0,1\}^M$. Then $\mathcal J$ is real analytic on $\mathbb R^M$ and
\begin{equation}
\inf_{\theta\in\mathbb R^M}\mathcal J(\theta)
=
\min_{\vec b\in\{0,1\}^M}\mathcal L(\vec b).
\label{eq:stochastic_infimum_discrete_minimum}
\end{equation}
\end{proposition}

\begin{proof}
Equation~\eqref{eq:expected_stochastic_objective} is a finite sum of products of sigmoid functions and is real analytic. It is also a convex combination of the values $\mathcal L(\vec b)$, so
\[
\mathcal J(\theta)
\ge
\min_{\vec b}\mathcal L(\vec b)
\]
for every finite $\theta$. Let $\vec b^\star$ minimize $\mathcal L$. Choose a sequence of logits for which $\theta_j\rightarrow+\infty$ when $b_j^\star=1$ and $\theta_j\rightarrow-\infty$ when $b_j^\star=0$. The corresponding distributions converge to the point mass at $\vec b^\star$, and $\mathcal J(\theta)\rightarrow\mathcal L(\vec b^\star)$.
\end{proof}

For finite logits, every mask has positive probability. Unless all masks have the same loss, the infimum in Eq.~\eqref{eq:stochastic_infimum_discrete_minimum} is not attained at a finite point. The proposition does not give a global convergence guarantee for the numerical optimizer. It only shows that the stochastic objective is consistent with the underlying discrete minimum in the limit.

\subsection{ARM Gradient Estimator}
\label{subsec:arm_estimator}

Let
\[
\vec u=(u_1,\ldots,u_M),
\qquad
u_j\overset{\mathrm{i.i.d.}}{\sim}\operatorname{Uniform}(0,1).
\]
Using the same uniform vector, define two masks
\begin{equation}
b_j^+(\vec u;\theta)
=
\mathbf 1[u_j>\sigma(-\theta_j)],
\qquad
b_j^-(\vec u;\theta)
=
\mathbf 1[u_j<\sigma(\theta_j)].
\label{eq:arm_masks_revised}
\end{equation}
Since $\sigma(-\theta_j)=1-\sigma(\theta_j)$, both masks have marginal distribution $p_\theta$. They are coupled through the common random vector $\vec u$.

For the factorized Bernoulli distribution in Eq.~\eqref{eq:factorized_bernoulli_distribution}, the ARM identity of \citet{Yin2019arm} is
\begin{equation}
\nabla_\theta\mathcal J(\theta)
=
\mathbb E_{\vec u}
\left[
\left(
\mathcal L(\vec b^+(\vec u;\theta))
-
\mathcal L(\vec b^-(\vec u;\theta))
\right)
\left(
\vec u-\frac{1}{2}\vec 1
\right)
\right].
\label{eq:arm_identity_revised}
\end{equation}
Here $\vec 1\in\mathbb R^M$ is the all-ones vector, and the multiplication in Eq.~\eqref{eq:arm_identity_revised} is componentwise. A batch of $S$ independent uniform vectors gives the estimator
\begin{equation}
\widehat{\nabla_\theta\mathcal J(\theta)}
=
\frac{1}{S}
\sum_{s=1}^{S}
\left(
\mathcal L(\vec b^+(\vec u^{(s)};\theta))
-
\mathcal L(\vec b^-(\vec u^{(s)};\theta))
\right)
\left(
\vec u^{(s)}-\frac{1}{2}\vec 1
\right).
\label{eq:arm_batch_estimator_revised}
\end{equation}
This Monte Carlo estimator is unbiased and requires two exact circuit evaluations per sample.

\subsection{Training Procedure}
\label{subsec:training_procedure}

We use Adam to update the logits \citep{KingmaBa2015}. Let $\widehat{\vec g}_n$ denote the estimator in Eq.~\eqref{eq:arm_batch_estimator_revised} at iteration $n$, and let $\odot$ denote componentwise multiplication. We set $\vec m_0=\vec v_0=\vec 0$ and choose $0\le\beta_1,\beta_2<1$. The moment estimates are
\begin{align}
\vec m_n
&=
\beta_1\vec m_{n-1}
+
(1-\beta_1)\widehat{\vec g}_n,
\label{eq:adam_first_moment}\\
\vec v_n
&=
\beta_2\vec v_{n-1}
+
(1-\beta_2)
\widehat{\vec g}_n\odot\widehat{\vec g}_n,
\label{eq:adam_second_moment}
\end{align}
with bias corrections
\begin{equation}
\widehat{\vec m}_n
=
\frac{\vec m_n}{1-\beta_1^n},
\qquad
\widehat{\vec v}_n
=
\frac{\vec v_n}{1-\beta_2^n}.
\label{eq:adam_bias_correction}
\end{equation}
The logit update is
\begin{equation}
\theta_n
=
\theta_{n-1}
-
\eta
\frac{\widehat{\vec m}_n}
{\sqrt{\widehat{\vec v}_n}+\epsilon},
\label{eq:adam_logit_update}
\end{equation}
where $\eta>0$ is the learning rate, $\epsilon>0$ is a numerical regularizer, and all vector operations are componentwise.

Let $N_{\mathrm{it}}$ be the number of optimization iterations, and let $\mathcal B_{\mathrm{eval}}$ collect all masks whose exact losses are evaluated. The output rule is part of the training procedure and must remain fixed across all methods and benchmark instances.
\begin{enumerate}
    \item Initialize the logits, the Adam moments, and an empty set $\mathcal B_{\mathrm{eval}}$.
    \item For each iteration $n=1,\ldots,N_{\mathrm{it}}$, sample $S$ independent vectors $\vec u^{(s)}\sim\operatorname{Uniform}(0,1)^M$.
    \item Construct the two masks $\vec b^{+,(s)}$ and $\vec b^{-,(s)}$ using Eq.~\eqref{eq:arm_masks_revised}. Evaluate both exact losses and add both masks to $\mathcal B_{\mathrm{eval}}$.
    \item Form the estimator in Eq.~\eqref{eq:arm_batch_estimator_revised} and update the logits using Eqs.~\eqref{eq:adam_first_moment}--\eqref{eq:adam_logit_update}.
    \item After the final iteration, evaluate the thresholded mask $\mathbf 1[\theta_{N_{\mathrm{it}}}\ge0]$ and add it to $\mathcal B_{\mathrm{eval}}$.
    \item Return
    \begin{equation}
    \vec b_{\mathrm{out}}
    \in
    \operatorname*{arg\,min}_{\vec b\in\mathcal B_{\mathrm{eval}}}
    \mathcal L(\vec b).
    \label{eq:best_observed_output_rule}
    \end{equation}
\end{enumerate}

The output is the best exact circuit evaluated during the prescribed run, with the thresholded circuit included as one additional candidate. It is no worse than the best circuit already evaluated during training and avoids a possible loss increase from thresholding alone.

Every deterministic mask in the chosen circuit schedule is a limiting case of the product Bernoulli family. For nondegenerate probabilities, however, the model treats the gate choices independently and cannot represent their correlations. Sampling can still discover useful gate combinations, but a structured distribution could model coordinated patterns directly.

\subsection{Relation to Continuous Gate Relaxations}
\label{subsec:continuous_relaxations}

The stochastic parameters do not replace CNOT gates by continuous operations. Every sampled forward circuit belongs to the original discrete family. A continuous XOR surrogate instead propagates real-valued first moments. After several random gates, the support bits become correlated, and their means do not in general determine the expectation of a nonlinear final loss. Our method evaluates $\mathcal L(\vec b)$ on exact sampled circuits and estimates the gradient of the exact expectation in Eq.~\eqref{eq:expected_stochastic_objective}.

\section{Experimental Protocol}
\label{sec:experimental_protocol}

\subsection{Benchmark Hamiltonians and Mode-Ordering Conventions}
\label{subsec:benchmark_hamiltonians}

We consider two-dimensional Fermi--Hubbard models and molecular electronic-structure Hamiltonians, representing two widely studied and structurally distinct settings for fermionic quantum simulation: lattice many-body models with local interactions and \emph{ab initio} electronic-structure problems.

Before applying a fermion--to--qubit mapping, we fix an ordering of the physical fermionic modes. Let $\Lambda$ denote the set of modes of a benchmark Hamiltonian, with $|\Lambda| = N$. A \emph{fermionic mode ordering} is a bijection
\begin{equation}
    \eta: \Lambda \longrightarrow [N],
    \label{eq:mode_ordering}
\end{equation}
which assigns each physical mode to a position in the ordered fermionic register. The choice of $\eta$ does not change the physical fermionic Hamiltonian when the mode labels are permuted consistently, but it can change the Pauli representation produced by an order-dependent fermion--to--qubit mapping. We therefore treat the mode ordering as a benchmark convention distinct from both the fermion--to--qubit encoding and the subsequent logical-to-physical qubit placement. The natural form of $\eta$ differs between the lattice and molecular benchmarks, as described below. Explicit definitions of all ordering conventions are given in Appendix~\ref{app:mode_orderings}.

\subsubsection{Two-Dimensional Fermi--Hubbard Model}
\label{subsec:hubbard_benchmarks}

Let
\begin{equation}
    \mathcal S
    =
    \{1, \ldots, L_x\}
    \times
    \{1, \ldots, L_y\}
\end{equation}
denote the sites of an $L_x \times L_y$ rectangular lattice and let $\Sigma = \{\uparrow, \downarrow\}$ denote the two spin components. The physical fermionic modes are therefore
\begin{equation}
    \Lambda_{\mathrm{FH}}
    =
    \mathcal{S} \times \Sigma,
    \qquad
    N = 2 L_x L_y.
\end{equation}

We consider the spinful Fermi--Hubbard Hamiltonian
\begin{equation}
    H_{\mathrm{FH}} =
    -t
    \sum_{\langle r,r'\rangle, \, \sigma \in \Sigma}
    \left(
    a_{r,\sigma}^{\dagger} a_{r',\sigma}
    +
    a_{r',\sigma}^{\dagger} a_{r,\sigma}
    \right)
    +
    U
    \sum_{r \in \mathcal{S}}
    n_{r,\uparrow} n_{r,\downarrow},
    \label{eq:fermi_hubbard_hamiltonian}
\end{equation}
where $n_{r,\sigma} = a_{r,\sigma}^{\dagger} a_{r,\sigma}$ and $\langle r,r'\rangle$ denotes an unordered pair of nearest-neighbor sites.
Unless stated otherwise, we use open boundary conditions, $t=1$, and $U=4$.

For the Fermi--Hubbard model, we construct the full mode ordering $\eta$ from two independent conventions. A \emph{site ordering}
\begin{equation}
    s: \mathcal{S} \longrightarrow [L_x L_y]
\end{equation}
assigns the lattice sites to positions along a one-dimensional sequence, while a \emph{spin ordering} determines how the two spin components are arranged within the resulting fermionic register. We consider row-major and snake site orderings in combination with interleaved and blocked spin orderings. The resulting four deterministic mode orderings are defined explicitly in Appendix~\ref{app:mode_orderings}. The ordering used in each numerical comparison is stated together with the corresponding benchmark configuration.

\subsubsection{Molecular Electronic-Structure Hamiltonians}
\label{subsec:molecular_benchmarks}

For the molecular benchmarks, we consider electronic-structure Hamiltonians in a molecular-orbital basis,
\begin{equation}
    H_{\mathrm{mol}}
    =
    \sum_{pq} h_{pq} a_p^\dagger a_q
    +
    \frac{1}{2}
    \sum_{pqrs} h_{pqrs}
    a_p^\dagger a_q^\dagger a_r a_s,
    \label{eq:molecular_hamiltonian}
\end{equation}
where the mode labels refer directly to spin orbitals in the chosen molecular-orbital basis. In contrast to the Fermi--Hubbard model, there is no underlying lattice-site ordering, and we therefore do not introduce a separate decomposition into site and spin orderings.

The molecular Hamiltonians are generated with PySCF through Qiskit Nature. We retain the molecular-orbital ordering returned by the PySCF calculation and use the default blocked spin-orbital convention of Qiskit Nature: the $\alpha$-spin orbitals precede the $\beta$-spin orbitals. Thus, for $K$ molecular orbitals indexed according to the PySCF output, the corresponding fermionic register has the ordering
\begin{equation}
    (1,\alpha), (2,\alpha), \ldots, (K,\alpha), (1,\beta),(2,\beta), \ldots, (K,\beta).
\end{equation}

In addition to the native Qiskit ordering, we optimize the fermionic mode ordering for selected molecular benchmarks by solving a quadratic assignment problem (QAP) \citep{Chiew_2025_QAP}. For the general molecular Hamiltonian, we reduce the higher-order interaction structure to pairwise mode weights by accumulating the contributions of each fermionic term over the mode pairs in its support, and combine these weights with the mapping-dependent Pauli-weight cost used in the QAP.

No additional orbital permutation is applied unless explicitly stated. The precise molecular geometries, charge and multiplicity, basis set, electronic-structure method, active-space or frozen-orbital treatment, and software versions used for each benchmark instance are given in Appendix~\ref{app:molecular_benchmarks}.

\subsection{Fermion--to--Qubit Mappings and Baselines}
\label{subsec:experimental_baselines}

We compare the learned mappings against a set of established fixed and adaptive fermion--to--qubit mappings. As standard baselines, we consider the Jordan--Wigner (JW), Bravyi--Kitaev (BK), parity, and ternary-tree (TT) encodings. These mappings make different choices for distributing occupation and parity information across the qubit register and provide fixed reference constructions that do not adapt to the specific Hamiltonian or target hardware.

As a Hamiltonian-aware structural baseline, we include the Hamiltonian-Adaptive Ternary Tree (HATT) mapping \citep{HATT}. HATT constructs a ternary-tree mapping specifically for the input fermionic Hamiltonian, with the objective of reducing the Pauli weight of the resulting qubit Hamiltonian. It is therefore directly relevant to the structural benchmarks considered here. HATT does not separately optimize the maximum or coefficient-weighted Pauli-weight objectives introduced in Sec.~\ref{sec:optimization_objectives}. These quantities are evaluated on the mapping produced by its Pauli-weight optimization.

For the hardware-aware benchmarks, we additionally compare against the Bonsai mapping \citep{Bonsai}. Bonsai constructs ternary-tree mappings directly from the connectivity graph of the target quantum device, with the aim of reducing routing and SWAP overhead while retaining favorable Pauli-weight and mode-localization properties. Its construction therefore requires an explicit hardware topology and is intended to exploit precisely the connectivity information that is absent from the purely structural benchmarks. We consequently include Bonsai only when a hardware graph is part of the benchmark specification.

\subsection{Optimization Protocol}
\label{subsec:arm_optimization_protocol}

In the following numerical comparisons, we use the abbreviation SIC (stochastic invertible circuits) to denote mappings obtained using our method.

We use the Jordan--Wigner mapping as the reference encoding in all optimization runs. For the Fermi--Hubbard benchmarks, the reference Hamiltonian uses the snake site ordering with blocked spin ordering, while the molecular benchmarks retain the fixed PySCF/Qiskit Nature mode ordering defined in Appendix~\ref{app:mode_orderings}. Structural objectives are optimized with the line-brickwall CNOT ansatz. In the hardware-aware benchmarks, the ansatz connectivity is instead adapted to the target hardware graph as described in Sec.~\ref{subsec:hardware_configuration}.

The number of ansatz rounds is adapted to the size of the benchmark instance.
We determine this dependence in the empirical depth-calibration study of Appendix~\ref{app:depth_calibration}, where the saturation depth $D_{99}$ is defined as the smallest number of rounds recovering at least $99\%$ of the
best improvement observed over the investigated depth and sampling range.

For a fixed circuit family, we estimate gradients with respect to the Bernoulli logits using ARM and update the logits using Adam, as described in Secs.~\ref{subsec:arm_estimator} and~\ref{subsec:training_procedure}. The stochastic optimizer configuration is determined in the independent hyperparameter calibration of Appendix~\ref{app:arm_hyperparameters}.

Each adaptive mapping run is subject to a wall-clock limit of $3600\,\mathrm{s}$ and a maximum of 300 optimizer iterations. We run each configuration with 5 independent optimizer seeds. Within each run, we return the lowest-cost exact circuit encountered according to Eq.~\eqref{eq:best_observed_output_rule}. Complete run configurations, seed lists, derived parameter counts, hardware details, and software versions are reported in Appendix~\ref{app:arm_run_configuration}.

\subsection{Hardware-Aware Benchmark Configuration}
\label{subsec:hardware_configuration}

Pauli weight alone does not capture how the support of a mapped operator is distributed over a device with restricted connectivity. We therefore also evaluate the mappings using the hardware-aware objectives introduced in Sec.~\ref{subsec:mst_routing_interpretation}, on fixed hardware connectivity graphs and with fixed logical-to-physical qubit placements.

\subsubsection{Hardware Connectivity Graphs}
We consider two representative connectivity topologies that are commonly used in quantum-computing studies and are motivated by existing quantum hardware. They cover different levels and structures of qubit connectivity, while also allowing us to examine the role of geometric compatibility between the hardware and the physical model.
\begin{enumerate}
    \item \textbf{Rectangular nearest-neighbor grids} represent regular two-dimensional local connectivity and, for the Fermi--Hubbard model, allow the qubit connectivity to follow the spatial structure of the lattice.
    \item \textbf{Heavy-hex graphs} provide a sparse hardware-motivated topology that does not directly follow the geometry of either benchmark Hamiltonian. This comparison therefore lets us separate improvements associated with increased connectivity from those that benefit specifically from a correspondence between hardware and model geometry.
\end{enumerate}

The hardware graph is chosen deterministically from the number $N$ of fermionic modes. For an $L_x \times L_y$ spinful Fermi--Hubbard model, the rectangular hardware graph has dimensions
\begin{equation}
    L_y \times 2L_x ,
\end{equation}
and therefore contains exactly $N=2L_xL_y$ physical qubits. For molecular Hamiltonians, which have no inherent lattice geometry, we use a near-square rectangular grid with
\begin{equation}
    C = \left\lceil\sqrt{N}\right\rceil,
    \qquad
    R = \left\lceil \frac{N}{C}\right\rceil ,
\end{equation}
so that $RC \geq N$. For heavy-hex connectivity, we choose the smallest supported heavy-hex graph with at least $N$ physical qubits. The fully connected topology uses $K_N$.
Exact graph sizes for all benchmark instances are given in
Appendix~\ref{app:hardware_configuration_details}.

\subsubsection{Logical-to-Physical Qubit Placement}
Hardware-aware metrics additionally require an explicit logical-to-physical placement
\begin{equation}
    \pi: [N] \hookrightarrow V_{\mathrm{hw}} .
    \label{eq:logical_physical_placement}
\end{equation}
We keep this placement fixed when comparing fermion--to--qubit mappings on the same hardware instance rather than jointly optimized with the encoding. For the Fermi--Hubbard model, it is useful to distinguish the physical embedding of fermionic modes from their register ordering. Let $\rho$ assign each physical mode $(r,\sigma)$ to a hardware vertex and let $\eta$ denote the mode ordering defined in Sec.~\ref{subsec:benchmark_hamiltonians}. The corresponding placement of
register qubit $i$ is
\begin{equation}
    \pi_\eta(i)
    =
    \rho\!\left(\eta^{-1}(i)\right).
    \label{eq:ordering_induced_placement}
\end{equation}
Thus, changing the mode ordering changes the logical register labels but does not change the physical embedding of the underlying fermionic modes.

For the rectangular Fermi--Hubbard benchmark, we use a site-pair embedding: the spin-up and spin-down modes belonging to the same lattice site occupy adjacent physical qubits on the hardware.
For molecular Hamiltonians, no analogous physical site embedding is available. We therefore place the fixed molecular spin-orbital register along a deterministic snake traversal of the rectangular grid. On heavy-hex topologies, the active register is placed on a deterministic connected breadth-first traversal of the hardware graph. The precise placement rules and tie-breaking conventions are given in
Appendix~\ref{app:hardware_configuration_details}.

\subsubsection{Hardware-Adapted CNOT Ansatz and Matching Schedules}
The target hardware topology also determines the CNOT ansatz used in the search. Given a placement $\pi$, we define the logical ansatz graph
\begin{equation}
    G_{\mathrm{ans}}
    =
    \bigl([N],E_{\mathrm{ans}}\bigr),
\end{equation}
with
\begin{equation}
    \{i,j\}\in E_{\mathrm{ans}}
    \quad\Longleftrightarrow\quad
    \{\pi(i),\pi(j)\}\in E_{\mathrm{hw}} .
    \label{eq:hardware_induced_ansatz_graph}
\end{equation}
Hence, every candidate CNOT in the learned mapping acts between qubits that are adjacent under the fixed physical placement. The edges of $G_{\mathrm{ans}}$ are decomposed into disjoint matchings using the graph-native construction of Sec.~\ref{subsec:matching_layer_cnot_family}. Rectangular grids use the checkerboard decomposition specified in Appendix~\ref{app:grid_checkerboard_schedule}, while for the heavy-hex connectivity graph, we use the construction in Appendix~\ref{app:heavy_hex_matching_schedule}. Although possible, unused physical qubits on oversized hardware graphs are not included as auxiliary qubits in the learned mapping in these experiments.

\subsection{Trotter Synthesis and Compilation Protocol}
\label{subsec:trotter_compilation}

To evaluate how the fermion--to--qubit mapping affects the Hamiltonian simulation cost, we synthesize the same first-order Trotter step for every mapping using a fixed hardware-aware circuit construction. We therefore fix the decomposition and ordering of the fermionic Hamiltonian before applying the mapping, together with the subsequent placement, Pauli-rotation synthesis, routing, and compiler settings.

For a mapped Hamiltonian
\begin{equation}
    H_q
    =
    \sum_{\mu=1}^{T}
    \alpha_\mu P_\mu ,
\end{equation}
we synthesize one first-order Lie--Trotter step,
\begin{equation}
    U_{\mathrm{LT}}(\Delta t)
    =
    \prod_{\mu=1}^{T}
    \exp\!\left(-i\Delta t\, \alpha_\mu P_\mu\right),
    \label{eq:lie_trotter_step}
\end{equation}
with $\Delta t=0.1$.

The ordering of the Trotter factors is derived from a fixed decomposition of the original fermionic source Hamiltonian rather than from the mapped Pauli labels. This ensures that all fermion--to--qubit mappings are evaluated using the same underlying product formula, and differences in the resulting circuits can be attributed to the encoded representation and its subsequent synthesis rather than to a different Trotterization. The source decomposition and ordering rules for the Fermi--Hubbard and molecular Hamiltonians are specified in Appendix~\ref{app:trotter_compilation_details}.

Each Pauli exponential is synthesized directly on the hardware graph. After applying the fixed logical-to-physical placement of Sec.~\ref{subsec:hardware_configuration}, we construct a deterministic tree connecting the physical support of the Pauli string. The required parity is computed along this tree, followed by the corresponding $R_Z$ rotation and the inverse parity computation. All two-qubit gates therefore act on edges of the hardware graph, and no additional routing is performed. The tree construction and Pauli-rotation circuit are specified in Appendix~\ref{app:trotter_compilation_details}.

The resulting circuit is translated to the common $\{R_Z,SX,X,\mathrm{CX}\}$ basis and compiled using Qiskit. We use optimization level~1 and disable routing, so that the compiler may perform local simplifications without changing the prescribed placement or introducing SWAP networks. No barriers are inserted between successive Pauli rotations. We record the circuit before compiler
optimization as well as the resulting compiled circuit. Transpiler randomness is evaluated using a fixed set of seeds, with compiler results aggregated separately for each learned mapping.

Our primary circuit metrics are the number of CNOT (CX) gates and the two-qubit circuit depth. We benchmark only the Trotterized evolution generated by the mapped Hamiltonian. State preparation, measurement, and any explicit
encoding or decoding circuits are not included, but could serve as interesting optimization metrics in future work.

\section{Results}
\label{sec:results}

We organize the numerical results around four questions. First, we ask whether optimization over exact reversible encodings can improve structural properties of the mapped Hamiltonian relative to established fermion--to--qubit mappings. Second, we examine how the optimization behaves as the Hamiltonian and search space scale. Third, we test whether adapting the mapping to the hardware connectivity reduces the resource requirements of the fixed Trotter workflow introduced in Sec.~\ref{subsec:trotter_compilation}. Finally, we investigate how closely the hardware-aware surrogate objective predicts the resource costs of the synthesized and compiled circuits.

\subsection{Structural optimization of fermion--to--qubit mappings}
\label{subsec:results_structural}
We first consider whether optimizing the encoding improves the structural locality of the mapped Hamiltonian. We evaluate mean Pauli weight, coefficient-weighted mean Pauli weight, and maximum Pauli weight, with each objective optimized separately. The Fermi--Hubbard benchmarks provide a regular lattice family whose register size can be increased systematically, while the molecular benchmarks provide denser and less geometrically regular Hamiltonians in both the STO-3G and 6-31G basis sets. The resulting mappings generally differ across objectives.

Table~\ref{tab:hubbard_static_condensed} summarizes the Fermi--Hubbard results. To compare the mapping families rather than individual mode enumerations, the table reports, for each mapping, the best value obtained over the prescribed enumerations considered in the benchmark. Our method reduces both mean Pauli weight and coefficient-weighted mean Pauli weight relative to the strongest available reference mapping at every reported lattice size. The reductions in mean Pauli weight range from approximately $1.6\%$ to $9.5\%$, while the coefficient-weighted reduction ranges from approximately $0.5\%$ to $10.3\%$. These improvements persist up to the $25\times25$ lattice, corresponding to $1250$ fermionic modes, although the relative gain becomes smaller for the largest instances. For maximum Pauli weight, our method improves on the best reference only for the $10\times10$ instance and matches it at the remaining sizes. Thus, within the investigated search budget, the optimization produces substantially more consistent gains in average support than in the worst-case Pauli support.
\begin{table*}[htbp]
    \caption{
        Structural mapping results for the two-dimensional Fermi--Hubbard model. For each mapping family and objective, the best deterministic mode enumeration is shown. Boldface and underlining denote the best and second-best distinct result, respectively, for each instance and objective. The final column gives the percentage reduction for the mapping labeled SIC relative to the best reference
        result.
    }
    \label{tab:hubbard_static_condensed}

    \begingroup
    \setlength{\tabcolsep}{5pt}
    \renewcommand{\arraystretch}{1.05}

    \centering
    \tablebodyfont
    \begin{adjustbox}{max width=\linewidth}
    \begin{tabular}{lrrlrrrrrrr}
    \toprule

        System
        & $N$
        & $T$
        & Objective
        & JW
        & BK
        & TT
        & Parity
        & HATT
        & SIC
        & $\Delta_{\mathrm{SIC}}$
        \\

        \midrule

        $5{\times}5$
        & 50
        & 235
        & Mean PW
        & \underline{3.149}
        & 3.753
        & 3.630
        & 3.557
        & 3.936
        & \textbf{2.983}
        & 5.3\%
        \\

        &
        &
        & wMean PW
        & \underline{2.710}
        & 3.471
        & 3.377
        & 3.335
        & 3.442
        & \textbf{2.697}
        & 0.5\%
        \\

        &
        &
        & Max PW
        & \textbf{6}
        & 11
        & 8
        & \underline{7}
        & 8
        & \textbf{6}
        & 0.0\%
        \\[0.3ex]

        \midrule

        $10{\times}10$
        & 200
        & 1020
        & Mean PW
        & 4.980
        & 4.514
        & \underline{4.143}
        & 5.369
        & \textemdash
        & \textbf{3.748}
        & 9.5\%
        \\

        &
        &
        & wMean PW
        & 4.152
        & 4.089
        & \underline{3.798}
        & 4.753
        & \textemdash
        & \textbf{3.407}
        & 10.3\%
        \\

        &
        &
        & Max PW
        & 11
        & 15
        & \underline{10}
        & 12
        & \textemdash
        & \textbf{9}
        & 10.0\%
        \\[0.3ex]

        \midrule

        $15{\times}15$
        & 450
        & 2355
        & Mean PW
        & 6.803
        & 4.932
        & \underline{4.463}
        & 7.183
        & \textemdash
        & \textbf{4.201}
        & 5.9\%
        \\

        &
        &
        & wMean PW
        & 5.584
        & 4.425
        & \underline{4.061}
        & 6.176
        & \textemdash
        & \textbf{3.803}
        & 6.4\%
        \\

        &
        &
        & Max PW
        & \underline{16}
        & 17
        & \textbf{12}
        & 17
        & \textemdash
        & \textbf{12}
        & 0.0\%
        \\[0.3ex]

        \midrule

        $20{\times}20$
        & 800
        & 4240
        & Mean PW
        & 8.623
        & 5.279
        & \underline{4.672}
        & 8.999
        & \textemdash
        & \textbf{4.597}
        & 1.6\%
        \\

        &
        &
        & wMean PW
        & 7.015
        & 4.702
        & \underline{4.229}
        & 7.602
        & \textemdash
        & \textbf{4.118}
        & 2.6\%
        \\

        &
        &
        & Max PW
        & 21
        & \underline{19}
        & \textbf{13}
        & 22
        & \textemdash
        & \textbf{13}
        & 0.0\%
        \\[0.3ex]

        \midrule

        $25{\times}25$
        & 1250
        & 6675
        & Mean PW
        & 10.442
        & 5.511
        & \underline{4.832}
        & 10.816
        & \textemdash
        & \textbf{4.753}
        & 1.6\%
        \\

        &
        &
        & wMean PW
        & 8.444
        & 4.886
        & \underline{4.357}
        & 9.029
        & \textemdash
        & \textbf{4.319}
        & 0.9\%
        \\

        &
        &
        & Max PW
        & 26
        & \underline{19}
        & \textbf{14}
        & 27
        & \textemdash
        & \textbf{14}
        & 0.0\%
        \\

    \bottomrule
    \end{tabular}
    \end{adjustbox}

    \endgroup
\end{table*}

The corresponding molecular results are shown in Tables~\ref{tab:molecular_static_condensed_sto3g} and~\ref{tab:molecular_static_condensed_631g}. The molecular benchmarks exhibit the same qualitative dependence on the chosen objective, but with greater variation across molecules. For mean Pauli weight, our method improves upon the strongest available reference for six of the seven molecules in each basis set, with H$_2$O being the exception in both STO-3G and 6-31G, where HATT attains the lower value. For coefficient-weighted mean Pauli weight, our method improves on or matches the strongest available reference throughout the reported molecular set, with the largest reductions occurring for NaF in STO-3G and O$_2$ in 6-31G. Improvements in maximum Pauli weight are again considerably less frequent. Our method reduces maximum Pauli weight for H$_2$ and LiH in STO-3G and matches the best available reference in the remaining STO-3G cases and all reported 6-31G cases.
\begin{table*}[htbp]
    \caption{
        Structural mapping results for the molecular benchmark instances in the STO-3G basis. For each mapping family and objective, the best deterministic mode enumeration is shown. Boldface and underlining denote the best and second-best distinct result, respectively, for each instance and objective. The final column gives the percentage reduction for the mapping labeled SIC relative to the best reference
        result.
    }
    \label{tab:molecular_static_condensed_sto3g}

    \begingroup
    \setlength{\tabcolsep}{5pt}
    \renewcommand{\arraystretch}{1.05}

    \centering
    \tablebodyfont
    \begin{adjustbox}{max width=\linewidth}
    \begin{tabular}{lrrlrrrrrrr}
    \toprule

        Molecule
        & $N$
        & $T$
        & Objective
        & JW
        & BK
        & TT
        & Parity
        & HATT
        & SIC
        & $\Delta_{\mathrm{SIC}}$
        \\

        \midrule

        H$_2$
        & 4
        & 14
        & Mean PW
        & \underline{2.286}
        & 2.429
        & 2.571
        & 2.429
        & \underline{2.286}
        & \textbf{1.857}
        & 18.8\%
        \\

        &
        &
        & wMean PW
        & \underline{1.771}
        & 2.324
        & 2.185
        & 2.293
        & \underline{1.771}
        & \textbf{1.685}
        & 4.9\%
        \\

        &
        &
        & Max PW
        & \underline{4}
        & \underline{4}
        & \underline{4}
        & \underline{4}
        & \underline{4}
        & \textbf{3}
        & 25.0\%
        \\[0.3ex]

        \midrule

        LiH
        & 12
        & 630
        & Mean PW
        & 4.724
        & \underline{4.505}
        & 5.286
        & 4.994
        & 4.524
        & \textbf{4.473}
        & 0.7\%
        \\

        &
        &
        & wMean PW
        & \textbf{2.179}
        & 2.769
        & 3.227
        & 3.172
        & \underline{2.749}
        & \textbf{2.179}
        & 0.0\%
        \\

        &
        &
        & Max PW
        & 10
        & 8
        & 8
        & 10
        & \underline{7}
        & \textbf{6}
        & 14.3\%
        \\[0.3ex]

        \midrule

        H$_2$O
        & 14
        & 1085
        & Mean PW
        & 5.788
        & 5.594
        & 5.720
        & 5.955
        & \textbf{5.031}
        & \underline{5.076}
        & $-0.9$\%
        \\

        &
        &
        & wMean PW
        & \textbf{1.974}
        & \underline{2.398}
        & 2.419
        & 2.885
        & 2.433
        & \textbf{1.974}
        & 0.0\%
        \\

        &
        &
        & Max PW
        & 12
        & 10
        & \underline{9}
        & 12
        & \textbf{8}
        & \textbf{8}
        & 0.0\%
        \\[0.3ex]

        \midrule

        CH$_4$
        & 18
        & 6891
        & Mean PW
        & 7.056
        & 7.071
        & \underline{6.711}
        & 7.186
        & 6.716
        & \textbf{6.298}
        & 6.2\%
        \\

        &
        &
        & wMean PW
        & \underline{3.485}
        & 4.078
        & 3.958
        & 4.486
        & 4.507
        & \textbf{3.430}
        & 1.6\%
        \\

        &
        &
        & Max PW
        & 18
        & \underline{12}
        & \textbf{10}
        & 18
        & \textbf{10}
        & \textbf{10}
        & 0.0\%
        \\[0.3ex]

        \midrule

        O$_2$
        & 20
        & 2950
        & Mean PW
        & 7.113
        & 7.296
        & 6.928
        & 7.235
        & \underline{6.682}
        & \textbf{6.263}
        & 6.3\%
        \\

        &
        &
        & wMean PW
        & \textbf{2.165}
        & \underline{2.946}
        & 2.988
        & 3.084
        & 3.243
        & \textbf{2.165}
        & 0.0\%
        \\

        &
        &
        & Max PW
        & 18
        & 13
        & \textbf{10}
        & 20
        & \underline{11}
        & \textbf{10}
        & 0.0\%
        \\[0.3ex]

        \midrule

        NaF
        & 28
        & 24262
        & Mean PW
        & 10.179
        & 9.007
        & 8.395
        & 10.264
        & \underline{7.964}
        & \textbf{7.683}
        & 3.5\%
        \\

        &
        &
        & wMean PW
        & \underline{2.901}
        & 3.283
        & 2.971
        & 3.741
        & 3.503
        & \textbf{2.661}
        & 8.3\%
        \\

        &
        &
        & Max PW
        & 28
        & 14
        & \textbf{11}
        & 28
        & \underline{12}
        & \textbf{11}
        & 0.0\%
        \\[0.3ex]

        \midrule

        CO$_2$
        & 30
        & 16169
        & Mean PW
        & 10.670
        & 8.904
        & \underline{8.228}
        & 10.749
        & 8.333
        & \textbf{7.917}
        & 3.8\%
        \\

        &
        &
        & wMean PW
        & \underline{3.299}
        & 3.852
        & 3.873
        & 4.124
        & 4.277
        & \textbf{3.219}
        & 2.4\%
        \\

        &
        &
        & Max PW
        & 29
        & \underline{14}
        & \textbf{11}
        & 29
        & \textbf{11}
        & \textbf{11}
        & 0.0\%
        \\

    \bottomrule
    \end{tabular}
    \end{adjustbox}

    \endgroup
\end{table*}
\begin{table*}[htbp]
    \caption{
        Structural mapping results for the molecular benchmark instances in the 6-31G basis. For each mapping family and objective, the best deterministic mode enumeration is shown. Boldface and underlining denote the best and second-best distinct result, respectively, for each instance and objective. The final column gives the percentage reduction for the mapping labeled SIC relative to the best reference
        result.
    }
    \label{tab:molecular_static_condensed_631g}

    \begingroup
    \setlength{\tabcolsep}{4.8pt}
    \renewcommand{\arraystretch}{1.05}

    \centering
    \tablebodyfont
    \begin{adjustbox}{max width=\linewidth}
    \begin{tabular}{lrrlrrrrrrr}
    \toprule

        Molecule
        & $N$
        & $T$
        & Objective
        & JW
        & BK
        & TT
        & Parity
        & HATT
        & SIC
        & $\Delta_{\mathrm{SIC}}$
        \\

        \midrule

        H$_2$
        & 8
        & 184
        & Mean PW
        & \underline{3.913}
        & 4.109
        & 4.337
        & 4.043
        & 4.174
        & \textbf{3.707}
        & 5.3\%
        \\

        &
        &
        & wMean PW
        & \textbf{2.120}
        & 2.998
        & 2.777
        & 2.893
        & \underline{2.669}
        & \textbf{2.120}
        & 0.0\%
        \\

        &
        &
        & Max PW
        & 8
        & \underline{7}
        & \underline{7}
        & 8
        & \textbf{6}
        & \textbf{6}
        & 0.0\%
        \\[0.3ex]

        \midrule

        LiH
        & 22
        & 8757
        & Mean PW
        & 8.183
        & 7.912
        & 7.401
        & 8.284
        & \underline{7.032}
        & \textbf{6.857}
        & 2.5\%
        \\

        &
        &
        & wMean PW
        & \underline{3.015}
        & 3.670
        & 3.718
        & 3.936
        & 3.682
        & \textbf{2.972}
        & 1.4\%
        \\

        &
        &
        & Max PW
        & 21
        & 13
        & \textbf{10}
        & 21
        & \underline{11}
        & \textbf{10}
        & 0.0\%
        \\[0.3ex]

        \midrule

        H$_2$O
        & 26
        & 12731
        & Mean PW
        & 9.286
        & 8.335
        & 7.698
        & 9.380
        & \textbf{7.119}
        & \underline{7.320}
        & $-2.8$\%
        \\

        &
        &
        & wMean PW
        & 4.339
        & 4.750
        & 4.453
        & 5.083
        & \underline{4.220}
        & \textbf{4.000}
        & 5.2\%
        \\

        &
        &
        & Max PW
        & 24
        & \underline{14}
        & \textbf{11}
        & 24
        & \textbf{11}
        & \textbf{11}
        & 0.0\%
        \\[0.3ex]

        \midrule

        CH$_4$
        & 34
        & 103763
        & Mean PW
        & 11.745
        & 9.608
        & \underline{8.922}
        & 11.803
        & \textemdash
        & \textbf{8.518}
        & 4.5\%
        \\

        &
        &
        & wMean PW
        & 7.038
        & 6.516
        & \underline{5.899}
        & 7.642
        & \textemdash
        & \textbf{5.782}
        & 2.0\%
        \\

        &
        &
        & Max PW
        & 34
        & \underline{15}
        & \textbf{12}
        & 34
        & \textemdash
        & \textbf{12}
        & 0.0\%
        \\[0.3ex]

        \midrule

        O$_2$
        & 36
        & 34654
        & Mean PW
        & 12.040
        & 10.171
        & \underline{8.991}
        & 12.097
        & \textemdash
        & \textbf{8.491}
        & 5.6\%
        \\

        &
        &
        & wMean PW
        & 5.351
        & 5.647
        & \underline{5.243}
        & 6.073
        & \textemdash
        & \textbf{4.622}
        & 11.8\%
        \\

        &
        &
        & Max PW
        & 36
        & \underline{16}
        & \textbf{12}
        & 36
        & \textemdash
        & \textbf{12}
        & 0.0\%
        \\[0.3ex]

        \midrule

        NaF
        & 44
        & 156978
        & Mean PW
        & 14.859
        & 11.381
        & \underline{10.043}
        & 14.910
        & \textemdash
        & \textbf{9.506}
        & 5.3\%
        \\

        &
        &
        & wMean PW
        & 4.860
        & 4.641
        & \underline{4.148}
        & 5.292
        & \textemdash
        & \textbf{4.056}
        & 2.2\%
        \\

        &
        &
        & Max PW
        & 44
        & \underline{17}
        & \textbf{13}
        & 44
        & \textemdash
        & \textbf{13}
        & 0.0\%
        \\[0.3ex]

        \midrule

        CO$_2$
        & 54
        & 183029
        & Mean PW
        & 17.756
        & 11.605
        & \underline{10.555}
        & 17.797
        & \textemdash
        & \textbf{10.435}
        & 1.1\%
        \\

        &
        &
        & wMean PW
        & 9.100
        & 6.692
        & \underline{6.549}
        & 9.741
        & \textemdash
        & \textbf{6.527}
        & 0.3\%
        \\

        &
        &
        & Max PW
        & 54
        & \underline{18}
        & \textbf{14}
        & 54
        & \textemdash
        & \textbf{14}
        & 0.0\%
        \\

    \bottomrule
    \end{tabular}
    \end{adjustbox}

    \endgroup
\end{table*}

The mode enumeration remains relevant even when the encoding itself is subsequently optimized. For example, in the molecular benchmarks, the QAP ordering lowers the mean Pauli weight achieved by our method for LiH/STO-3G from $4.825$ to $4.473$, whereas for NaF/STO-3G it changes the corresponding value from $7.683$ to $8.625$. The effect of changing the reference ordering is therefore not uniformly beneficial. The tables presented in this section consequently factor out this additional degree of freedom by summarizing the best prescribed mode enumeration for each mapping, while the complete results in Appendix~\ref{app:complete_results} show the dependence on the individual mode enumeration.

\subsection{Optimization across problem scales}
\label{subsec:results_scaling}

The two benchmark families probe different scaling regimes of the mapping search. In the Fermi--Hubbard study, increasing lattice size primarily increases the number of qubits, reaching $N=1250$ fermionic modes and $T=6675$ nonidentity Pauli terms for the $25\times25$ instance. The molecular benchmarks instead remain comparatively modest in $N$ while becoming much denser in the number of Pauli terms. For example, CO$_2$/6-31G contains $N=54$ modes and $T=183\,029$ retained terms. The successful optimization of instances in both regimes demonstrates that the framework can accommodate both wide encodings and Hamiltonians with large term counts.

\subsection{Hardware-aware optimization of Trotterization}
\label{subsec:results_hardware}

Next, we examine whether our method can incorporate information about the target hardware connectivity directly into the mapping objective. As a concrete hardware-dependent objective, we minimize the MST routing cost $C_{\mathrm{MST}}$ introduced in Sec.~\ref{subsec:trotter_compilation} and evaluate the resulting mappings within the fixed Trotter workflow defined there. In addition to $C_{\mathrm{MST}}$, we report the number of CNOTs and two-qubit depths before and after compilation. These quantities probe progressively different aspects of the implementation, from the connectivity-dependent surrogate we optimize to the resources of the synthesized and compiled circuits. Tables~\ref{tab:trotter_hubbard_main} and~\ref{tab:trotter_molecular_main} summarize the results on the grid and heavy-hex coupling graphs, while the complete results including the performance of baseline mappings are again given in Appendix~\ref{app:complete_results}.
\begin{table*}[htbp]
\caption{
    Hardware-aware Trotter resource comparison for the Fermi--Hubbard
    benchmark instances.
    SIC--MST denotes mappings learned by minimizing the MST routing cost.
    $C_{\mathrm{MST}}$ denotes the unweighted total MST surrogate,
    $N_{\mathrm{CX}}$ the compiled CX count, and
    $D_{2q}$ the compiled two-qubit depth.
    Best and second-best values among the available methods shown are
    indicated by boldface and underlining, respectively.
    A dash denotes an unavailable result.
}
\label{tab:trotter_hubbard_main}

\begingroup
\setlength{\tabcolsep}{3pt}
\renewcommand{\arraystretch}{1.04}

\centering
\tablebodyfont
\begin{adjustbox}{max width=\linewidth}
\begin{tabular}{llrrrrrr}
\toprule

&
&
\multicolumn{3}{c}{Grid}
&
\multicolumn{3}{c}{Heavy hex}
\\[-0.3ex]
\cmidrule(lr){3-5}
\cmidrule(lr){6-8}

Instance
& Mapping
& $C_{\mathrm{MST}}$
& $N_{\mathrm{CX}}$
& $D_{2q}$
& $C_{\mathrm{MST}}$
& $N_{\mathrm{CX}}$
& $D_{2q}$
\\[0.4ex]

\midrule

FH $5\times5$
& JW
& \underline{1970}
& \underline{1654}
& \textbf{433}
& 6758
& 5780
& 3800
\\
& HATT
& 6648
& 5358
& 3572
& 8776
& 6984
& 4472
\\
& Bonsai--hom.
& 2828
& 2764
& 1455
& 3372
& 3316
& 2017
\\
& Bonsai--het.
& 2712
& 2644
& 1544
& \underline{3354}
& \underline{3300}
& \underline{1868}
\\
& SIC--MST
& \textbf{1746}
& \textbf{1500}
& \underline{463}
& \textbf{2882}
& \textbf{2868}
& \textbf{1505.5}
\\

\midrule

FH $10\times10$
& JW
& \underline{16040}
& \underline{12180}
& \textbf{1502}
& 64624
& 50446
& 27677
\\
& HATT
& \multicolumn{3}{c}{--}
& \multicolumn{3}{c}{--}
\\
& Bonsai--hom.
& 21336
& 21072
& 9018
& 28042
& 27866
& 13888
\\
& Bonsai--het.
& 21562
& 21310
& 10043
& \underline{27106}
& \underline{26876}
& \underline{12872}
\\
& SIC--MST
& \textbf{12600}
& \textbf{9670}
& \underline{1901}
& \textbf{26110}
& \textbf{23115}
& \textbf{9604}
\\

\bottomrule
\end{tabular}
\end{adjustbox}

\endgroup
\end{table*}
\begin{table*}[htbp]
\caption{
    Hardware-aware Trotter resource comparison for the molecular
    STO-3G benchmark instances.
    $C_{\mathrm{MST}}$ denotes the unweighted total MST surrogate,
    $N_{\mathrm{CX}}$ the compiled CX count, and
    $D_{2q}$ the compiled two-qubit depth.
    The SIC row reports, for each metric independently, the best value
    among the learned mappings. $C_{\mathrm{MST}}$ is the best exact
    deterministic objective attained over successful optimizer seeds,
    while the circuit metrics use the better of the corresponding
    seed medians.
    Deterministic mappings have one observation.
    Best and second-best values among the methods shown are indicated
    by boldface and underlining, respectively.
}
\label{tab:trotter_molecular_main}

\begingroup
\setlength{\tabcolsep}{3pt}
\renewcommand{\arraystretch}{1.04}

\centering
\tablebodyfont
\begin{adjustbox}{max width=\linewidth}
\begin{tabular}{llrrrrrr}
\toprule

&
&
\multicolumn{3}{c}{Grid}
&
\multicolumn{3}{c}{Heavy hex}
\\[-0.3ex]
\cmidrule(lr){3-5}
\cmidrule(lr){6-8}

Instance
& Mapping
& $C_{\mathrm{MST}}$
& $N_{\mathrm{CX}}$
& $D_{2q}$
& $C_{\mathrm{MST}}$
& $N_{\mathrm{CX}}$
& $D_{2q}$
\\[0.4ex]

\midrule

H$_2$
& JW
& 44 & 236 & 234
& \underline{52} & \underline{260} & 257
\\
& HATT
& 44 & 236 & 234
& \underline{52} & \underline{260} & \underline{255}
\\
& Bonsai--hom.
& \underline{36} & \underline{210} & \underline{204}
& 76 & 362 & 340
\\
& Bonsai--het.
& 40 & 212 & 206
& 60 & 296 & 291
\\
& SIC
& \textbf{28} & \textbf{187} & \textbf{178.5}
& \textbf{36} & \textbf{168} & \textbf{161}
\\

\midrule

LiH
& JW
& \underline{6684} & \underline{34754} & \underline{29802}
& 13340 & 64532 & 53517
\\
& HATT
& 6828 & 35010 & 32012
& 9588 & 47606 & 40647
\\
& Bonsai--hom.
& 7040 & 40436 & 33454
& 9476 & 51296 & 42234
\\
& Bonsai--het.
& 7004 & 38914 & 33742
& \underline{9124} & \underline{46872} & \underline{39442}
\\
& SIC
& \textbf{5832} & \textbf{31807} & \textbf{27487}
& \textbf{8916} & \textbf{46229} & \textbf{39129.5}
\\

\midrule

H$_2$O
& JW
& \underline{13054} & \textbf{74472} & \underline{66539}
& 27554 & 141738 & 115049
\\
& HATT
& 14026 & 82250 & 71810
& 20426 & 109808 & 88806
\\
& Bonsai--hom.
& 14086 & 90734 & 72647
& 17742 & 106640 & 84356
\\
& Bonsai--het.
& 13910 & 87236 & 70825
& \underline{17256} & \underline{100014} & \underline{81081}
\\
& SIC
& \textbf{11734} & \underline{74612} & \textbf{65906.5}
& \textbf{15904} & \textbf{94781} & \textbf{76980.5}
\\

\midrule

CH$_4$
& JW
& \underline{100578} & \textbf{708984} & \textbf{641513}
& 222762 & 1248006 & 1035811
\\
& HATT
& 151872 & 1030650 & 852034
& 185440 & 1228022 & 937883
\\
& Bonsai--hom.
& 108486 & 876820 & 692500
& 133478 & 1045634 & 849912
\\
& Bonsai--het.
& 106680 & 838056 & 672329
& \underline{130922} & \underline{981158} & \underline{828797}
\\
& SIC
& \textbf{92878} & \underline{727814} & \underline{645379}
& \textbf{125628} & \textbf{929972} & \textbf{781696}
\\

\bottomrule
\end{tabular}
\end{adjustbox}

\endgroup
\end{table*}

For the Fermi--Hubbard benchmarks, hardware-aware optimization lowers the reported MST cost and compiled CNOT count relative to the strongest available reference mapping on both coupling graphs and at both evaluated lattice sizes. On the grid layout, however, this reduction in gate count does not necessarily translate into a reduction in two-qubit depth. On heavy-hex layouts, the optimized mappings reduce compiled CNOT count and two-qubit depth at both lattice sizes. The effect of mapping optimization therefore depends not only on the target connectivity but also on which circuit resource is considered.

The molecular benchmarks show a similar topology- and metric-dependent pattern. On the grid, our method reduces the reported compiled CNOT count and depth for H$_2$ and LiH, whereas the advantage becomes marginal or reverses for the larger H$_2$O and CH$_4$ instances. On heavy-hex layouts, the optimized mappings reduce both compiled CNOT count and two-qubit depth relative to the strongest available reference for all four molecular instances, although the improvements for LiH are small.

Across the investigated Hubbard and molecular instances, the hardware-aware MST objective consistently decreases and stabilizes within the given number of optimization steps. Together with the structural optimizations of Sec.~\ref{subsec:results_structural}, this shows that the same stochastic search procedure can be applied to qualitatively different mapping objectives, including objectives whose value depends explicitly on the target coupling graph.

Taken together, these results show that reducing a connectivity-aware mapping objective can translate into lower circuit resources, but that the correspondence is neither topology independent nor identical across resource metrics. In particular, a reduction in total entangling-gate count need not imply a reduction in circuit depth, and advantages visible before compilation need not be preserved afterwards. This motivates examining the relation between the optimization surrogate, synthesized circuit cost, and compiled circuit resources more directly.

\subsection{Relation between surrogate and compiled circuit cost}
\label{subsec:results_surrogate}

Figure~\ref{fig:trotter_mst_correlation} shows the relation between the hardware-aware MST objective and the resulting circuit resources. Across the evaluated mappings, lower MST costs generally coincide with lower CNOT counts, indicating that the surrogate captures a substantial part of the connectivity-dependent synthesis cost. The relation becomes less direct after compilation and is weaker for two-qubit depth, since similar connectivity-aware synthesis costs do not necessarily imply similar opportunities for parallel execution. Nevertheless, the surrogate provides a computationally accessible way to incorporate the target coupling graph into the mapping search and is sufficiently informative to yield circuit-level improvements in several cases, but it does not encode all transformations performed by the compiler or the parallel structure that determines circuit depth.
\definecolor{HGBlue}{RGB}{0,114,178}
\definecolor{HHOrange}{RGB}{230,159,0}
\definecolor{MGGreen}{RGB}{0,158,115}
\definecolor{MHRed}{RGB}{213,94,0}

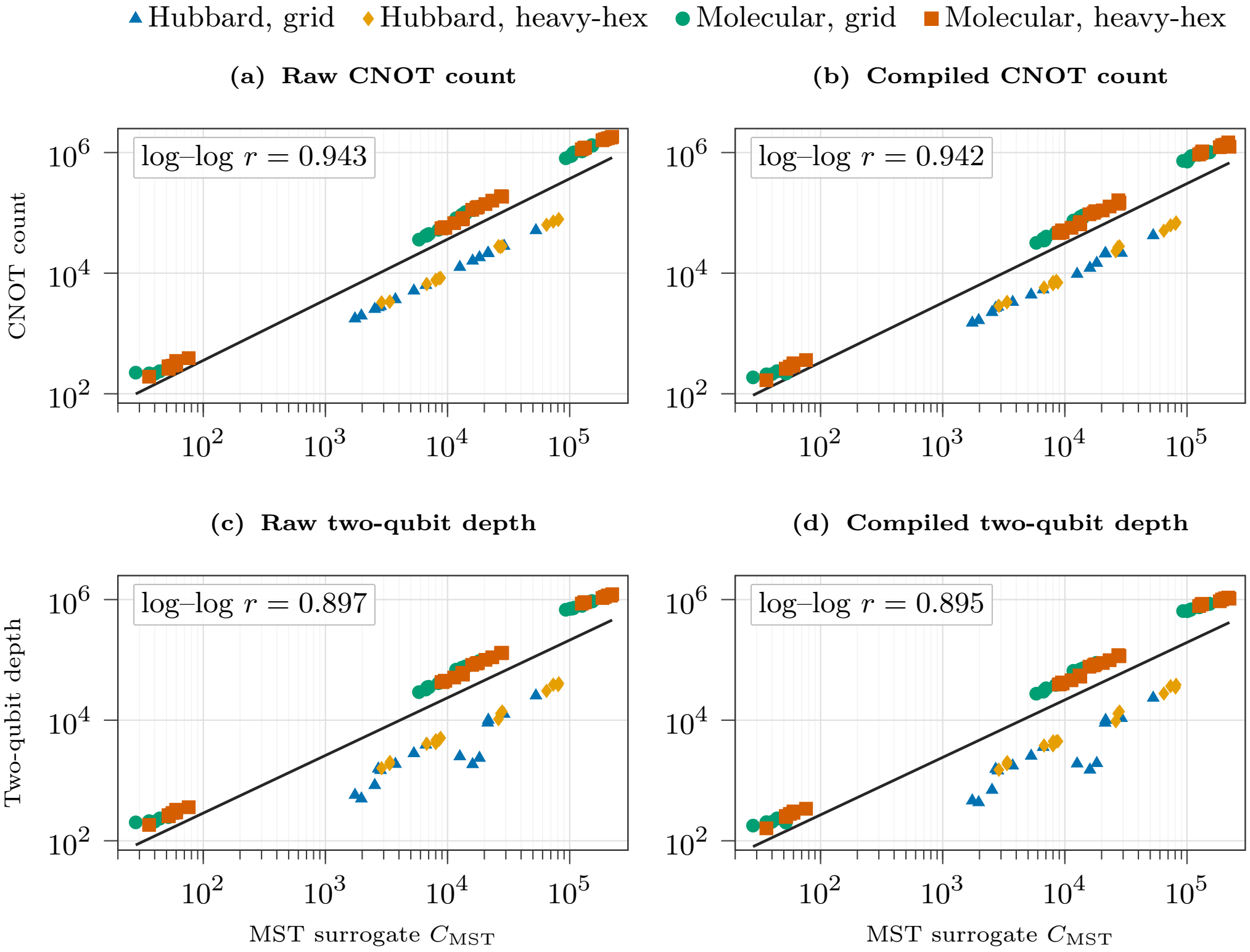
\begin{figure*}[ht]
\centering
\pgfplotstableread[col sep=comma]{
Group,MST,RawCX,CompCX,RawD,CompD
MG,44,236,236,234,234
MG,52,266,228,250,212
MG,52,266,216,247,200
MG,52,280,268,279,267
MG,44,236,236,234,234
MG,36,218,210,212,204
MG,40,214,212,208,206
MG,28,224,187,202,178.5
MG,6684,42340,34754,32751,29802
MG,8424,52510,46740,41040,38449
MG,6632,41552,37180,32215,29911
MG,9012,56900,46962,43329,39168
MG,6828,42136,35010,35239,32012
MG,7040,44424,40436,35004,33454
MG,7004,44500,38914,35807,33742
MG,5832,36017,31807,29213.5,27487
MG,13054,92752,74472,74002,66539
MG,16292,111212,98334,83817,79630
MG,13312,94104,85374,74148,69382
MG,18106,127232,103584,95323,89474
MG,14026,95908,82250,78055,71810
MG,14086,103232,90734,75892,72647
MG,13910,101622,87236,74850,70825
MG,11734,81440,74612,68811.5,65906.5
MG,100578,864332,708984,703853,641513
MG,126000,1044890,916150,785080,744452
MG,103630,884126,797432,705293,664341
MG,153294,1298536,1005930,929139,845558
MG,151872,1330606,1030650,947128,852034
MG,108486,1009248,876820,733346,692500
MG,106680,990110,838056,713119,672329
MG,92878,804446,727814,678557.5,645379
MH,52,260,260,257,257
MH,52,286,260,266,248
MH,60,350,320,327,307
MH,56,292,282,289,279
MH,52,260,260,255,255
MH,76,390,362,360,340
MH,60,302,296,295,291
MH,36,192,168,183.5,161
MH,13340,82204,64532,60555,53517
MH,13192,77922,65614,61147,55198
MH,13380,80004,70566,56948,52710
MH,11328,67552,56508,51004,45911
MH,9588,56464,47606,45140,40647
MH,9476,58060,51296,44910,42234
MH,9124,56072,46872,42880,39442
MH,8916,55222,46229,43027.5,39129.5
MH,27554,189168,141738,130961,115049
MH,27992,185440,148228,130620,116073
MH,27404,186664,162008,129006,119985
MH,23238,159544,127444,110349,98881
MH,20426,139856,109808,100227,88806
MH,17742,125354,106640,89057,84356
MH,17256,121700,100014,87113,81081
MH,15904,112368,94781,82599,76980.5
MH,222762,1828644,1248006,1228086,1035811
MH,204848,1725170,1353380,1170788,1050074
MH,217606,1773554,1475794,1159027,1079449
MH,193854,1667788,1323750,1108529,1005317
MH,185440,1599878,1228022,1059887,937883
MH,133478,1213014,1045634,907970,849912
MH,130922,1183184,981158,895789,828797
MH,125628,1132250,929972,857152,781696
HG,1970,1970,1654,499,433
HG,3742,3674,3314,1871,1760
HG,2534,2534,2248,834,695
HG,5300,5116,4386,2813,2553
HG,6648,6328,5358,3908,3572
HG,2828,2828,2764,1480,1455
HG,2712,2712,2644,1565,1544
HG,1746,1763,1500,573.5,463
HG,16040,16040,12180,1853,1502
HG,29068,28192,21556,12649,10805
HG,18256,18256,14712,2358,1932
HG,52876,51300,42280,25552,23423
HG,21336,21336,21072,9051,9018
HG,21562,21562,21310,10082,10043
HG,12600,12600,9670,2500.5,1901
HH,6758,6598,5780,4054,3800
HH,8522,8218,7430,4719,4445
HH,8014,7746,7158,4656,4456
HH,8000,7620,6564,4163,3832
HH,8776,8336,6984,5082,4472
HH,3372,3372,3316,2026,2017
HH,3354,3354,3300,1874,1868
HH,2882,3279,2868,1602.5,1505.5
HH,64624,63400,50446,30603,27677
HH,81432,78796,69410,40908,38592
HH,73348,71584,62212,38867,36660
HH,80536,76396,65840,38191,34856
HH,28042,28042,27866,13916,13888
HH,27106,27106,26876,12902,12872
HH,26110,28070,23115,10409,9604
}\trotterdata

\pgfplotstablecreatecol[create col/expr={ln(\thisrow{MST})/ln(10)}]{logMST}\trotterdata
\pgfplotstablecreatecol[create col/expr={ln(\thisrow{RawCX})/ln(10)}]{logRawCX}\trotterdata
\pgfplotstablecreatecol[create col/expr={ln(\thisrow{CompCX})/ln(10)}]{logCompCX}\trotterdata
\pgfplotstablecreatecol[create col/expr={ln(\thisrow{RawD})/ln(10)}]{logRawD}\trotterdata
\pgfplotstablecreatecol[create col/expr={ln(\thisrow{CompD})/ln(10)}]{logCompD}\trotterdata

\pgfplotstablecreatecol[create col/linear regression={x=logMST,y=logRawCX}]{regRawCX}\trotterdata
\xdef\rawCXslope{\pgfplotstableregressiona}
\xdef\rawCXintercept{\pgfplotstableregressionb}
\pgfplotstablecreatecol[create col/linear regression={x=logMST,y=logCompCX}]{regCompCX}\trotterdata
\xdef\compCXslope{\pgfplotstableregressiona}
\xdef\compCXintercept{\pgfplotstableregressionb}
\pgfplotstablecreatecol[create col/linear regression={x=logMST,y=logRawD}]{regRawD}\trotterdata
\xdef\rawDslope{\pgfplotstableregressiona}
\xdef\rawDintercept{\pgfplotstableregressionb}
\pgfplotstablecreatecol[create col/linear regression={x=logMST,y=logCompD}]{regCompD}\trotterdata
\xdef\compDslope{\pgfplotstableregressiona}
\xdef\compDintercept{\pgfplotstableregressionb}

\pgfplotsset{
  trotter axis/.style={
    xmode=log,
    ymode=log,
    xmin=20,
    xmax=3e5,
    ymin=70,
    ymax=2.5e6,
    width=0.455\textwidth,
    height=0.292\textwidth,
    tick align=outside,
    tick pos=left,
    axis line style={black!80,line width=0.45pt},
    tick style={black!75,line width=0.4pt},
    label style={font=\footnotesize},
    tick label style={font=\scriptsize},
    title style={font=\footnotesize\bfseries,align=center,yshift=0.6ex},
    grid=both,
    major grid style={black!12,line width=0.4pt},
    minor grid style={black!5,line width=0.25pt},
    scatter/classes={
      HG={mark=triangle*,draw=HGBlue,fill=HGBlue},
      HH={mark=diamond*,draw=HHOrange,fill=HHOrange},
      MG={mark=*,draw=MGGreen,fill=MGGreen},
      MH={mark=square*,draw=MHRed,fill=MHRed}
    },
  },
  data points/.style={
    only marks,
    scatter,
    scatter src=explicit symbolic,
    mark size=1.9pt,
  },
  fit line/.style={
    black!85,
    line width=0.85pt,
    no marks,
  },
}

\tikzset{
  corr box/.style={
    anchor=north west,
    font=\scriptsize,
    fill=white,
    fill opacity=0.92,
    text opacity=1,
    draw=black!25,
    rounded corners=0.5pt,
    inner sep=2.2pt,
  }
}

\begin{tikzpicture}
\begin{groupplot}[
  group style={
    group size=2 by 2,
    horizontal sep=1.15cm,
    vertical sep=1.85cm,
  },
  trotter axis,
  legend columns=4,
  legend style={
    draw=none,
    font=\scriptsize,
    /tikz/every even column/.append style={column sep=0.7em},
  },
]

\nextgroupplot[
  title={\textbf{(a)}\enspace Raw CNOT count},
  xlabel={},
  ylabel={CNOT count},
  legend to name=trotterlegend,
]
\addlegendimage{only marks,mark=triangle*,draw=HGBlue,mark options={fill=HGBlue}}
\addlegendentry{Hubbard, grid}
\addlegendimage{only marks,mark=diamond*,draw=HHOrange,mark options={fill=HHOrange}}
\addlegendentry{Hubbard, heavy-hex}
\addlegendimage{only marks,mark=*,draw=MGGreen,mark options={fill=MGGreen}}
\addlegendentry{Molecular, grid}
\addlegendimage{only marks,mark=square*,draw=MHRed,mark options={fill=MHRed}}
\addlegendentry{Molecular, heavy-hex}
\addplot[fit line,domain=28:222762,samples=100]
  {exp(ln(10)*\rawCXintercept + \rawCXslope*ln(x))};
\addplot[data points,forget plot]
  table[x=MST,y=RawCX,meta=Group] {\trotterdata};
\node[corr box] at (rel axis cs:0.03,0.97) {log--log $r=0.943$};

\nextgroupplot[
  title={\textbf{(b)}\enspace Compiled CNOT count},
  xlabel={},
  ylabel={},
]
\addplot[fit line,domain=28:222762,samples=100]
  {exp(ln(10)*\compCXintercept + \compCXslope*ln(x))};
\addplot[data points,forget plot]
  table[x=MST,y=CompCX,meta=Group] {\trotterdata};
\node[corr box] at (rel axis cs:0.03,0.97) {log--log $r=0.942$};

\nextgroupplot[
  title={\textbf{(c)}\enspace Raw two-qubit depth},
  xlabel={MST surrogate $C_{\mathrm{MST}}$},
  ylabel={Two-qubit depth},
]
\addplot[fit line,domain=28:222762,samples=100]
  {exp(ln(10)*\rawDintercept + \rawDslope*ln(x))};
\addplot[data points,forget plot]
  table[x=MST,y=RawD,meta=Group] {\trotterdata};
\node[corr box] at (rel axis cs:0.03,0.97) {log--log $r=0.897$};

\nextgroupplot[
  title={\textbf{(d)}\enspace Compiled two-qubit depth},
  xlabel={MST surrogate $C_{\mathrm{MST}}$},
  ylabel={},
]
\addplot[fit line,domain=28:222762,samples=100]
  {exp(ln(10)*\compDintercept + \compDslope*ln(x))};
\addplot[data points,forget plot]
  table[x=MST,y=CompD,meta=Group] {\trotterdata};
\node[corr box] at (rel axis cs:0.03,0.97) {log--log $r=0.895$};

\end{groupplot}

\node[anchor=south,font=\scriptsize]
  at ($(group c1r1.north)!0.5!(group c2r1.north)+(0,0.78cm)$)
  {\pgfplotslegendfromname{trotterlegend}};

\end{tikzpicture}

\caption{
Relationship between the hardware-aware MST objective $C_{\mathrm{MST}}$ and Trotter circuit resources across the molecular STO-3G and Fermi--Hubbard benchmarks on grid and heavy-hex coupling graphs. The panels show (a) raw CNOT count before the compilation, (b) compiled CNOT count, (c) raw two-qubit depth, and (d) compiled two-qubit depth. Both axes are logarithmically scaled. The solid lines are least-squares fits in log--log space, and $r$ denotes the corresponding Pearson correlation coefficient.
}
\label{fig:trotter_mst_correlation}
\end{figure*}

\section{Discussion}
\label{sec:discussion}

Our results show that finite-depth CNOT circuits provide sufficient freedom to improve upon a range of established fermion--to--qubit mappings. Starting from Jordan--Wigner, we obtain a lower mean Pauli weight than the best available reference mapping in 17 of the 19 instances in Tables~\ref{tab:hubbard_static_condensed}--\ref{tab:molecular_static_condensed_631g}. These instances comprise five Fermi--Hubbard lattices and seven molecules in each of two basis sets. For H$_2$O, HATT gives a lower mean Pauli weight in both basis sets. When we optimize the coefficient-weighted mean, we improve upon the best reference in 15 instances and match it in the remaining four. For maximum Pauli weight, we improve upon the best reference in only three instances and match it in the remaining 16.

One possible explanation for this difference lies in how changes to individual Pauli terms contribute to the objective. Conjugation by a CNOT circuit preserves the number of distinct terms, their coefficient magnitudes, and their commutation relations, while changing their supports. Reducing the weight of a single term while leaving the others unchanged lowers both the mean and the coefficient-weighted mean. If several terms attain the maximum weight, reducing the weight of all but one of them still leaves the maximum unchanged. The resulting plateaus may help explain why we find fewer improvements in maximum Pauli weight. The comparison also depends on the accessible circuit family. We calibrated the ansatz depth using mean Pauli weight and used the resulting depth schedule for all three structural objectives (Appendix~\ref{app:depth_calibration}). The present benchmarks cannot establish whether a larger search budget or a different gate schedule would yield further improvements in maximum Pauli weight.

The circuit depth and gate schedule determine which mappings can be reached from the reference encoding. For any circuit in this family, we can choose the Bernoulli parameters so that the probability of sampling that circuit is arbitrarily close to one. Consequently, the infimum of the expected cost coincides with the minimum over the discrete circuit family, as shown in Eq.~\eqref{eq:stochastic_infimum_discrete_minimum}. For objectives such as maximum Pauli weight, ARM provides an unbiased estimate of the gradient of the expected cost without requiring derivatives of the cost with respect to the binary gate choices. These properties do not guarantee that the optimizer finds a minimizing circuit in a finite run. The structural benchmarks report the best values obtained over successful runs for each objective. To assess how often a given improvement is attained within the prescribed search budget, one would also need the distribution of results across runs.

The restriction to CNOT circuits has two further consequences. With the Jordan--Wigner reference, an occupation-number state $\ket{\mathbf{f}}$ is mapped to the computational-basis state $\ket{G\mathbf{f}}$. Reference determinants can therefore be prepared without an additional entangling circuit. This product-preserving property is also exploited in Bonsai \citep{Bonsai}, and product-preserving ternary-tree mappings admit a description in terms of linear encodings of the Fock basis, up to labeling and sign conventions \citep{Chiew_2024_Ternary_tree}. In addition, each CNOT acts on the binary representation of a Pauli operator by elementary bitwise updates. Evaluating these updates in parallel across sampled circuits and packed Hamiltonian terms allows us to treat both the $1250$-mode Hubbard lattice and the CO$_2$ Hamiltonian in the 6-31G basis, which contains $183\,029$ Pauli terms on only 54 modes.

For hardware-aware optimization, the locations of the support qubits enter the cost of each Pauli rotation. The MST objective is additive over Hamiltonian terms, but the cost of adding a qubit to a support depends on the locations of the other support qubits. In particular, two changes to the encoding that reduce Pauli weight by the same amount can have quite different effects on the routing cost. In Tables~\ref{tab:trotter_hubbard_grid_full}--\ref{tab:trotter_molecular_heavy_hex_full}, the learned mappings improve upon the lowest reference MST cost for all 12 combinations of Hamiltonian and layout. Relative to the best available reference for each metric, we obtain a lower compiled CNOT count in ten cases and a smaller two-qubit depth in nine. On the heavy-hex layouts, both quantities decrease for all six Hamiltonians. On the grid, the CNOT count decreases in four cases and the depth in three. These comparisons are made separately for each metric, since the molecular results in Table~\ref{tab:trotter_molecular_main} can refer to different learned mappings.

The relative performance of two mappings can change during compilation. For the $10\times10$ Hubbard lattice on the heavy-hex layout, the reported CNOT count before compilation is $28\,070$ for the learned mapping and $27\,106$ for the heterogeneous Bonsai mapping. After compilation, the ordering is reversed, with $23\,115$ and $26\,876$ CNOTs, respectively. For CH$_4$ on the grid, the ordering changes in the opposite direction. Relative to Jordan--Wigner, the reported CNOT count is $6.9\%$ lower before compilation and $2.7\%$ higher afterwards. The MST objective accounts for the cost of synthesizing individual Pauli rotations. In constructing the Trotter step, we retain the decomposition into fermionic source terms, so that identical Pauli strings that are combined in the Hamiltonian can occur in several rotations. The synthesis procedure also uses a Steiner tree that can differ from the tree used to estimate the routing cost (Appendix~\ref{app:trotter_compilation_details}). The subsequent compilation can simplify gates across consecutive rotations. Term ordering and the opportunities for cancellation and reuse of operations can therefore affect the relative performance of mappings \citep{Li2022Paulihedral, PauliForest}.

The correlation between the MST cost and the compiled CNOT count ($r=0.942$ on logarithmic scales in Fig.~\ref{fig:trotter_mst_correlation}) is evaluated across Hamiltonians of widely differing sizes. A high correlation across these instances does not establish how reliably the surrogate ranks mappings for a fixed Hamiltonian and layout. For depth, a further consideration is the extent to which the two-qubit gates can be executed in parallel. On both Hubbard lattices investigated on the grid, the compiled CNOT count decreases while the two-qubit depth increases. If depth is the resource of interest, it would be useful to incorporate the dependencies between successive operations into the mapping objective.

The distinction between Pauli weight and routing cost also has implications for local optimization. Randomized Subsystem Descent (RSD) optimizes Clifford transformations on bounded subsets of qubits \citep{RandomizedSubsystemDescent2026}. The change in mean Pauli weight under such a transformation can be evaluated from the restrictions of the Pauli strings to the selected subsystem. For the MST objective, the cost of connecting the transformed support also depends on the locations of support qubits outside the subsystem. In the present approach, a sampled circuit can contain several changes whose combined effect is favorable even if none improves the objective individually. Whether this offers an advantage over local refinement could be tested by extending RSD to such objectives, as proposed by \citet{RandomizedSubsystemDescent2026}. HATT and Treespilation exploit the structure of tree mappings \citep{HATT,Treespilation2026}. A mapping obtained by either approach could itself serve as the reference for a subsequent circuit optimization.

Correlating the gate choices could increase the probability of sampling coordinated changes to the encoding while leaving the set of accessible circuits unchanged. Since we learn the gate probabilities separately for each Hamiltonian and objective, it would also be interesting to determine whether probabilities learned at one molecular geometry provide a useful initialization at nearby geometries. Including $S$ and $CZ$ gates would enlarge the circuit family while preserving the computational-basis representation of occupation-number states up to phases.

Auxiliary qubits introduce additional freedom in the choice of operator representatives. Appending $a$ ancillas to an $N$-mode reference encoding and applying a Clifford transformation $U$ defines an isometry
\begin{equation}
    V\ket{\psi}
    =
    U\bigl(\phi_{\mathrm{ref}}\ket{\psi}\otimes\ket{0}^{\otimes a}\bigr),
    \qquad
    V^\dagger V=I.
\end{equation}
For a CNOT circuit and the Jordan--Wigner reference, this gives an injective linear map on occupation bits. A representative of a fermionic operator $O$ is
\begin{equation}
    \widetilde{\Phi}(O)
    =
    U\bigl(\Phi_{\mathrm{ref}}(O)\otimes I^{\otimes a}\bigr)U^\dagger,
\end{equation}
which can be multiplied by stabilizers of the encoded subspace without changing its action on that subspace. This freedom could be used to reduce the support or routing cost of individual Pauli terms for a fixed encoding.

\section{Conclusion}
\label{sec:conclusion}

We have shown that fermion--to--qubit mappings can be learned by gradient-based optimization over a family of exact discrete encodings. The trainable parameters specify the probabilities of including individual gates in a finite-depth CNOT circuit, and each realization of the circuit defines a valid mapping. The combination of stochastic gradient estimation and bit-parallel Pauli propagation allowed us to optimize mappings for Fermi--Hubbard lattices with up to $1250$ fermionic modes and for molecular Hamiltonians containing up to $183\,029$ Pauli terms.

The learned mappings reduce mean Pauli weight by $1.6\%$ to $9.5\%$ relative to the best available reference mapping at each of the five Hubbard lattice sizes. For the $5\times5$ and $10\times10$ lattices, minimizing the routing cost reduces the compiled CNOT count by $9.3\%$ to $20.6\%$ across the four hardware-aware benchmarks. The two-qubit depth decreases on the heavy-hex layouts and increases on the grids.

Even for a fixed Hamiltonian and device, the preferred encoding can therefore depend on whether the limiting resource is the number of entangling gates or the circuit depth. By taking gradients with respect to the parameters of the sampling distribution, we can incorporate the cost of a particular synthesis procedure into the mapping search without having to differentiate the procedure itself.

\backmatter
\Needspace{18\baselineskip}
\section*{Statements and Declarations}

\bmhead*{Funding}
Sergii Strelchuk acknowledges support from the Royal Society through a University Research Fellowship and from Wellcome Leap through its Q4Bio Program.

\bmhead*{Competing interests}
The authors declare that they have no competing interests.

\bmhead*{Data availability}
The benchmark Hamiltonians, learned fermion-to-qubit mappings and their binary encoding matrices, optimization configurations, reported results, and available seed-level data can be accessed at \url{https://github.com/thilomueller/arm-f2q}.

\bmhead*{Code availability}
The \url{https://github.com/thilomueller/arm-f2q} provides the necessary code and plotting scripts.

\bmhead*{AI Use Declaration}
The authors used OpenAI's ChatGPT (6.3) to assist with the copy editing
of the manuscript, including improvements to clarity, readability,
and consistency of presentation. The authors reviewed and approved
the final text and take full responsibility for its content.
\newcounter{mainfigures}
\newcounter{maintables}
\setcounter{mainfigures}{\value{figure}}
\setcounter{maintables}{\value{table}}
\begin{appendices}
\setcounter{figure}{\value{mainfigures}}
\setcounter{table}{\value{maintables}}
\renewcommand{\thefigure}{\arabic{figure}}
\renewcommand{\thetable}{\arabic{table}}
\counterwithin*{equation}{section}
\renewcommand{\theHequation}{app.\thesection.\arabic{equation}}

\section{Benchmark Conventions and Implementation Details}
\label{app:benchmark_conventions}

All mapped Hamiltonians are brought into a common canonical Pauli representation before evaluation. Any phase associated with a Pauli term is absorbed into its coefficient, such that the operators are represented as Hermitian strings $P_\mu \in \{I,X,Y,Z\}^{\otimes N}$. The resulting coefficients may be positive or negative and are real for a Hermitian Hamiltonian up to numerical precision. Identical Pauli strings are subsequently combined by summing their coefficients. Only after this aggregation are terms with coefficient magnitude below the fixed tolerance
\begin{equation}
    |\alpha| < \tau,
    \qquad
    \tau = 10^{-8},
    \label{eq:coefficient_tolerance}
\end{equation}
discarded. This order ensures that cancellations between duplicate contributions are taken into account before numerical truncation.

All identity contributions can be collected into a single constant term, such that the canonicalized Hamiltonian is written as
\begin{equation}
    H = \alpha_I I + \sum_{\mu = 1}^{T} \alpha_\mu P_\mu,
\end{equation}
where the $P_\mu$ are distinct retained nonidentity Pauli strings. The identity coefficient $\alpha_I$ is retained when reconstructing the Hamiltonian or reporting absolute energies, since it represents a constant energy shift. It is ignored when evaluating mapping-dependent structural and routing metrics. In particular, the identity does not contribute to the term count $T$, mean or maximum Pauli weight, coefficient-weighted Pauli weight, or the corresponding routing objectives. For real-time evolution, it contributes only a global phase and is therefore also omitted from the Pauli rotations synthesized in the Trotter circuit.

Unless stated otherwise, no additional transformations are applied before evaluating the mapping-dependent metrics. In particular, we do not apply symmetry tapering or other post-mapping qubit reductions, and Pauli terms are evaluated individually rather than after commuting-group or joint-synthesis optimizations. For molecular benchmarks, frozen-core or active-space reductions, when used, are regarded as part of the definition of the input electronic-structure Hamiltonian rather than as mapping-dependent preprocessing. These conventions are intended to isolate differences arising from the fermion-to-qubit mapping itself. Additional symmetry reduction, term grouping, joint synthesis, and compiler optimizations may further reduce application-level resource requirements.

\subsection{Baseline Configurations}
\label{app:adaptive_baseline_implementations}

The HATT and Bonsai baselines require additional algorithm-specific configuration beyond the common Hamiltonian preprocessing conventions defined above. HATT adapts its ternary-tree encoding to the input Hamiltonian, whereas Bonsai constructs a ternary tree directly on the connectivity graph of the target device. We retain the native optimization freedoms of the respective methods and distinguish between the externally prescribed logical-to-physical placement used for mappings that do not determine a hardware embedding and the hardware embedding produced directly by Bonsai. Once a mapping and its associated hardware embedding have been determined, they are held fixed throughout the downstream Trotter-synthesis and compilation workflow of Appendix~\ref{app:trotter_compilation_details}. In particular, compiled circuit metrics are not used during mapping construction or baseline configuration.

\subsubsection{HATT}
\label{app:hatt_configuration}

We evaluate the HATT mapping using the authors' artifact implementation \citep{HATT}. The repository is obtained from the \texttt{ae} branch of \texttt{acasta-yhliu/hattmapper} and pinned to commit
\texttt{fd2944553aa2f25420c17cda1fbba7670b516518}.
We use the optimized \texttt{HATTMapper} implementation rather than the separate \texttt{HATTNaiveMapper} provided by the artifact.

\subsubsection{Bonsai}
\label{app:bonsai_configuration}

For the hardware-aware benchmarks, we additionally evaluate the Bonsai mapping of \citet{Bonsai}. In contrast to the other mappings considered here, Bonsai constructs its ternary tree directly from the physical connectivity graph. Its tree nodes therefore carry physical-qubit labels as part of the construction, and we retain this native hardware embedding rather than imposing the externally prescribed placement used for hardware-agnostic mappings.

For a benchmark with $N$ fermionic modes, Bonsai receives the complete target connectivity graph
\begin{equation}
    G_{\mathrm{hw}}
    =
    \bigl(V_{\mathrm{hw}},E_{\mathrm{hw}}\bigr)
\end{equation}
defined in Appendix~\ref{app:hardware_configuration_details}. We construct the mapping with
\begin{equation}
    \texttt{max\_nodes}=N ,
\end{equation}
so that exactly $N$ hardware vertices become nodes of the encoding tree. This distinction is relevant when $|V_{\mathrm{hw}}|>N$, as may occur for the heavy-hex instances. Rather than first imposing the $N$-vertex active register used by the externally placed mappings as specified in Appendix~\ref{app:active_physical_register}, Bonsai grows its $N$-node tree directly on the complete hardware graph. The physical-qubit labels selected by this construction are retained in the subsequent circuit workflow.

We follow the original Bonsai root prescription and choose a graph-center vertex,
\begin{equation}
    r
    \in
    \arg\min_{v\in V_{\mathrm{hw}}}
    \max_{u\in V_{\mathrm{hw}}}
    d_{G_{\mathrm{hw}}}(u,v).
\label{eq:bonsai_root}
\end{equation}
The implementation resolves any degeneracy in this choice deterministically and likewise uses its deterministic ordering of candidate neighbors during tree growth.

The Bonsai construction admits homogeneous and heterogeneous localization strategies \citep{Bonsai}. We evaluate both native variants separately.

After construction of the hardware-embedded tree, we use the default mode enumeration of the implementation and apply no additional permutation of the fermionic modes. Thus, the mode-to-tree-node assignment is the identity with respect to this enumeration, corresponding to the unoptimized assignment used in the original Bonsai study. In particular, we do not perform a Hamiltonian-dependent optimization of the mode assignment. However, subsequent work has shown that this remaining degree of freedom can itself be optimized, for example, by simulated annealing for Fermi--Hubbard Hamiltonians \citep{Esposito2026}. Such assignment optimization is outside the definition of the Bonsai baseline used here.

The physical-qubit labels of the final Bonsai tree define its placement for the downstream hardware-aware metrics and Trotter circuits. No additional logical-to-physical placement is applied. From this point onward, the mapping is treated identically to the other baselines: the embedding is held fixed, Pauli rotations are synthesized using the common hardware-aware procedure, and Qiskit is not permitted to choose a new layout or to introduce a separate routing stage.

\section{Ansatz Graphs and Matching Schedules}
\label{app:ansatz_matching_schedules}

This appendix specifies the ansatz graphs and deterministic matching schedules used to construct the CNOT search spaces in Sec.~\ref{subsec:matching_layer_cnot_family}. The ansatz graph determines which elementary linear reversible transformations are available to the optimizer, while its matching decomposition determines their order within one ansatz round.

\subsection{Choice of Ansatz Graph}
\label{app:ansatz_graph_choice}

The ansatz graph
\begin{equation}
    G_{\mathrm{ans}}
    =
    \bigl([N], E_{\mathrm{ans}}\bigr)
\end{equation}
is part of the definition of the finite-depth search space. For the structural objectives, which do not refer to a target device, we use a line graph as a fixed generic interaction structure. For the hardware-aware objectives, the ansatz graph is instead induced by the target hardware connectivity under the fixed logical-to-physical placement $\pi$:
\begin{equation}
E_{\mathrm{ans}}
=
\left\{
\{i,j\}
\,\middle|\,
\{\pi(i),\pi(j)\}\in E_{\mathrm{hw}}
\right\}.
\label{eq:hardware_induced_ansatz_graph_appendix}
\end{equation}
Thus, two logical qubits are connected in $G_{\mathrm{ans}}$ exactly when their assigned physical qubits are directly adjacent on the hardware graph.

This choice does not change the class of linear reversible transformations reachable in the unbounded-depth limit whenever $G_{\mathrm{ans}}$ is connected and both CNOT orientations are available. Its role is instead to structure the \emph{finite-depth} search.

A local CNOT modifies the Pauli representation only through its two incident qubits, and successive local transformations can propagate this effect only along paths of $G_{\mathrm{ans}}$. The ansatz graph therefore determines the locality structure of the search space at restricted depth: shallow circuits can modify the representation within nearby regions of the graph, while transformations coupling more distant regions require successive local updates.

For the hardware-aware search, inducing $G_{\mathrm{ans}}$ from $G_{\mathrm{hw}}$ makes this notion of locality coincide with the physical connectivity under the fixed placement. Physically adjacent logical qubits can then interact through a single ansatz edge, whereas transformations between physically distant qubits must be composed from a sequence of local operations. The ansatz depth consequently controls how far information can propagate through the hardware geometry and provides a natural way of increasing the range and expressivity of the mapping family. Using the same line ansatz for every device would instead impose an additional one-dimensional geometry that is unrelated to the target connectivity. Such a parameterization can make a physically local transformation artificially deep, while an ansatz containing edges between physically distant qubits would treat a hardware-nonlocal transformation as elementary.

The same construction also aligns the geometry of the ansatz circuit with that of the hardware-aware objective. The latter evaluates the spatial distribution of mapped Pauli supports using distances and connectivity on $G_{\mathrm{hw}}$, while the hardware-induced ansatz modifies those supports through transformations that are local with respect to the same graph. The finite-depth search is therefore biased toward mappings that can be obtained through hardware-local rearrangements of the Pauli representation, rather than through locality defined by an unrelated auxiliary graph. This alignment should be understood as a geometry-aware inductive bias: it does not imply that every local transformation improves the hardware-aware objective or that restricting the ansatz in this way guarantees a hardware-optimal mapping.

A further practical consequence is that the hardware-induced search space inherits the sparsity of the target connectivity. Each round introduces only the two directed CNOT candidates associated with every edge of $G_{\mathrm{ans}}$. For sparse bounded-degree hardware graphs, the number of candidate transformations therefore remains linear in the number of qubits per round, whereas allowing arbitrary logical pairs would introduce a quadratic number of candidates.

Unused physical vertices do not become qubits of the encoding and are therefore not included in $G_{\mathrm{ans}}$. They may nevertheless appear on shortest paths used by the hardware-aware routing objective, as specified in Appendix~\ref{app:hardware_configuration_details}.

\subsection{Line Brickwall Schedule}
\label{app:line_brickwall_schedule}

For the line ansatz graph on $N$ logical qubits,
\begin{equation}
    E_{\mathrm{line}}
    =
    \left\{
    \{q,q+1\}
    :
    1\leq q<N
    \right\},
\end{equation}
we partition the nearest-neighbor edges according to the parity of their left endpoint,
\begin{align}
    E_{\mathrm{odd}}
    &=
    \left\{
    \{2j-1, 2j\}
    :
    1 \leq j \leq
    \left\lfloor\frac{N}{2}\right\rfloor
    \right\},
    \\
    E_{\mathrm{even}}
    &=
    \left\{
    \{2j, 2j+1\}
    :
    1 \leq j \leq
    \left\lfloor\frac{N-1}{2}\right\rfloor
    \right\}.
\label{eq:appendix_line_matchings}
\end{align}

Following the directional convention of Eq.~\eqref{eq:directed_matching_layers}, these two matchings give the four directed micro-layers
\begin{align}
    \mathcal M_{\mathrm{odd},\rightarrow}
    &=
    \left\{
    \CNOT_{2j-1\rightarrow 2j}
    :
    1\leq j\leq
    \left\lfloor\frac{N}{2}\right\rfloor
    \right\},
    \\
    \mathcal M_{\mathrm{odd},\leftarrow}
    &=
    \left\{
    \CNOT_{2j\rightarrow 2j-1}
    :
    1\leq j\leq
    \left\lfloor\frac{N}{2}\right\rfloor
    \right\},
    \\
    \mathcal M_{\mathrm{even},\rightarrow}
    &=
    \left\{
    \CNOT_{2j\rightarrow 2j+1}
    :
    1\leq j\leq
    \left\lfloor\frac{N-1}{2}\right\rfloor
    \right\},
    \\
    \mathcal M_{\mathrm{even},\leftarrow}
    &=
    \left\{
    \CNOT_{2j+1\rightarrow 2j}
    :
    1\leq j\leq
    \left\lfloor\frac{N-1}{2}\right\rfloor
    \right\}.
\label{eq:appendix_line_directed_layers}
\end{align}

\begin{figure}[t]
    \centering
    \begin{adjustbox}{max width=\linewidth}
        \begin{quantikz}[row sep={0.55cm,between origins}, column sep=0.35cm]
\lstick{$q_0$}
& \ctrl{1}
  \gategroup[wires=6,steps=4,style={rounded corners, inner xsep=5pt, inner ysep=12pt},background,label style={label position=above}]{Round 1}
  \gategroup[wires=6,steps=2,style={draw=none, inner xsep=0pt, inner ysep=0pt},background,label style={label position=above, yshift=0.1cm}]{\tiny even}
  \gategroup[wires=6,steps=1,style={dashed,rounded corners, inner xsep=0.5pt, fill=blue!20},background,label style={label position=below, yshift=-0.3cm}]{\tiny $\downarrow$}
& \targ{}
  \gategroup[wires=6,steps=1,style={dashed,rounded corners, inner xsep=0.5pt, fill=blue!20},background,label style={label position=below, yshift=-0.3cm}]{\tiny $\uparrow$}
& \qw
  \gategroup[wires=6,steps=2,style={draw=none, inner xsep=0pt, inner ysep=0pt},background,label style={label position=above, yshift=0.1cm}]{\tiny odd}
  \gategroup[wires=6,steps=1,style={dashed,rounded corners, inner xsep=0.5pt, fill=red!20},background,label style={label position=below, yshift=-0.3cm}]{\tiny $\downarrow$}
& \qw
  \gategroup[wires=6,steps=1,style={dashed,rounded corners, inner xsep=0.5pt, fill=red!20},background,label style={label position=below, yshift=-0.3cm}]{\tiny $\uparrow$}
& \qw
& \ctrl{1}
  \gategroup[wires=6,steps=4,style={rounded corners, inner xsep=5pt, inner ysep=12pt},background,label style={label position=above}]{Round 2}
  \gategroup[wires=6,steps=2,style={draw=none, inner xsep=0pt, inner ysep=0pt},background,label style={label position=above, yshift=0.1cm}]{\tiny even}
  \gategroup[wires=6,steps=1,style={dashed,rounded corners, inner xsep=0.5pt, fill=blue!20},background,label style={label position=below, yshift=-0.3cm}]{\tiny $\downarrow$}
& \targ{}
  \gategroup[wires=6,steps=1,style={dashed,rounded corners, inner xsep=0.5pt, fill=blue!20},background,label style={label position=below, yshift=-0.3cm}]{\tiny $\uparrow$}
& \qw
  \gategroup[wires=6,steps=2,style={draw=none, inner xsep=0pt, inner ysep=0pt},background,label style={label position=above, yshift=0.1cm}]{\tiny odd}
  \gategroup[wires=6,steps=1,style={dashed,rounded corners, inner xsep=0.5pt, fill=red!20},background,label style={label position=below, yshift=-0.3cm}]{\tiny $\downarrow$}
& \qw
  \gategroup[wires=6,steps=1,style={dashed,rounded corners, inner xsep=0.5pt, fill=red!20},background,label style={label position=below, yshift=-0.3cm}]{\tiny $\uparrow$}
& \qw
& \ctrl{1}
  \gategroup[wires=6,steps=4,style={rounded corners, inner xsep=5pt, inner ysep=12pt},background,label style={label position=above}]{Round 3}
  \gategroup[wires=6,steps=2,style={draw=none, inner xsep=0pt, inner ysep=0pt},background,label style={label position=above, yshift=0.1cm}]{\tiny even}
  \gategroup[wires=6,steps=1,style={dashed,rounded corners, inner xsep=0.5pt, fill=blue!20},background,label style={label position=below, yshift=-0.3cm}]{\tiny $\downarrow$}
& \targ{}
  \gategroup[wires=6,steps=1,style={dashed,rounded corners, inner xsep=0.5pt, fill=blue!20},background,label style={label position=below, yshift=-0.3cm}]{\tiny $\uparrow$}
& \qw
  \gategroup[wires=6,steps=2,style={draw=none, inner xsep=0pt, inner ysep=0pt},background,label style={label position=above, yshift=0.1cm}]{\tiny odd}
  \gategroup[wires=6,steps=1,style={dashed,rounded corners, inner xsep=0.5pt, fill=red!20},background,label style={label position=below, yshift=-0.3cm}]{\tiny $\downarrow$}
& \qw
  \gategroup[wires=6,steps=1,style={dashed,rounded corners, inner xsep=0.5pt, fill=red!20},background,label style={label position=below, yshift=-0.3cm}]{\tiny $\uparrow$}
& \qw
& \ctrl{1}
  \gategroup[wires=6,steps=4,style={rounded corners, inner xsep=5pt, inner ysep=12pt},background,label style={label position=above}]{Round 4}
  \gategroup[wires=6,steps=2,style={draw=none, inner xsep=0pt, inner ysep=0pt},background,label style={label position=above, yshift=0.1cm}]{\tiny even}
  \gategroup[wires=6,steps=1,style={dashed,rounded corners, inner xsep=0.5pt, fill=blue!20},background,label style={label position=below, yshift=-0.3cm}]{\tiny $\downarrow$}
& \targ{}
  \gategroup[wires=6,steps=1,style={dashed,rounded corners, inner xsep=0.5pt, fill=blue!20},background,label style={label position=below, yshift=-0.3cm}]{\tiny $\uparrow$}
& \qw
  \gategroup[wires=6,steps=2,style={draw=none, inner xsep=0pt, inner ysep=0pt},background,label style={label position=above, yshift=0.1cm}]{\tiny odd}
  \gategroup[wires=6,steps=1,style={dashed,rounded corners, inner xsep=0.5pt, fill=red!20},background,label style={label position=below, yshift=-0.3cm}]{\tiny $\downarrow$}
& \qw
  \gategroup[wires=6,steps=1,style={dashed,rounded corners, inner xsep=0.5pt, fill=red!20},background,label style={label position=below, yshift=-0.3cm}]{\tiny $\uparrow$}
& \push{\;\cdots\;}
& \ctrl{1}
  \gategroup[wires=6,steps=4,style={rounded corners, inner xsep=5pt, inner ysep=12pt},background,label style={label position=above}]{Round $\mathcal{O}(N)$}
  \gategroup[wires=6,steps=2,style={draw=none, inner xsep=0pt, inner ysep=0pt},background,label style={label position=above, yshift=0.1cm}]{\tiny even}
  \gategroup[wires=6,steps=1,style={dashed,rounded corners, inner xsep=0.5pt, fill=blue!20},background,label style={label position=below, yshift=-0.3cm}]{\tiny $\downarrow$}
& \targ{}
  \gategroup[wires=6,steps=1,style={dashed,rounded corners, inner xsep=0.5pt, fill=blue!20},background,label style={label position=below, yshift=-0.3cm}]{\tiny $\uparrow$}
& \qw
  \gategroup[wires=6,steps=2,style={draw=none, inner xsep=0pt, inner ysep=0pt},background,label style={label position=above, yshift=0.1cm}]{\tiny odd}
  \gategroup[wires=6,steps=1,style={dashed,rounded corners, inner xsep=0.5pt, fill=red!20},background,label style={label position=below, yshift=-0.3cm}]{\tiny $\downarrow$}
& \qw
  \gategroup[wires=6,steps=1,style={dashed,rounded corners, inner xsep=0.5pt, fill=red!20},background,label style={label position=below, yshift=-0.3cm}]{\tiny $\uparrow$}
& \qw
\\
\lstick{$q_1$}
& \targ{} & \ctrl{-1} & \ctrl{1} & \targ{1} & \qw
& \targ{} & \ctrl{-1} & \ctrl{1} & \targ{1} & \qw
& \targ{} & \ctrl{-1} & \ctrl{1} & \targ{1} & \qw
& \targ{} & \ctrl{-1} & \ctrl{1} & \targ{1}
& \push{\;\cdots\;}
& \targ{} & \ctrl{-1} & \ctrl{1} & \targ{1} & \qw
\\
\lstick{$q_2$}
& \ctrl{1} & \targ{} & \targ{} & \ctrl{-1} & \qw
& \ctrl{1} & \targ{} & \targ{} & \ctrl{-1} & \qw
& \ctrl{1} & \targ{} & \targ{} & \ctrl{-1} & \qw
& \ctrl{1} & \targ{} & \targ{} & \ctrl{-1}
& \push{\;\cdots\;}
& \ctrl{1} & \targ{} & \targ{} & \ctrl{-1} & \qw
\\
\lstick{$q_3$}
& \targ{} & \ctrl{-1} & \ctrl{1} & \targ{1} & \qw
& \targ{} & \ctrl{-1} & \ctrl{1} & \targ{1} & \qw
& \targ{} & \ctrl{-1} & \ctrl{1} & \targ{1} & \qw
& \targ{} & \ctrl{-1} & \ctrl{1} & \targ{1}
& \push{\;\cdots\;}
& \targ{} & \ctrl{-1} & \ctrl{1} & \targ{1} & \qw
\\
\lstick{$q_4$}
& \ctrl{1} & \targ{} & \targ{} & \ctrl{-1} & \qw
& \ctrl{1} & \targ{} & \targ{} & \ctrl{-1} & \qw
& \ctrl{1} & \targ{} & \targ{} & \ctrl{-1} & \qw
& \ctrl{1} & \targ{} & \targ{} & \ctrl{-1}
& \push{\;\cdots\;}
& \ctrl{1} & \targ{} & \targ{} & \ctrl{-1}
\\
\lstick{$q_5$}
& \targ{} & \ctrl{-1} & \qw & \qw & \qw
& \targ{} & \ctrl{-1} & \qw & \qw & \qw
& \targ{} & \ctrl{-1} & \qw & \qw & \qw
& \targ{} & \ctrl{-1} & \qw & \qw
& \push{\;\cdots\;}
& \targ{} & \ctrl{-1} & \qw & \qw & \qw
\end{quantikz}
    \end{adjustbox}
    \caption{Line-brickwall CNOT schedule for $N=6$. The diagram uses zero-based qubit labels, so its even and odd matchings correspond to the odd and even matchings in Eq.~\eqref{eq:appendix_line_matchings}, respectively. In each round, nearest-neighbor edges of the line are partitioned into alternating even and odd matchings, with both CNOT orientations included as separate candidate gates. Each scheduled CNOT is independently activated or omitted by its associated binary variable, and the pattern is repeated for $D$ rounds. In the worst case, $D = \mathcal{O}(N)$ rounds suffice to span the full linear reversible transformation family, while in practice substantially smaller depths are sufficient for the mapping optimization considered here.}
    \label{fig:brickwall_circuit}
\end{figure}
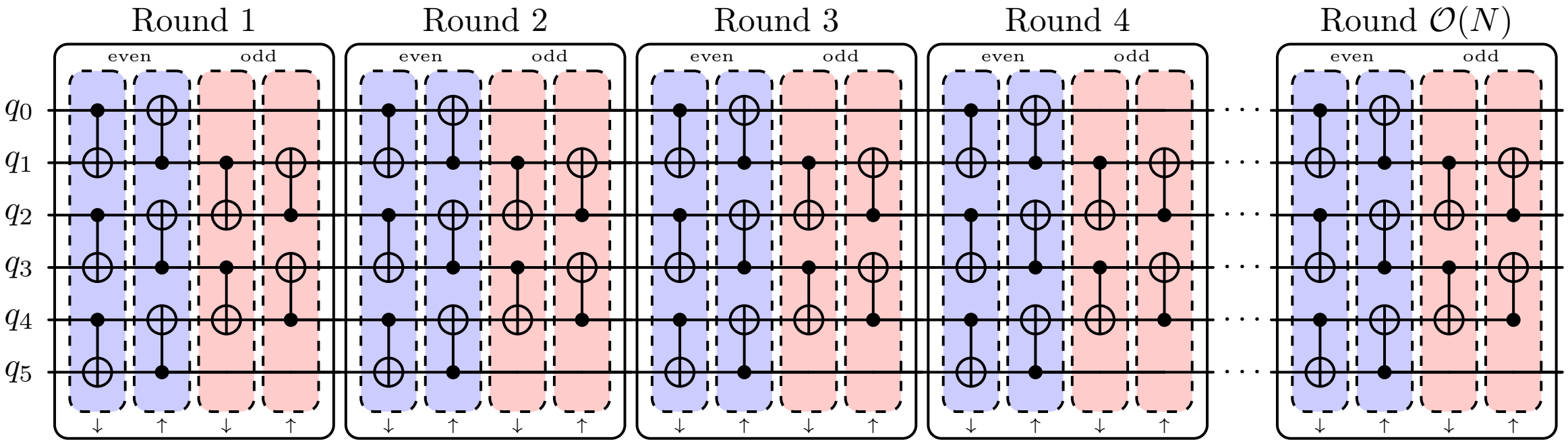

One ansatz round applies these micro-layers in the fixed order
\begin{equation}
    \mathcal M_{\mathrm{odd},\rightarrow},
    \mathcal M_{\mathrm{odd},\leftarrow},
    \mathcal M_{\mathrm{even},\rightarrow},
    \mathcal M_{\mathrm{even},\leftarrow}.
\label{eq:appendix_line_round}
\end{equation}
One round contains two undirected matching layers and four directed micro-layers, as shown in Fig.~\ref{fig:brickwall_circuit}.

The two matchings together contain all $N-1$ line edges,
\begin{equation}
    |E_{\mathrm{odd}}|
    +
    |E_{\mathrm{even}}|
    =
    N-1.
\end{equation}
Since every edge appears once in each CNOT orientation per round, the number of binary circuit variables is
\begin{equation}
    M_{\mathrm{line}}
    =
    2D(N-1)
\label{eq:appendix_line_parameter_count}
\end{equation}
for $D$ ansatz rounds.

\subsection{Rectangular-Grid Checkerboard Schedule}
\label{app:grid_checkerboard_schedule}

Consider an $R\times C$ rectangular grid with row-major logical-qubit indexing
\begin{equation}
q(r,c)
=
(r-1)C+c,
\qquad
1\leq r\leq R,
\quad
1\leq c\leq C.
\label{eq:appendix_grid_indexing}
\end{equation}
The horizontal and vertical nearest-neighbor edges are partitioned according to the parity of the column or row of their first endpoint. For the horizontal edges, define
\begin{align}
E_{\mathrm{h,odd}}
&=
\left\{
\{q(r,2j-1),q(r,2j)\}
:
\begin{array}{l}
1\leq r\leq R,\\[-1mm]
1\leq j\leq \left\lfloor C/2\right\rfloor
\end{array}
\right\},
\\
E_{\mathrm{h,even}}
&=
\left\{
\{q(r,2j),q(r,2j+1)\}
:
\begin{array}{l}
1\leq r\leq R,\\[-1mm]
1\leq j\leq \left\lfloor (C-1)/2\right\rfloor
\end{array}
\right\}.
\label{eq:appendix_grid_horizontal_matchings}
\end{align}
Similarly, the vertical edges are partitioned as
\begin{align}
E_{\mathrm{v,odd}}
&=
\left\{
\{q(2i-1,c),q(2i,c)\}
:
\begin{array}{l}
1\leq c\leq C,\\[-1mm]
1\leq i\leq \left\lfloor R/2\right\rfloor
\end{array}
\right\},
\\
E_{\mathrm{v,even}}
&=
\left\{
\{q(2i,c),q(2i+1,c)\}
:
\begin{array}{l}
1\leq c\leq C,\\[-1mm]
1\leq i\leq \left\lfloor (R-1)/2\right\rfloor
\end{array}
\right\}.
\label{eq:appendix_grid_vertical_matchings}
\end{align}

Each set is a matching, and together they partition the grid edge set,
\begin{equation}
E_{\mathrm{grid}}
=
E_{\mathrm{h,odd}}
\mathbin{\dot\cup}
E_{\mathrm{h,even}}
\mathbin{\dot\cup}
E_{\mathrm{v,odd}}
\mathbin{\dot\cup}
E_{\mathrm{v,even}}.
\label{eq:appendix_grid_matching_partition}
\end{equation}

Following the directional convention of Eq.~\eqref{eq:directed_matching_layers}, the horizontal matchings give
\begin{align}
\mathcal M_{\mathrm{h,odd},\rightarrow}
&=
\left\{
\CNOT_{q(r,2j-1)\rightarrow q(r,2j)}
\right\},
\\
\mathcal M_{\mathrm{h,odd},\leftarrow}
&=
\left\{
\CNOT_{q(r,2j)\rightarrow q(r,2j-1)}
\right\},
\\
\mathcal M_{\mathrm{h,even},\rightarrow}
&=
\left\{
\CNOT_{q(r,2j)\rightarrow q(r,2j+1)}
\right\},
\\
\mathcal M_{\mathrm{h,even},\leftarrow}
&=
\left\{
\CNOT_{q(r,2j+1)\rightarrow q(r,2j)}
\right\},
\label{eq:appendix_grid_horizontal_directed_layers}
\end{align}
with the same index ranges as in Eq.~\eqref{eq:appendix_grid_horizontal_matchings}. The vertical matchings analogously give
\begin{align}
\mathcal M_{\mathrm{v,odd},\rightarrow}
&=
\left\{
\CNOT_{q(2i-1,c)\rightarrow q(2i,c)}
\right\},
\\
\mathcal M_{\mathrm{v,odd},\leftarrow}
&=
\left\{
\CNOT_{q(2i,c)\rightarrow q(2i-1,c)}
\right\},
\\
\mathcal M_{\mathrm{v,even},\rightarrow}
&=
\left\{
\CNOT_{q(2i,c)\rightarrow q(2i+1,c)}
\right\},
\\
\mathcal M_{\mathrm{v,even},\leftarrow}
&=
\left\{
\CNOT_{q(2i+1,c)\rightarrow q(2i,c)}
\right\}.
\label{eq:appendix_grid_vertical_directed_layers}
\end{align}
with the index ranges of Eq.~\eqref{eq:appendix_grid_vertical_matchings}. Under the row-major convention, the $\rightarrow$ orientation therefore corresponds to left-to-right propagation on horizontal edges and from the upper to the lower row on vertical edges.

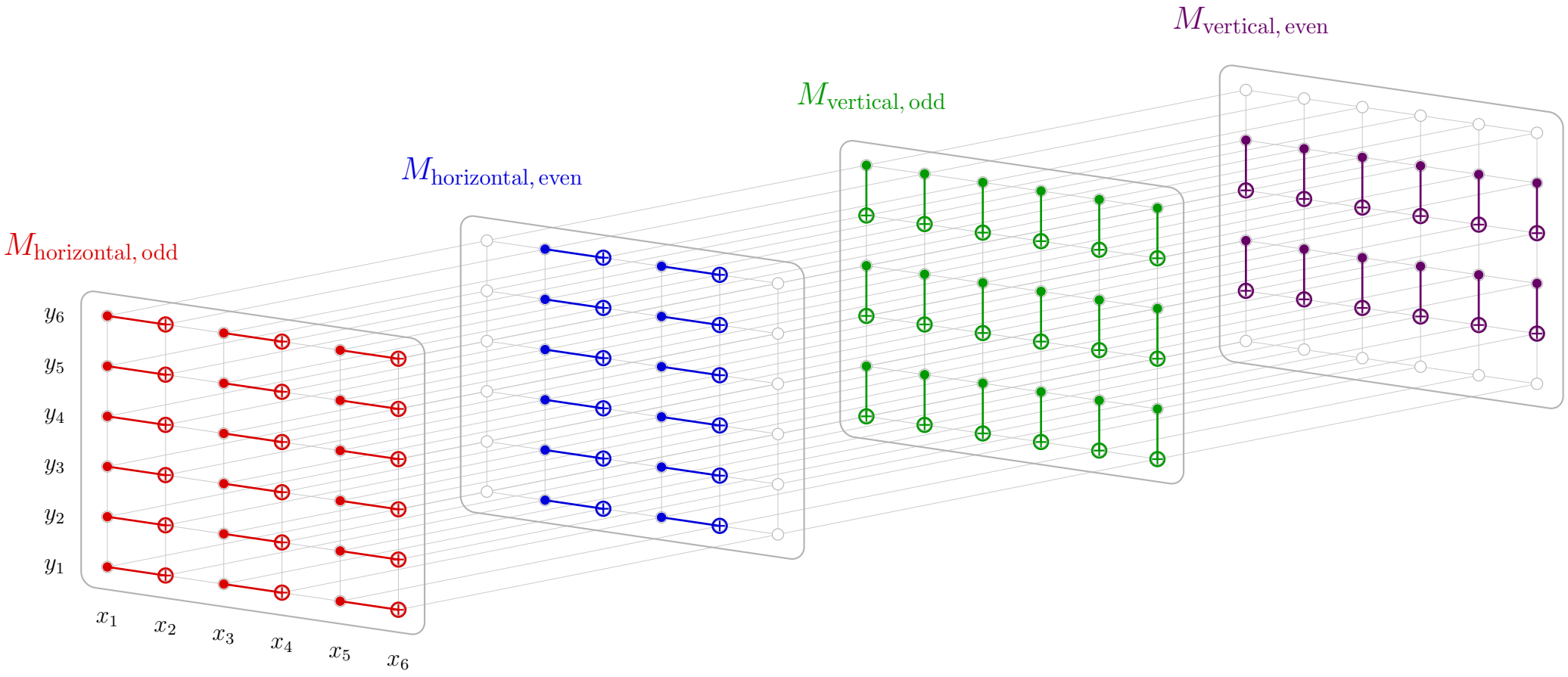
\begin{figure}[t]
    \centering
    \begin{adjustbox}{width=0.88\linewidth}
        \begin{tikzpicture}[
    line cap=round,
    line join=round,
    every node/.style={inner sep=0pt, outer sep=0pt},
    layergrid/.style={draw=gray!42, line width=0.36pt},
    layerframe/.style={draw=gray!60, line width=0.80pt, rounded corners=7pt},
    interwire/.style={draw=gray!40, line width=0.34pt},
    ghost/.style={
        circle,
        draw=gray!55,
        fill=white,
        line width=0.45pt,
        minimum size=5.7pt,
        inner sep=0pt
    }
]

\colorlet{cHe}{red!85!black}
\colorlet{cHo}{blue!85!black}
\colorlet{cVe}{green!60!black}
\colorlet{cVo}{violet!80!black}

\def\dx{1.02}
\def\dy{0.88}
\def\sl{-0.15}

\def\Ax{0.00}   \def\Ay{0.00}
\def\Bx{6.65}   \def\By{1.32}
\def\Cx{13.30}  \def\Cy{2.64}
\def\Dx{19.95}  \def\Dy{3.96}

\def\fmin{0.55}
\def\fmax{6.45}

\newcommand{\Ctrl}[2]{
  \fill[#1] (#2) circle[radius=2.35pt];
}

\newcommand{\Targ}[2]{
  \draw[#1,line width=1.00pt] (#2) circle[radius=3.55pt];
  \draw[#1,line width=0.86pt] ($(#2)+(-2.35pt,0)$) -- ($(#2)+(2.35pt,0)$);
  \draw[#1,line width=0.86pt] ($(#2)+(0,-2.35pt)$) -- ($(#2)+(0,2.35pt)$);
}

\newcommand{\MakeLayerCoords}[3]{
  \foreach \x in {1,...,6}{
    \pgfmathsetmacro{\XX}{#2 + (\x-1)*\dx}
    \foreach \y in {1,...,6}{
      \pgfmathsetmacro{\YY}{#3 + (\y-1)*\dy + (\x-1)*\sl}
      \coordinate (q#1-\x-\y) at (\XX,\YY);
    }
  }

  \pgfmathsetmacro{\swx}{#2 + (\fmin-1)*\dx}
  \pgfmathsetmacro{\swy}{#3 + (\fmin-1)*\dy + (\fmin-1)*\sl}
  \coordinate (sw#1) at (\swx,\swy);

  \pgfmathsetmacro{\sex}{#2 + (\fmax-1)*\dx}
  \pgfmathsetmacro{\sey}{#3 + (\fmin-1)*\dy + (\fmax-1)*\sl}
  \coordinate (se#1) at (\sex,\sey);

  \pgfmathsetmacro{\nex}{#2 + (\fmax-1)*\dx}
  \pgfmathsetmacro{\ney}{#3 + (\fmax-1)*\dy + (\fmax-1)*\sl}
  \coordinate (ne#1) at (\nex,\ney);

  \pgfmathsetmacro{\nwx}{#2 + (\fmin-1)*\dx}
  \pgfmathsetmacro{\nwy}{#3 + (\fmax-1)*\dy + (\fmin-1)*\sl}
  \coordinate (nw#1) at (\nwx,\nwy);
}

\MakeLayerCoords{A}{\Ax}{\Ay}
\MakeLayerCoords{B}{\Bx}{\By}
\MakeLayerCoords{C}{\Cx}{\Cy}
\MakeLayerCoords{D}{\Dx}{\Dy}

\newcommand{\DrawPassiveLayer}[1]{
  \foreach \y in {1,...,6}{
    \draw[layergrid] (q#1-1-\y) -- (q#1-6-\y);
  }

  \foreach \x in {1,...,6}{
    \draw[layergrid] (q#1-\x-1) -- (q#1-\x-6);
  }

  \foreach \x in {1,...,6}{
    \foreach \y in {1,...,6}{
      \node[ghost] at (q#1-\x-\y) {};
    }
  }

  \draw[layerframe] (sw#1) -- (se#1) -- (ne#1) -- (nw#1) -- cycle;
}

\foreach \x in {1,...,6}{
  \foreach \y in {1,...,6}{
    \draw[interwire] (qA-\x-\y) -- (qB-\x-\y);
    \draw[interwire] (qB-\x-\y) -- (qC-\x-\y);
    \draw[interwire] (qC-\x-\y) -- (qD-\x-\y);
  }
}

\DrawPassiveLayer{A}
\DrawPassiveLayer{B}
\DrawPassiveLayer{C}
\DrawPassiveLayer{D}

\foreach \y in {1,...,6}{
  \foreach \x/\xp in {1/2,3/4,5/6}{
    \draw[cHe,line width=1.02pt] (qA-\x-\y) -- (qA-\xp-\y);
    \Ctrl{cHe}{qA-\x-\y}
    \Targ{cHe}{qA-\xp-\y}
  }
}

\foreach \y in {1,...,6}{
  \foreach \x/\xp in {2/3,4/5}{
    \draw[cHo,line width=1.02pt] (qB-\x-\y) -- (qB-\xp-\y);
    \Ctrl{cHo}{qB-\x-\y}
    \Targ{cHo}{qB-\xp-\y}
  }
}

\foreach \x in {1,...,6}{
  \foreach \yl/\yu in {1/2,3/4,5/6}{
    \draw[cVe,line width=1.02pt] (qC-\x-\yl) -- (qC-\x-\yu);
    \Ctrl{cVe}{qC-\x-\yu}
    \Targ{cVe}{qC-\x-\yl}
  }
}

\foreach \x in {1,...,6}{
  \foreach \yl/\yu in {2/3,4/5}{
    \draw[cVo,line width=1.02pt] (qD-\x-\yl) -- (qD-\x-\yu);
    \Ctrl{cVo}{qD-\x-\yu}
    \Targ{cVo}{qD-\x-\yl}
  }
}

\node[font=\Large, text=cHe] at ($(nwA)+(0.18,0.72)$) {$M_{\mathrm{horizontal, \, odd}}$};
\node[font=\Large, text=cHo] at ($(nwB)+(0.55,0.72)$) {$M_{\mathrm{horizontal, \, even}}$};
\node[font=\Large, text=cVe] at ($(nwC)+(0.55,0.72)$) {$M_{\mathrm{vertical, \, odd}}$};
\node[font=\Large, text=cVo] at ($(nwD)+(0.55,0.72)$) {$M_{\mathrm{vertical, \, even}}$};

\foreach \x in {1,...,6}{
  \node[font=\large] at ($(qA-\x-1)+(0,-0.92)$) {$x_{\x}$};
}

\foreach \y in {1,...,6}{
  \node[font=\large] at ($(qA-1-\y)+(-0.92,0)$) {$y_{\y}$};
}

\end{tikzpicture}
    \end{adjustbox}
    \caption{Checkerboard decomposition of a $6\times6$ grid. The hardware edges are partitioned into four disjoint matchings according to their orientation and coordinate parity. Edges within each matching are vertex-disjoint and can therefore be applied in parallel. Cycling through the four matchings defines one checkerboard round of the hardware-aware CNOT schedule, with the two CNOT orientations on each edge included as separate candidate gates.}
    \label{fig:checkerboard_schedule}
\end{figure}

One ansatz round applies the eight directed micro-layers in the fixed order
\begin{equation}
\begin{aligned}
&
\mathcal M_{\mathrm{h,odd},\rightarrow},
\mathcal M_{\mathrm{h,odd},\leftarrow},
\mathcal M_{\mathrm{h,even},\rightarrow},
\mathcal M_{\mathrm{h,even},\leftarrow},
\\
&
\mathcal M_{\mathrm{v,odd},\rightarrow},
\mathcal M_{\mathrm{v,odd},\leftarrow},
\mathcal M_{\mathrm{v,even},\rightarrow},
\mathcal M_{\mathrm{v,even},\leftarrow}.
\end{aligned}
\label{eq:appendix_grid_round}
\end{equation}
The four matchings in Fig.~\ref{fig:checkerboard_schedule} give eight directed micro-layers per ansatz round.

The rectangular grid contains
\begin{equation}
|E_{\mathrm{grid}}|
=
R(C-1)+(R-1)C
=
2RC-R-C
\end{equation}
nearest-neighbor edges. For a fully occupied grid, each edge appears once in each CNOT orientation per round, so the number of binary circuit variables in $D$ rounds is
\begin{equation}
M_{\mathrm{grid}}
=
2D\left(2RC-R-C\right).
\label{eq:appendix_grid_parameter_count}
\end{equation}
For a partially occupied grid, only edges joining two active vertices contribute, giving $2D|E_{\mathrm{ans}}|$ variables.

\subsection{Heavy-Hex Matching Schedule}
\label{app:heavy_hex_matching_schedule}

The heavy-hex ansatz graph is bipartite and has maximum degree three. Following the three-edge-coloring construction used for heavy-hex connectivity by \citet{Pelofske2024}, we partition the ansatz edges into three pairwise disjoint matching layers. We define a deterministic coloring
\begin{equation}
\chi:
E_{\mathrm{ans}}
\longrightarrow
\{0,1,2\},
\end{equation}
such that
\begin{equation}
\chi(e)\neq\chi(e')
\qquad
\text{whenever }
e\neq e' \text{ and } e\cap e'\neq\varnothing,
\label{eq:appendix_heavy_hex_edge_coloring}
\end{equation}
and define
\begin{equation}
M_a
=
\left\{
e\in E_{\mathrm{ans}}
\,\middle|\,
\chi(e)=a
\right\},
\qquad
a\in\{0,1,2\}.
\label{eq:appendix_heavy_hex_matchings}
\end{equation}
Thus,
\begin{equation}
E_{\mathrm{ans}}
=
M_0
\mathbin{\dot\cup}
M_1
\mathbin{\dot\cup}
M_2.
\end{equation}

For reproducibility, undirected edges are represented canonically as
\begin{equation}
\bigl(\min\{i,j\},\max\{i,j\}\bigr)
\end{equation}
and processed in lexicographic order by the deterministic edge-coloring procedure. The resulting nonempty color classes are labeled according to the lexicographically smallest edge contained in each class.

For each edge $\{i,j\}\in M_a$ with $i<j$, define the two directed micro-layers
\begin{align}
\mathcal M_{a,\rightarrow}
&=
\left\{
\CNOT_{i\rightarrow j}
:
\{i,j\}\in M_a,\ i<j
\right\},
\\
\mathcal M_{a,\leftarrow}
&=
\left\{
\CNOT_{j\rightarrow i}
:
\{i,j\}\in M_a,\ i<j
\right\}.
\label{eq:appendix_heavy_hex_directed_matchings}
\end{align}

One ansatz round applies the six directed micro-layers in the fixed order
\begin{equation}
\mathcal M_{0,\rightarrow},
\mathcal M_{0,\leftarrow},
\mathcal M_{1,\rightarrow},
\mathcal M_{1,\leftarrow},
\mathcal M_{2,\rightarrow},
\mathcal M_{2,\leftarrow}.
\label{eq:appendix_heavy_hex_round}
\end{equation}
The heavy-hex schedule therefore contains three undirected matching layers and six directed micro-layers per round. For $D$ ansatz rounds, the number of binary CNOT variables is
\begin{equation}
M_{\mathrm{hh}}
=
2D|E_{\mathrm{ans}}|.
\label{eq:appendix_heavy_hex_parameter_count}
\end{equation}

\subsection{Fully Connected Round-Robin Schedule}
\label{app:complete_graph_schedule}

For the fully connected ansatz, the interaction graph is the complete graph
\begin{equation}
G_{\mathrm{ans}}
=
K_N.
\end{equation}
Its edges can be partitioned into a minimum number of pairwise disjoint matchings using a standard one-factorization of the complete graph \citep{Wallis1973}. For even $N$, $K_N$ admits a one-factorization into $N-1$ perfect matchings,
\begin{equation}
E_{\mathrm{ans}}
=
M_0
\mathbin{\dot\cup}
M_1
\mathbin{\dot\cup}
\cdots
\mathbin{\dot\cup}
M_{N-2}.
\end{equation}

A deterministic construction is obtained by fixing one vertex and cyclically rotating the remaining $N-1$ vertices. With logical vertices labeled $0,\ldots,N-1$, define
\begin{equation}
M_r
=
\left\{
\{N-1,r\}
\right\}
\cup
\left\{
\left\{
(r+s)\bmod (N-1),
(r-s)\bmod (N-1)
\right\}
\,\middle|\,
s=1,\ldots,\frac{N}{2}-1
\right\},
\label{eq:appendix_full_connectivity_matchings_even}
\end{equation}
for $r=0,\ldots,N-2$.

For odd $N$, we introduce one auxiliary dummy vertex, apply the same construction to $K_{N+1}$, and remove the edge incident on the dummy vertex from each matching. This yields $N$ near-perfect matchings whose disjoint union is again $E_{\mathrm{ans}}$, with one logical vertex idle in each matching layer.

For every edge $\{i,j\}\in M_r$ with $i<j$, define the two directed micro-layers
\begin{align}
\mathcal M_{r,\rightarrow}
&=
\left\{
\CNOT_{i\rightarrow j}
\;\middle|\;
\{i,j\}\in M_r,\ i<j
\right\},
\\
\mathcal M_{r,\leftarrow}
&=
\left\{
\CNOT_{j\rightarrow i}
\;\middle|\;
\{i,j\}\in M_r,\ i<j
\right\}.
\label{eq:appendix_full_connectivity_directed_matchings}
\end{align}

One ansatz round applies the two directions of each matching consecutively,
\begin{equation}
\mathcal M_{0,\rightarrow},
\mathcal M_{0,\leftarrow},
\mathcal M_{1,\rightarrow},
\mathcal M_{1,\leftarrow},
\ldots,
\mathcal M_{L-1,\rightarrow},
\mathcal M_{L-1,\leftarrow},
\label{eq:appendix_full_connectivity_round}
\end{equation}
where
\begin{equation}
L
=
\begin{cases}
N-1, & N\ \text{even},\\
N,   & N\ \text{odd}.
\end{cases}
\end{equation}

The fully connected schedule therefore contains $L$ undirected matching layers and $2L$ directed micro-layers per round. Since every undirected pair appears exactly once in the decomposition and both CNOT directions are included, $D$ ansatz rounds contain
\begin{equation}
M_{\mathrm{fc}}
=
2D\binom{N}{2}
=
DN(N-1)
\label{eq:appendix_full_connectivity_parameter_count}
\end{equation}
binary CNOT variables.

\section{Proofs for the Minimum-Spanning-Tree Routing Construction}
\label{app:mst_routing_proofs}

This appendix gives the proofs of
Lemma~\ref{lem:tree_parity_gathering} and
Proposition~\ref{prop:support_mst_bound} used in the construction of the
minimum-spanning-tree routing objective.

\subsection{Parity Gathering on a Routing Tree}
\label{app:tree_parity_gathering_proof}

\begin{proof}[Proof of Lemma~\ref{lem:tree_parity_gathering}]
Root the tree at $r$. In the first pass, visit every routing vertex in $V(R)\setminus S$ in increasing order of depth and apply a CNOT from that vertex to its parent. This pass uses $n-k$ gates. In the second pass, visit every nonroot vertex in decreasing order of depth and apply a CNOT from that vertex to its parent. This pass uses $n-1$ gates. By linearity over $\Ftwo$, the initial bit on each routing vertex reaches the root twice and cancels, while the initial bit on each support vertex reaches it once. The root stores the parity of the bits on $S$. The compute circuit uses $(n-k)+(n-1)=2n-k-1$ gates, and its inverse has the same size.
\end{proof}

\subsection{Support-MST Routing Bound}
\label{app:support_mst_routing_bound_proof}

\begin{proof}[Proof of Proposition~\ref{prop:support_mst_bound}]
The union $H_S$ is connected and contains every vertex in $S$. Its number of edges is at most the sum of the selected path lengths, which equals $\tau_{G_{\mathrm{hw}}}(S)$. A spanning tree $R_S$ has no more edges than $H_S$. Since a tree has one more vertex than edge, Eq.~\eqref{eq:routing_tree_size_bound} follows. Substituting $n=|V(R_S)|$ and $k=|S|$ into Eq.~\eqref{eq:full_tree_gadget_count} gives Eq.~\eqref{eq:mst_cnot_upper_bound}.
\end{proof}

\section{Fermionic Mode-Ordering Conventions}
\label{app:mode_orderings}

This appendix gives the explicit mode-ordering conventions used in the numerical benchmarks. The mathematical definitions use one-based register indices, consistent with $[N] = \{1, \ldots, N\}$. The implementation uses the equivalent zero-based indices obtained by subtracting one from every register position.

\subsection{Fermi--Hubbard Mode Orderings}
For an $L_x \times L_y$ lattice, let
\begin{equation}
    \mathcal{S}
    =
    \{1, \ldots, L_x\}
    \times
    \{1, \ldots, L_y\},
    \qquad
    L = L_x L_y,
\end{equation}
and denote a lattice site as
\begin{equation}
    r = (x,y) \in \mathcal S.
\end{equation}
A site ordering is a bijection
\begin{equation}
    s: \mathcal{S} \longrightarrow [L],
\end{equation}
which assigns each lattice site to a position in a one-dimensional site sequence.

The row-major site ordering is
\begin{equation}
    s_{\mathrm{row}}(x,y) = (y-1) L_x + x 
    \label{eq:row_major_ordering_appendix}
\end{equation}
The sites are therefore traversed from left to right within each row and the rows are traversed consecutively.

The snake site ordering reverses the traversal direction on alternating rows,
\begin{equation}
    s_{\mathrm{snake}}(x,y)
    =
    \begin{cases}
        (y-1) L_x + x, & y\ \text{even}, \\
        (y-1) L_x + (L_x - x + 1), & y\ \text{odd}.
    \end{cases}
\label{eq:snake_ordering_appendix}
\end{equation}

Given a site ordering $s$, the interleaved spin ordering places the two spin modes belonging to each site consecutively:
\begin{align}
    \eta_{s, \mathrm{int}}(r, \uparrow)
    &= 2s(r) - 1,
    \\
    \eta_{s, \mathrm{int}}(r,\downarrow)
    &=
    2s(r).
\label{eq:interleaved_spin_ordering_appendix}
\end{align}
The corresponding register order is
\begin{equation}
    (r_1,\uparrow),
    (r_1,\downarrow),
    (r_2,\uparrow),
    (r_2,\downarrow),
    \ldots,
    (r_L,\uparrow),
    (r_L,\downarrow),
\end{equation}
where the site labels refer to their positions under $s$.

The blocked spin ordering instead places the complete spin-up sector before the spin-down sector,
\begin{align}
    \eta_{s, \mathrm{blk}}(r,\uparrow)
    &= s(r),
    \\
    \eta_{s, \mathrm{blk}}(r,\downarrow)
    &= L + s(r).
\label{eq:blocked_spin_ordering_appendix}
\end{align}
The corresponding register order is
\begin{equation}
    (r_1,\uparrow), \ldots, (r_L,\uparrow),
    (r_1,\downarrow), \ldots, (r_L,\downarrow).
\end{equation}

\subsection{Molecular Spin-Orbital Ordering}

For the molecular benchmarks, we retain the ordering of the molecular orbitals returned by the PySCF electronic-structure calculation. Let $K$ denote the number of spatial molecular orbitals. The corresponding spin-orbital description contains
\begin{equation}
    N = 2K
\end{equation}
fermionic modes, which we label by pairs
\begin{equation}
    (p, \sigma),
    \qquad
    p \in [K],
    \qquad
    \sigma \in \{\alpha, \beta\}.
\end{equation}
Here, $p$ labels the molecular orbitals in the ordering returned by the PySCF calculation.
No additional permutation of this molecular-orbital index is applied.

Qiskit Nature uses a blocked spin convention for its site-based fermion--to--qubit mappers. We therefore define the molecular spin-orbital ordering by
\begin{align}
    \eta_{\mathrm{mol}}(p,\alpha)
    &= p,
    \\
    \eta_{\mathrm{mol}}(p,\beta)
    &= K+p,
\label{eq:molecular_blocked_ordering_appendix}
\end{align}
corresponding to
\begin{equation}
    (1,\alpha), (2,\alpha), \ldots, (K,\alpha), (1,\beta),(2,\beta), \ldots, (K,\beta).
\end{equation}

For unrestricted calculations, the alpha- and beta-spin molecular orbitals may correspond to different orbital coefficient matrices. Equation~\eqref{eq:molecular_blocked_ordering_appendix} specifies only their register ordering and does not identify an alpha orbital with the beta orbital carrying the same index.

\section{Molecular Benchmark Specification}
\label{app:molecular_benchmarks}

The molecular benchmark Hamiltonians are generated with PySCF~2.14.0 through the \texttt{PySCFDriver} interface of Qiskit Nature~0.8.0. Table~\ref{tab:molecular_benchmark_specification} summarizes the molecular geometries, basis sets, spin multiplicities, electron numbers, and resulting numbers of spatial and spin orbitals for all benchmark instances. All systems are neutral. Restricted Hartree--Fock (RHF) is used for the closed-shell instances, while the triplet O$_2$ instance is generated using restricted open-shell Hartree--Fock (ROHF). For a given molecule, the same fixed nuclear geometry is used for both STO-3G and 6-31G. Only the one-particle basis is changed. The complete molecular-orbital space returned by the corresponding Hartree--Fock calculation is retained: no frozen-core approximation, active-space truncation, particle-number reduction, or symmetry reduction is applied. The molecular-orbital ordering returned by PySCF is retained without an additional orbital permutation, and the resulting spin orbitals are arranged according to the blocked convention defined in Appendix~\ref{app:mode_orderings}. The nuclear-repulsion energy is stored separately as metadata and is not included in the fermionic operator. The exact fermionic Hamiltonians used in the experiments are included with the accompanying benchmark data.

The two-electron integrals produced by the PySCF/Qiskit Nature pipeline are non-antisymmetrized electron-repulsion integrals. Qiskit Nature converts the two-body tensor to its physicists' index ordering and includes the factor $1/2$ when constructing the spin-orbital second-quantized coefficients. Consequently, $h_{pqrs}$ in Eq.~\eqref{eq:molecular_hamiltonian} denotes non-antisymmetrized two-electron integrals.

All fermionic and Pauli Hamiltonians are subsequently processed according to the common Hamiltonian preprocessing convention defined in Appendix~\ref{app:benchmark_conventions}.

\begin{table*}[htbp]
\caption{
    Molecular benchmark instances.
    $N_{\mathrm{sp}}$, $N_{\mathrm{so}}$, and $N_e$ denote the numbers of spatial orbitals, spin orbitals, and electrons, respectively, and $2S+1$ denotes the spin multiplicity. Cartesian coordinates are given in \AA. All systems are neutral and use the complete molecular-orbital space without frozen-core or active-space reduction.
}
\label{tab:molecular_benchmark_specification}

\begingroup
\setlength{\tabcolsep}{5pt}
\renewcommand{\arraystretch}{1.08}
\newcommand{\atom}[1]{\makebox[1.5em][l]{#1}}

\centering
\tablebodyfont
\begin{adjustbox}{max width=\linewidth}
\begin{tabular}{llccccc}
\toprule

Molecule
& Basis
& $N_{\mathrm{sp}}$
& $N_{\mathrm{so}}$
& $N_e$
& $2S+1$
& Cartesian geometry (\AA)
\\
\midrule

H$_2$
&
\begin{tabular}[c]{@{}l@{}}
STO-3G \\
6-31G
\end{tabular}
&
\begin{tabular}[c]{@{}r@{}}
2 \\
4
\end{tabular}
&
\begin{tabular}[c]{@{}r@{}}
4 \\
8
\end{tabular}
&
\begin{tabular}[c]{@{}r@{}}
2 \\
2
\end{tabular}
&
\begin{tabular}[c]{@{}r@{}}
1 \\
1
\end{tabular}
&
\begin{tabular}[c]{@{}l@{\quad}r@{\quad}r@{\quad}r@{}}
\atom{H} & \phantom{-}0.000 & \phantom{-}0.000 & \phantom{-}0.000 \\
\atom{H} & \phantom{-}0.000 & \phantom{-}0.000 & \phantom{-}0.735
\end{tabular} \\
\midrule

LiH
&
\begin{tabular}[c]{@{}l@{}}
STO-3G \\
6-31G
\end{tabular}
&
\begin{tabular}[c]{@{}r@{}}
6 \\
11
\end{tabular}
&
\begin{tabular}[c]{@{}r@{}}
12 \\
22
\end{tabular}
&
\begin{tabular}[c]{@{}r@{}}
4 \\
4
\end{tabular}
&
\begin{tabular}[c]{@{}r@{}}
1 \\
1
\end{tabular}
&
\begin{tabular}[c]{@{}l@{\quad}r@{\quad}r@{\quad}r@{}}
\atom{Li} & \phantom{-}0.000 & \phantom{-}0.000 & \phantom{-}0.000 \\
\atom{H} & \phantom{-}0.000 & \phantom{-}0.000 & \phantom{-}1.595
\end{tabular} \\
\midrule

H$_2$O
&
\begin{tabular}[c]{@{}l@{}}
STO-3G \\
6-31G
\end{tabular}
&
\begin{tabular}[c]{@{}r@{}}
7 \\
13
\end{tabular}
&
\begin{tabular}[c]{@{}r@{}}
14 \\
26
\end{tabular}
&
\begin{tabular}[c]{@{}r@{}}
10 \\
10
\end{tabular}
&
\begin{tabular}[c]{@{}r@{}}
1 \\
1
\end{tabular}
&
\begin{tabular}[c]{@{}l@{\quad}r@{\quad}r@{\quad}r@{}}
\atom{O} & \phantom{-}0.000 & \phantom{-}0.000 & \phantom{-}0.000 \\
\atom{H} & \phantom{-}0.757 & \phantom{-}0.586 & \phantom{-}0.000 \\
\atom{H} & -0.757 & \phantom{-}0.586 & \phantom{-}0.000
\end{tabular} \\
\midrule

CH$_4$
&
\begin{tabular}[c]{@{}l@{}}
STO-3G \\
6-31G
\end{tabular}
&
\begin{tabular}[c]{@{}r@{}}
9 \\
17
\end{tabular}
&
\begin{tabular}[c]{@{}r@{}}
18 \\
34
\end{tabular}
&
\begin{tabular}[c]{@{}r@{}}
10 \\
10
\end{tabular}
&
\begin{tabular}[c]{@{}r@{}}
1 \\
1
\end{tabular}
&
\begin{tabular}[c]{@{}l@{\quad}r@{\quad}r@{\quad}r@{}}
\atom{C} & \phantom{-}0.000 & \phantom{-}0.000 & \phantom{-}0.000 \\
\atom{H} & \phantom{-}0.629 & \phantom{-}0.629 & \phantom{-}0.629 \\
\atom{H} & -0.629 & -0.629 & \phantom{-}0.629 \\
\atom{H} & -0.629 & \phantom{-}0.629 & -0.629 \\
\atom{H} & \phantom{-}0.629 & -0.629 & -0.629
\end{tabular} \\
\midrule

O$_2$
&
\begin{tabular}[c]{@{}l@{}}
STO-3G \\
6-31G
\end{tabular}
&
\begin{tabular}[c]{@{}r@{}}
10 \\
18
\end{tabular}
&
\begin{tabular}[c]{@{}r@{}}
20 \\
36
\end{tabular}
&
\begin{tabular}[c]{@{}r@{}}
16 \\
16
\end{tabular}
&
\begin{tabular}[c]{@{}r@{}}
3 \\
3
\end{tabular}
&
\begin{tabular}[c]{@{}l@{\quad}r@{\quad}r@{\quad}r@{}}
\atom{O} & \phantom{-}0.000 & \phantom{-}0.000 & \phantom{-}0.000 \\
\atom{O} & \phantom{-}0.000 & \phantom{-}0.000 & \phantom{-}1.208
\end{tabular} \\
\midrule

NaF
&
\begin{tabular}[c]{@{}l@{}}
STO-3G \\
6-31G
\end{tabular}
&
\begin{tabular}[c]{@{}r@{}}
14 \\
22
\end{tabular}
&
\begin{tabular}[c]{@{}r@{}}
28 \\
44
\end{tabular}
&
\begin{tabular}[c]{@{}r@{}}
20 \\
20
\end{tabular}
&
\begin{tabular}[c]{@{}r@{}}
1 \\
1
\end{tabular}
&
\begin{tabular}[c]{@{}l@{\quad}r@{\quad}r@{\quad}r@{}}
\atom{Na} & \phantom{-}0.000 & \phantom{-}0.000 & \phantom{-}0.000 \\
\atom{F} & \phantom{-}0.000 & \phantom{-}0.000 & \phantom{-}1.926
\end{tabular} \\
\midrule

CO$_2$
&
\begin{tabular}[c]{@{}l@{}}
STO-3G \\
6-31G
\end{tabular}
&
\begin{tabular}[c]{@{}r@{}}
15 \\
27
\end{tabular}
&
\begin{tabular}[c]{@{}r@{}}
30 \\
54
\end{tabular}
&
\begin{tabular}[c]{@{}r@{}}
22 \\
22
\end{tabular}
&
\begin{tabular}[c]{@{}r@{}}
1 \\
1
\end{tabular}
&
\begin{tabular}[c]{@{}l@{\quad}r@{\quad}r@{\quad}r@{}}
\atom{O} & \phantom{-}0.000 & \phantom{-}0.000 & -1.160 \\
\atom{C} & \phantom{-}0.000 & \phantom{-}0.000 & \phantom{-}0.000 \\
\atom{O} & \phantom{-}0.000 & \phantom{-}0.000 & \phantom{-}1.160
\end{tabular} \\

\bottomrule
\end{tabular}
\end{adjustbox}

\endgroup
\end{table*}

\section{Empirical Ansatz-Depth Calibration}
\label{app:depth_calibration}

The expressive family defined by the parameterizable CNOT circuit grows with the number of ansatz rounds $D$. Increasing $D$ enlarges the set of accessible fermion--to--qubit mappings, but also increases the number of binary optimization variables and can make the stochastic optimization problem more difficult to converge. We therefore determine the ansatz depth in a separate calibration study rather than fixing the same number of rounds for all system sizes.
The calibration is performed separately for the
Fermi--Hubbard and molecular benchmark families, while using the same ansatz and stochastic optimization protocol. The complete configuration is summarized in Table~\ref{tab:ansatz_depth_calibration}.

\begin{table*}[htbp]
    \caption{
        Configuration of the empirical ansatz-depth calibration. Model-specific settings are shown separately for the square Fermi--Hubbard and molecular Hamiltonians, while the stochastic optimization parameters are held fixed across both studies.
    }
    \label{tab:ansatz_depth_calibration}

    \begingroup
    \setlength{\tabcolsep}{4pt}

    \newcommand{\paramcell}[1]{\parbox[t]{0.27\textwidth}{\raggedright #1}}
    \newcommand{\modelcell}[1]{\parbox[t]{0.33\textwidth}{\centering #1}}

    \centering
    \tablebodyfont
    \begin{adjustbox}{max width=\linewidth}
    \begin{tabular}{@{}lll@{}}
    \toprule

        \paramcell{Parameter}
        & \modelcell{Fermi--Hubbard}
        & \modelcell{Molecular} \\
        \midrule

        \multicolumn{3}{c}{\textit{Model and benchmark configuration}} \\
        \midrule

        \paramcell{Calibration instances}
        & \modelcell{$L\times L$, $L\in\{4,5,6,7,8,9\}$}
        & \modelcell{H$_2$, LiH, H$_2$O, CH$_4$, O$_2$} \\

        \paramcell{Hamiltonian specification}
        & \modelcell{$(t,U,\mu)=(1,4,0)$, open boundary conditions}
        & \modelcell{STO-3G, full molecular-orbital space} \\

        \paramcell{Mode ordering}
        & \modelcell{snake sites, blocked spin}
        & \modelcell{fixed PySCF ordering} \\

        \midrule
        \multicolumn{3}{c}{\textit{Ansatz-depth calibration}} \\
        \midrule

        \paramcell{Reference mapping}
        & \multicolumn{2}{c}{Jordan--Wigner} \\

        \paramcell{Objective}
        & \multicolumn{2}{c}{mean nonidentity Pauli weight} \\

        \paramcell{Ansatz}
        & \multicolumn{2}{c}{line-brickwall CNOT ansatz} \\

        \paramcell{Initial ansatz rounds $D$}
        & \multicolumn{2}{c}{$\{1,2,3,4,5,6,7,8,9,10\}$} \\

        \paramcell{ARM samples per step $S$}
        & \multicolumn{2}{c}{$\{4,16,64,256,1024,4096,16384\}$} \\

        \paramcell{Seed aggregation}
        & \multicolumn{2}{c}{median improvement over five independent seeds} \\

        \paramcell{Saturation thresholds}
        & \multicolumn{2}{c}{$\tau\in\{0.95,0.99\}$} \\

        \midrule
        \multicolumn{3}{c}{\textit{Common optimization configuration}} \\
        \midrule

        \paramcell{Optimizer iterations}
        & \multicolumn{2}{c}{$300$} \\

        \paramcell{Learning rate $\eta$}
        & \multicolumn{2}{c}{$0.3$} \\

        \paramcell{Initial logit $\theta_0$}
        & \multicolumn{2}{c}{$0.0$} \\

        \paramcell{Adam parameters $(\beta_1,\beta_2,\epsilon)$}
        & \multicolumn{2}{c}{$(0.9,0.999,10^{-8})$} \\

        \paramcell{Gradient-norm clipping}
        & \multicolumn{2}{c}{$6.0$} \\

        \paramcell{Logit bounds}
        & \multicolumn{2}{c}{$[-5,5]$} \\

        \paramcell{Optimizer seeds}
        & \multicolumn{2}{c}{$\{0,1,2,3,4\}$} \\

        \paramcell{Wall-clock limit}
        & \multicolumn{2}{c}{$3600\,\mathrm{s}$ per seeded run} \\

    \bottomrule
    \end{tabular}
    \end{adjustbox}

    \endgroup
\end{table*}

We perform the depth calibration using the mean nonidentity Pauli-weight objective. All runs use the Jordan--Wigner reference encoding, the fixed mode-ordering conventions specified in Appendix~\ref{app:mode_orderings}, and the line-brickwall CNOT ansatz used in the structural benchmarks. For every calibration instance, we sweep both the number of ansatz rounds $D$ and the number of ARM samples per optimizer step $S$, while keeping the number of optimizer iterations fixed. All remaining optimization parameters are held constant throughout the sweep. In particular, the learning rate and initial logits are fixed independently of the subsequent hyperparameter calibration so that the depth selection does not depend on parameters determined using the resulting depth schedule.

Increasing $S$ reduces the sampling variance of the ARM gradient estimator. The sampling sweep is therefore included to distinguish insufficient ansatz depth from poor optimization convergence caused by an excessively noisy gradient estimate. We emphasize that at a fixed number of optimizer steps, increasing $S$ also increases the number of objective evaluations and, therefore, also the computational runtime. We compare hyperparameter settings separately in Appendix~\ref{app:arm_hyperparameters}.

The resulting depth policies are subsequently used for all structural optimization objectives considered in the benchmark study. This assumes that the ansatz depth required to access useful mapping transformations transfers reasonably across these closely related objectives. We do not assume that the objective-specific optimization landscapes or exact saturation depths are identical.

\subsection{Empirical Saturation Criterion}
\label{app:depth_calibration_criterion}

For each calibration instance, let $C_{\mathrm{ref}}$ denote the cost of the Jordan--Wigner reference Hamiltonian. For ansatz depth $D$, sampling budget $S$, and optimizer seed $r$, let $C_{D,S,r}$ denote the lowest exact objective value encountered during the corresponding optimization run. We define the relative improvement over the reference mapping as
\begin{equation}
    I_{D,S,r}
    =
    100\,
    \frac{
        C_{\mathrm{ref}}-C_{D,S,r}
    }{
        C_{\mathrm{ref}}
    } .
    \label{eq:depth_calibration_seed_improvement}
\end{equation}
For each pair $(D,S)$, the independent optimizer seeds are aggregated by their median,
\begin{equation}
    I(D,S)
    =
    \operatorname*{median}_{r}
    I_{D,S,r}.
    \label{eq:depth_calibration_median_improvement}
\end{equation}
These median improvements form the response surfaces shown below.

Although the ansatz families are nested with increasing depth, the improvement found by the finite stochastic optimization does not necessarily increase monotonically with $D$. A deeper ansatz contains the shallower circuit family as a special case, but the optimizer is not guaranteed to recover or improve upon the best solution found at a smaller depth within a finite sampling budget. Our aim is therefore to determine the smallest depth at which a prescribed fraction of the best observed performance has been reached. We define the best median improvement attained at or below depth $D$ as
\begin{equation}
    E(D)
    =
    \max_{\substack{
        d \in \mathcal{D}_{\mathrm{cal}}, \, d \leq D \\
        S \in \mathcal{S}_{\mathrm{cal}}
    }}
    I(d,S),
    \label{eq:depth_calibration_envelope}
\end{equation}
where $\mathcal{S}_{\mathrm{cal}}$ denotes the set of sampling budgets and $\mathcal{D}_\mathrm{cal}$ the set of ansatz depths investigated in Table~\ref{tab:ansatz_depth_calibration}, and $D_{\max} = \max \mathcal{D}_\mathrm{cal}$ denotes the largest depth included in the calibration.
It is useful to express the same quantity as a normalized cumulative response,
\begin{equation}
    A(D)
    =
    \frac{E(D)}{E(D_{\max})},
    \label{eq:depth_calibration_cumulative_response}
\end{equation}
which gives the fraction of the best observed improvement that has been acquired by depth $D$. For a saturation fraction $\tau$, we then define the empirical saturation depth as
\begin{equation}
    D_{\tau}
    =
    \min
    \left\{
        D \in \mathcal{D}_{\mathrm{cal}}
        \,\middle|\,
        A(D) \geq \tau
    \right\}.
    \label{eq:empirical_saturation_depth}
\end{equation}
We report $D_{95}$ and $D_{99}$ as diagnostics of the depth dependence. These quantities are empirical properties of the finite calibration sweep and do not imply global optimality of the learned mapping.

As described below, the two benchmark families exhibit qualitatively different behavior. The Fermi--Hubbard data support a size-dependent depth rule derived from $D_{99}$, whereas the molecular data saturate uniformly at shallow depth and are therefore summarized by a single fixed depth.

After determining the empirical saturation depth $D_\tau$, we also retain the smallest investigated ARM sampling budget that attains the same saturation criterion at this depth. We define
\begin{equation}
    S_\tau
    =
    \min
    \left\{
    S \in \mathcal{S}_{\mathrm{cal}}
    \, \middle| \,
    I\!\left(D_\tau, S\right)
    \geq
    \tau E(D_\mathrm{max})
    \right\}.
\label{eq:depth_calibration_sampling_budget}
\end{equation}
Thus, the sampling budget is not calibrated independently of the ansatz depth. Instead, $S_\tau$ is derived from the same depth--sampling sweep as the smallest sampling budget sufficient to realize the prescribed saturation level at the selected depth. The resulting values are subsequently used to construct the family- and size-dependent sampling policy employed in the hyperparameter calibration and final benchmark runs.

Both quantities are empirical properties of the finite calibration sweep. In particular, they depend on the investigated depth and sampling grids and on the finite stochastic optimization procedure, and therefore do not imply global optimality of the learned mapping.

\subsection{Fermi--Hubbard Depth Calibration}
\label{app:hubbard_depth_calibration}

\begin{figure*}[t]
    \centering
    \IfFileExists{Fig7.pdf}{\includegraphics[width=\textwidth]{Fig7.pdf}}{\includegraphics[width=\textwidth]{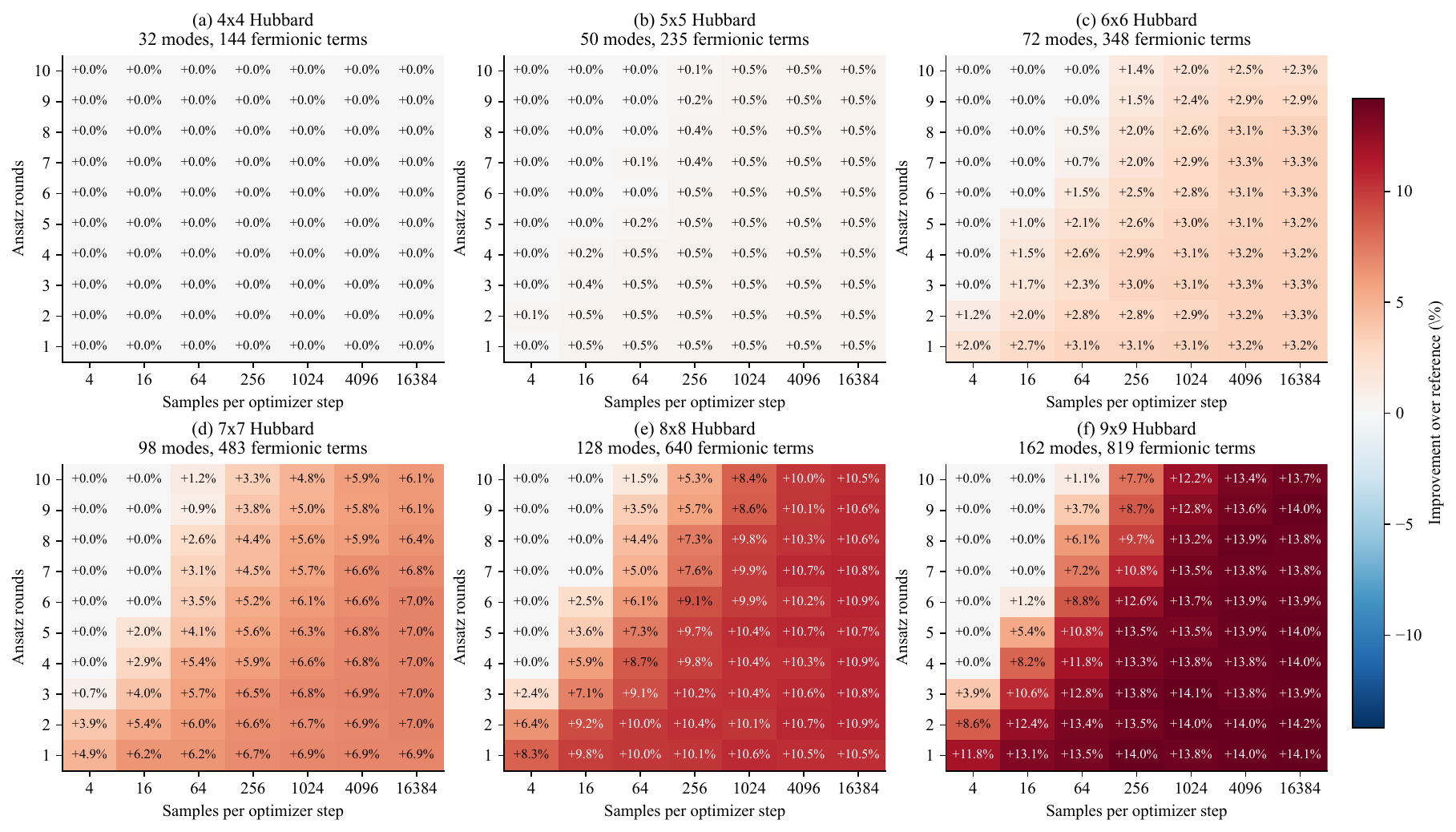}}
    \caption{
        Ansatz-depth calibration for the square Fermi--Hubbard
        Hamiltonians. Each panel shows the median improvement in mean nonidentity Pauli weight relative to the Jordan--Wigner reference as a function of the number of ansatz rounds $D$ and ARM samples per optimizer step $S$. Each entry is aggregated over five independent optimizer seeds according to Eq.~\eqref{eq:depth_calibration_median_improvement}.
    }
    \label{fig:hubbard_depth_calibration}
\end{figure*}

Figure~\ref{fig:hubbard_depth_calibration} shows the resulting response surface for square $L\times L$ Fermi--Hubbard lattices.

A least-squares fit to the lattice linear dimension gives
\begin{equation}
    D_{99}^{\mathrm{FH}}(L)
    =
    0.690\,L - 0.798.
    \label{eq:hubbard_D99_fit}
\end{equation}
We therefore use the conservative integer-valued depth schedule
\begin{equation}
    D_{\mathrm{FH}}(L)
    =
    \max
    \left\{
        1,\,
        \left\lceil
            0.690\,L - 0.798
        \right\rceil
    \right\}.
    \label{eq:hubbard_depth_schedule}
\end{equation}
The fitted relation is used only as an empirical depth-selection rule.

\subsection{Molecular Depth Calibration}
\label{app:molecular_depth_calibration}

\begin{figure*}[ht]
    \centering
    \IfFileExists{Fig8.pdf}{\includegraphics[width=\textwidth]{Fig8.pdf}}{\includegraphics[width=\textwidth]{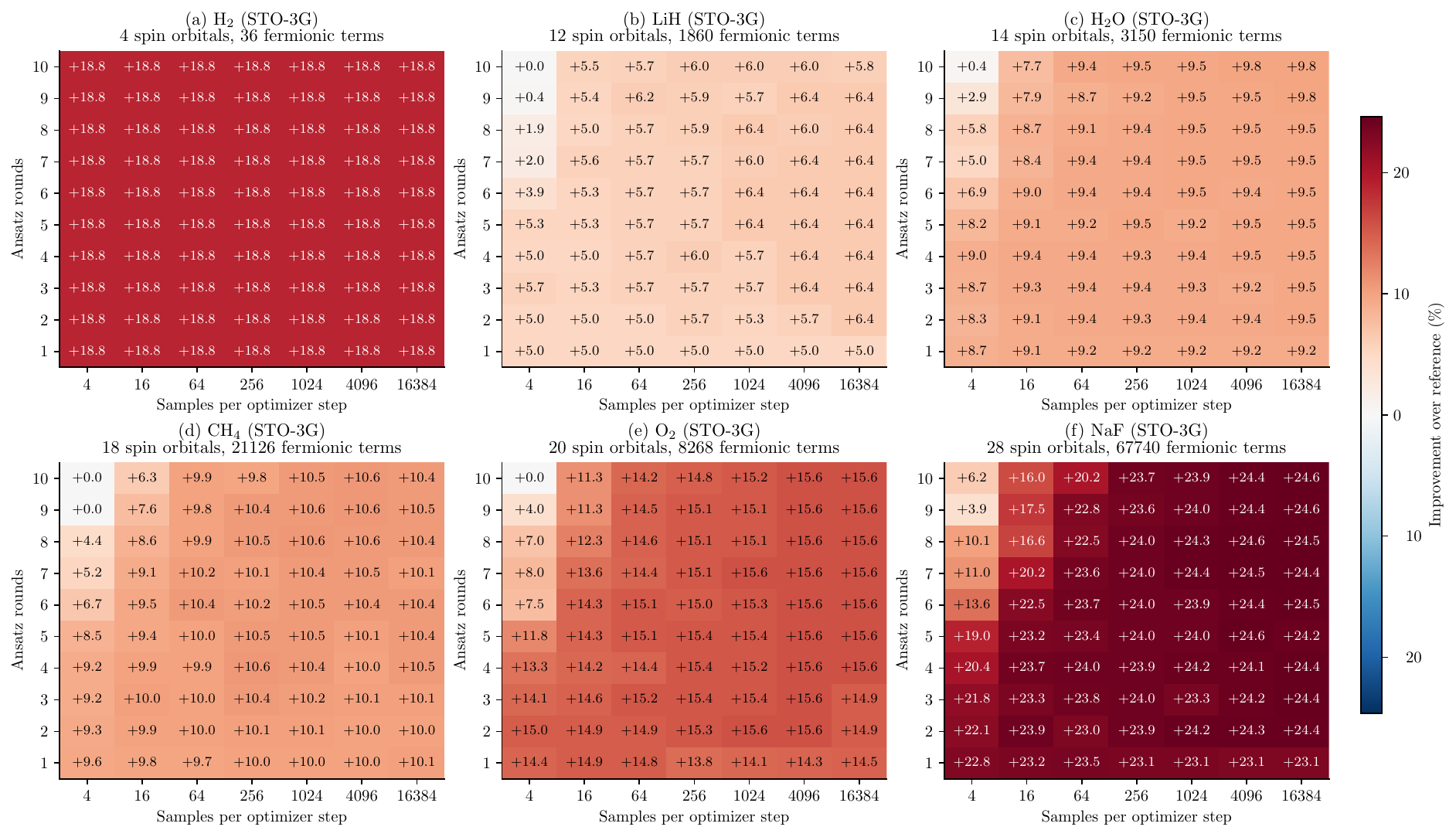}}
    \caption{
        Ansatz-depth calibration for the molecular Hamiltonians. Each panel shows the median improvement in mean nonidentity Pauli weight relative to the Jordan--Wigner reference as a function of the number of ansatz rounds $D$ and ARM samples per optimizer step $S$. Each entry is aggregated over five independent optimizer seeds according to Eq.~\eqref{eq:depth_calibration_median_improvement}.
    }
    \label{fig:molecular_depth_calibration}
\end{figure*}

The same calibration procedure is performed for the molecular STO-3G instances. Figure~\ref{fig:molecular_depth_calibration} shows the corresponding response surfaces as functions of $D$ and $S$.

\begin{figure*}[ht]
    \centering
    \IfFileExists{Fig9.pdf}{\includegraphics[width=\textwidth]{Fig9.pdf}}{\includegraphics[width=\textwidth]{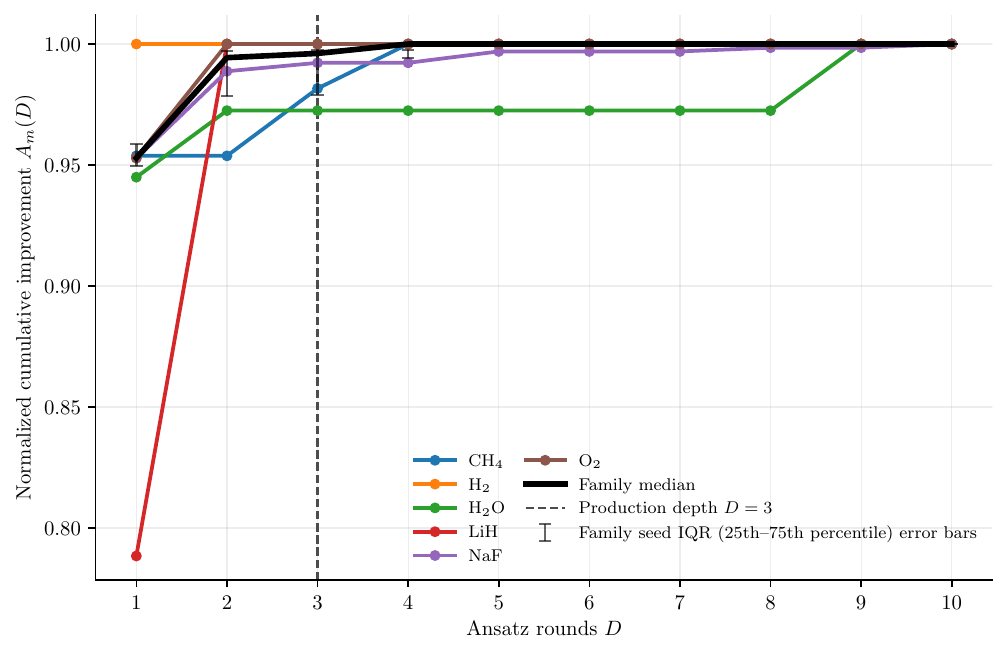}}
    \caption{
        Normalized cumulative depth response for the molecular STO-3G calibration set. Each molecular curve gives the fraction of its best observed improvement that has been acquired by ansatz depth $D$. The bold black curve shows the median across molecules, and the interval indicates the interquartile range.
    }
    \label{fig:molecular_depth_cumulative_response}
\end{figure*}

Unlike the Fermi--Hubbard calibration, the molecular data do not exhibit a systematic increase in the required depth over the investigated instances. Instead, the useful improvement is acquired almost entirely within the first few ansatz rounds. We therefore summarize the molecular depth dependence using the normalized cumulative response $A(D)$ defined in Eq.~\eqref{eq:depth_calibration_cumulative_response}, evaluated separately for each calibration molecule (Fig.~\ref{fig:molecular_depth_cumulative_response}).

Across the calibration set, every molecular instance has acquired at least $95.4\%$ of its best observed improvement by $D=2$ and at least $97.3\%$ by $D=3$. Thus, no more than $2.7\%$ of the best improvement observed over the explored depth range remains beyond three rounds for any calibration instance. We find no empirical motivation for fitting a size-dependent molecular depth law and instead adopt the fixed depth
\begin{equation}
    D_{\mathrm{mol}}=3
    \label{eq:molecular_fixed_depth}
\end{equation}
for the molecular STO-3G benchmarks in the remainder of this work. This is a family-wide empirical depth-selection rule and does not require every individual molecule to satisfy the $99\%$ saturation criterion at $D=3$.

Having fixed the molecular ansatz depth, we select the sampling budget conditionally at $D_{\mathrm{mol}}=3$. For each calibration molecule, we compare the improvement obtained at a given sampling budget with the best median improvement observed over the investigated sampling budgets at the same depth. At $S=4096$, every molecular calibration instance remains within approximately $3\%$ of its best observed median improvement at $D=3$, whereas the smaller investigated sampling budgets do not satisfy this condition uniformly across the calibration set. We therefore use
\begin{equation}
    S_{\mathrm{mol}}=4096
    \label{eq:molecular_fixed_samples}
\end{equation}
samples per optimizer step for the molecular STO-3G benchmarks.

\section{Hyperparameter Calibration and Run Configuration}
\label{app:arm_hyperparameters}

After fixing the ansatz depth $D$ and the number of samples per optimizer step $S$ according to Appendix~\ref{app:depth_calibration}, we calibrate the remaining optimizer hyperparameters. 

\subsection{Hyperparameter Calibration}
\label{app:arm_hyperparameter_calibration}

The principal hyperparameters considered are the Adam learning rate $\eta$, the common initial Bernoulli logit $\theta_0$, and the optimization horizon $N_{\mathrm{step}}$. All remaining optimizer and execution settings are held fixed as summarized in Table~\ref{tab:arm_hyperparameter_configuration}. Separate calibrations are performed for the Fermi--Hubbard and molecular benchmark families. The Fermi--Hubbard calibration set comprises square lattices of size $L\times L$, with $L \in \{2,3,4,5,6\}$, while the molecular calibration set comprises $\mathrm{H}_2$, LiH, $\mathrm{H}_2\mathrm{O}$, and $\mathrm{O}_2$. For each family, the reference mapping, mode ordering, ansatz construction, optimized objective, and family-specific resource configuration are the same as in the subsequent benchmark experiments.

The learning-rate candidates are chosen from the logarithmically spaced grid
\begin{equation}
    \operatorname{LogGrid}_{n}(a,b)
    =
    \left\{
        a
        \left(\frac{b}{a}\right)^{j/(n-1)}
        \;\middle|\;
        j=0,\ldots,n-1
    \right\},
    \label{eq:arm_loggrid}
\end{equation}
with $\eta\in\operatorname{LogGrid}_{6}(10^{-3},5\times10^{-1})$.
The initial-logit and optimization-horizon candidates are given in Table~\ref{tab:arm_hyperparameter_configuration}.

The candidate horizons $N_{\mathrm{step}} \in \{150,300,450\}$ are evaluated from a single optimizer run for each learning-rate, initial-logit, calibration-instance, and seed configuration. Each run uses at most $450$ optimizer steps, and the best exact objective value encountered up to steps $150$, $300$, and $450$ is recorded. Thus, the alternative stopping horizons are compared without introducing additional variation from independently restarted runs.

For each candidate configuration, independent optimizer seeds are first aggregated within each calibration instance. Performance is measured relative to the corresponding reference mapping, after which the instance-level results are combined with equal weight across the calibration set. The configuration maximizing this aggregate calibration performance is selected separately for the Fermi--Hubbard and molecular benchmark families.

The resulting values are reported in Table~\ref{tab:arm_hyperparameter_configuration}. No per-instance retuning is performed in the subsequent benchmark experiments.

\subsection{Final Run Configuration}
\label{app:arm_run_configuration}

After calibration, we fix all optimization hyperparameters. Each stochastic benchmark configuration is evaluated using the independent optimizer seeds listed in Table~\ref{tab:arm_hyperparameter_configuration}, with ARM sampling seeds kept separate from other sources of randomness such as mode-ordering, placement, or compiler seeds.

Within each run, the returned mapping is the lowest-cost exact mapping encountered during optimization according to Eq.~\eqref{eq:best_observed_output_rule}. This per-run selection rule is distinct from the aggregation across independent optimizer seeds used when reporting stochastic benchmark results.

Each adaptive-mapping run is subject to the wall-clock limit in Table~\ref{tab:arm_hyperparameter_configuration}. If the limit is reached before the prescribed optimization horizon, the current best exact mapping is retained and the completed iteration count and stopping reason are recorded. 

\begin{table*}[htbp]
    \caption{
        Hyperparameter calibration and production settings. The ansatz depth $D$ and sampling budget $S$ are inherited from the preceding resource calibration and are not searched during optimizer calibration. The learning rate $\eta$, initial logit $\theta_0$, and the number of optimization steps $N_{\mathrm{step}}$ are calibrated independently for the Fermi--Hubbard and molecular benchmark families. All remaining optimizer and execution settings are fixed throughout calibration and the final benchmarks.
    }
    \label{tab:arm_hyperparameter_configuration}

    \begingroup
    \setlength{\tabcolsep}{5pt}

    \centering
    \tablebodyfont
    \begin{adjustbox}{max width=\linewidth}
    \begin{tabular}{lccc}
    \toprule
            Parameter
        & Search space / fixed setting
        & \multicolumn{2}{c}{Selected values} \\
        \cmidrule(lr){3-4}
        &
        & Fermi--Hubbard
        & Molecular \\

        \midrule

        \multicolumn{4}{l}{\textit{Resource configuration}} \\

        Ansatz depth $D$
        & See Appendix~\ref{app:depth_calibration}.
        & $D_{\mathrm{FH}}(L)$
        & $3$ \\

        Samples per step $S$
        & See Appendix~\ref{app:depth_calibration}.
        & $S_{\mathrm{FH}}(L)$
        & $4096$ \\

        \midrule

        \multicolumn{4}{l}{\textit{Calibrated optimizer parameters}} \\

        Learning rate $\eta$
        & $\operatorname{LogGrid}_{7}
          \!\left(10^{-3},\,5\times10^{-1}\right)$
        & $0.5$
        & $0.144$ \\

        Initial logit $\theta_0$
        & $\{-3,\,-1.5,\,0,\,1.5\}$
        & $-1.5$
        & $0$ \\

        Optimization steps $N_{\mathrm{step}}$
        & $\{150,\,300,\,450\}$
        & $450$
        & $150$ \\

        \midrule

        \multicolumn{4}{l}{\textit{Fixed optimizer and execution settings}} \\

        Adam first moment $\beta_1$
        & $0.9$
        & ---
        & --- \\

        Adam second moment $\beta_2$
        & $0.999$
        & ---
        & --- \\

        Adam numerical stability $\epsilon$
        & $10^{-8}$
        & ---
        & --- \\

        Gradient clipping
        & $6$
        & ---
        & --- \\

        Logit clipping
        & $[-5,\,5]$
        & ---
        & --- \\

        Learning-rate scheduler
        & None
        & ---
        & --- \\

        Optimizer seeds
        & $\{0,1,2,3,4\}$
        & ---
        & --- \\

        Wall-clock limit
        & $3600\,\mathrm{s}$
        & ---
        & --- \\

    \bottomrule
    \end{tabular}
    \end{adjustbox}

    \endgroup
\end{table*}

\section{Hardware topology and placements}
\label{app:hardware_configuration_details}

This appendix specifies the hardware graphs, logical-to-physical placements, and hardware-induced ansatz graphs used in the hardware-aware benchmarks.
All placement conventions are deterministic. Unless explicitly stated in a placement-sensitivity experiment, the same placement is used for every mapping evaluated on a given Hamiltonian and hardware graph.

\subsection{Hardware-Graph Construction}

We write
\begin{equation}
    G_{\mathrm{hw}}
    =
    \bigl(V_{\mathrm{hw}}, E_{\mathrm{hw}}\bigr)
\end{equation}
for the hardware connectivity graph, as in
Sec.~\ref{subsec:hardware_configuration}. The hardware connectivity graph used for each benchmark instance is chosen deterministically from the number $N$ of fermionic modes.

\subsubsection{Rectangular grid}
Let $P_n$ denote the path graph on $n$ vertices and let $\square$ denote the Cartesian graph product. The graph
\begin{equation}
    P_R \square P_C
\end{equation}
is then the $R \times C$ rectangular nearest-neighbor grid graph, where $R$ and $C$ denote the numbers of rows and columns, respectively.

For an $L_x \times L_y$ spinful Fermi--Hubbard lattice, we use
\begin{equation}
    G_{\mathrm{hw,FH}}
    =
    P_{L_y} \square P_{2L_x}.
    \label{eq:hubbard_hardware_grid}
\end{equation}
The hardware therefore has $L_y$ rows and $2L_x$ columns and contains
\begin{equation}
    |V_{\mathrm{hw}}|
    =
    2L_xL_y
    =
    N
\end{equation}
physical qubits.

For a molecular Hamiltonian with $N$ spin orbitals, there is no preferred two-dimensional hardware geometry. We therefore choose the smallest approximately square rectangular grid that can accommodate all $N$ qubits.
Specifically, we define the number of columns and rows as
\begin{equation}
    C(N)
    =
    \left\lceil\sqrt{N}\right\rceil,
    \qquad
    R(N)
    =
    \left\lceil\frac{N}{C(N)}\right\rceil,
    \label{eq:molecular_grid_dimensions}
\end{equation}
respectively, and use
\begin{equation}
    G_{\mathrm{hw}}
    =
    P_{R(N)} \square P_{C(N)}.
\end{equation}
By construction,
\begin{equation}
    R(N) C(N) \geq N, \qquad C(N)-R(N) \leq 1.
\end{equation}
This construction provides sufficient capacity while keeping the two grid dimensions as balanced as possible.

\subsubsection{Heavy hex}
Let $G_{\mathrm{hh}}(d)$ denote the heavy-hex graph of distance $d$. For a benchmark with a heavy-hex connectivity graph, we choose the smallest supported
distance whose graph contains at least $N$ vertices,
\begin{equation}
    d_N
    =
    \min
    \left\{
        d:
        d\ \text{is a supported heavy-hex distance and}
        \
        |V(G_{\mathrm{hh}}(d))|\geq N
    \right\}.
    \label{eq:heavy_hex_size_rule}
\end{equation}
The hardware graph is then
\begin{equation}
    G_{\mathrm{hw}}
    =
    G_{\mathrm{hh}}(d_N).
\end{equation}
The heavy-hex graph is never truncated to obtain exactly $N$ vertices.

\subsection{Logical-to-Physical Placement}
\label{app:hardware_placement}

For each hardware graph, we fix the logical-to-physical placement before comparing fermion--to--qubit mappings. As already mentioned in the main text, the placement is therefore not optimized jointly with the mapping. Recall that we use
\begin{equation}
    \pi: [N] \rightarrow V_{\mathrm{hw}}
\end{equation}
for the placement of the $N$ logical qubits onto the physical hardware vertices.

For the Fermi--Hubbard model, the physical fermionic modes carry an additional lattice structure. We therefore first define a physical embedding $\rho$ of these modes onto the hardware graph. For a fermionic mode ordering $\eta$, the corresponding logical placement is
\begin{equation}
    \pi_\eta(i)
    =
    \rho\!\left(\eta^{-1}(i)\right).
    \label{eq:placement_from_mode_ordering}
\end{equation}
Thus, changing the fermionic mode ordering changes the logical labels but not the physical location assigned to a given fermionic mode.

\subsubsection{Rectangular grid}
For the Fermi--Hubbard model, the $L_y\times 2L_x$ hardware grid is labelled by coordinates
\begin{equation}
    (y,c),
    \qquad
    y \in [L_y],
    \qquad
    c \in [2 L_x],
\end{equation}
with row-major physical-qubit index
\begin{equation}
    q(y,c)
    =
    (y-1)(2L_x)+c.
\end{equation}
We use the site-pair embedding
\begin{align}
    \rho_{\mathrm{pair}}(x,y,\uparrow)
    &=
    q(y,2x-1),
    \\
    \rho_{\mathrm{pair}}(x,y,\downarrow)
    &=
    q(y,2x),
    \label{eq:physical_site_pair_embedding}
\end{align}
so that the two spin orbitals associated with each lattice site occupy adjacent hardware vertices. The logical placement for a mode ordering $\eta$ is then obtained from
Eq.~\eqref{eq:placement_from_mode_ordering}.

For molecular Hamiltonians, there is no corresponding physical two-dimensional mode geometry. We therefore place the fixed spin-orbital register along a snake traversal of the $R\times C$ grid. Let
\begin{equation}
    \tau_{\mathrm{grid}}
    =
    (v_1, v_2, \ldots, v_{RC})
\end{equation}
denote the traversal that visits successive rows in alternating directions, starting from left to right in the first row. The molecular placement is
\begin{equation}
    \pi_{\mathrm{mol}}(i)
    =
    v_i,
    \qquad
    i\in[N].
    \label{eq:molecular_grid_placement}
\end{equation}
If $R C> N$, the remaining hardware vertices are left unused by the learned mapping.

\subsubsection{Heavy hex}
For heavy-hex connectivity, we first construct a deterministic connected active region of the hardware graph. We choose a graph-center vertex
\begin{equation}
    v_{\mathrm{c}}
    \in
    \arg\min_{v\in V_{\mathrm{hw}}}
    \max_{u\in V_{\mathrm{hw}}}
    d_{G_{\mathrm{hw}}}(u,v),
    \label{eq:heavy_hex_center}
\end{equation}
breaking ties by the smallest physical-qubit index. Starting from $v_{\mathrm{c}}$, we perform a breadth-first traversal, visiting neighboring vertices in increasing physical-qubit order. We denote the resulting vertex sequence by
\begin{equation}
    \tau_{\mathrm{BFS}}
    =
    (v_1,v_2,\ldots),
    \qquad
    v_1=v_{\mathrm{c}}.
\end{equation}
The first $N$ vertices form the active physical register.

For molecular Hamiltonians, the fixed spin-orbital register is assigned directly along this traversal,
\begin{equation}
    \pi_{\mathrm{mol}}(i)
    =
    v_i,
    \qquad
    i\in[N].
\end{equation}

For the Fermi--Hubbard model, we assign the physical fermionic modes to the same traversal in row-major site order, with the two spin modes of each site listed consecutively,
\begin{equation}
    (r_1,\uparrow),(r_1,\downarrow),
    (r_2,\uparrow),(r_2,\downarrow),\ldots .
\end{equation}
This defines a physical embedding $\rho_{\mathrm{hh}}$ that is independent of the fermionic mode ordering. The corresponding logical placement is again obtained from Eq.~\eqref{eq:placement_from_mode_ordering}.

\subsection{Active Physical Register}
\label{app:active_physical_register}

For topologies with more than $N$ physical vertices, define
\begin{equation}
    V_{\mathrm{active}}
    =
    \pi([N])
    \subseteq
    V_{\mathrm{hw}}.
\end{equation}
Only vertices in $V_{\mathrm{active}}$ correspond to qubits of the fermion--to--qubit encoding. In particular, unused hardware vertices are not introduced as auxiliary fermionic-encoding qubits and do not participate in the parameterized CNOT transformation.

Hardware-distance quantities are nevertheless evaluated on the complete connectivity graph $G_{\mathrm{hw}}$. Hence shortest paths connecting two active vertices may traverse inactive physical vertices.

\section{Trotter Synthesis and Compilation Details}
\label{app:trotter_compilation_details}

\subsection{Product Formula and Term Ordering}
\label{app:trotter_term_ordering}

For every mapped Hamiltonian, we construct a single first-order Lie--Trotter step according to Eq.~\eqref{eq:lie_trotter_step}, with $\Delta t=0.1$ and one product-formula repetition. To ensure a controlled comparison between fermion--to--qubit mappings, the decomposition and ordering of the product formula are defined at the level of the original fermionic Hamiltonian rather than from the mapped Pauli representation. Identity contributions are omitted from the circuit because their evolution contributes only a global phase.

Specifically, the fermionic Hamiltonian is decomposed into an ordered sequence of Hermitian source blocks,
\begin{equation}
    H_{\mathrm{f}}
    =
    \sum_{\nu=1}^{T_{\mathrm{f}}}
    H_{\mathrm \nu},
\end{equation}
constructed from the physical fermionic mode labels before the mode-ordering map $\eta$ is applied. The same ordered sequence of physical interactions is therefore used for every mode ordering and every fermion--to--qubit mapping.
This is important because the ordering of noncommuting terms changes the finite-step Trotter approximation. Therefore, defining the order from the mapped Pauli labels could assign different product formulas to different fermion--to--qubit mappings.

Each Hermitian fermionic term is mapped independently,
\begin{equation}
    \widetilde H_\nu
    =
    \sum_{\mu=1}^{T_\nu}
    \alpha_{\nu\mu} P_{\nu\mu},
\end{equation}
where $T_\nu$ denotes the number of Pauli terms obtained from the $\nu$-th fermionic term. Identical Pauli strings are combined within each mapped term, after which the remaining Pauli operators are verified to commute pairwise,
\begin{equation}
    [P_{\nu \mu}, P_{\nu \lambda}]
    =
    0
    \qquad
    \text{for all } \mu,\lambda.
\end{equation}
For every validated mapped term,
\begin{equation}
    e^{-i\Delta t \, \widetilde H_\nu}
    =
    \prod_{\mu=1}^{T_\nu}
    e^{-i\Delta t \, \alpha_{\nu\mu} P_{\nu\mu}}
\end{equation}
therefore holds exactly.
Consequently, implementing the evolution generated by each Hermitian fermionic interaction as a product of its commuting Pauli rotations is exact and introduces no additional approximation. The only Lie--Trotter approximation arises from splitting the evolution among the distinct fermionic interactions in the prescribed order.

Within each validated commuting block, the Pauli rotations are ordered lexicographically by increasing qubit index, using the fixed symbol order $I<X<Y<Z$. Because the Pauli operators within each block commute, this ordering does not affect the corresponding block evolution or the Trotter approximation. It simply fixes a deterministic order in which the rotations are presented to the circuit-synthesis and compilation pipeline.

The ordered representation used to construct the Trotter circuit is kept distinct from the canonical mapped Hamiltonian used for representation-level metrics. For metric evaluation, algebraically identical Pauli strings may be combined globally across the Hamiltonian. For circuit construction, the source-block provenance is retained so that the prescribed fermionic decomposition and ordering are preserved. Identity contributions are retained where required for Hamiltonian reconstruction but omitted from circuit synthesis, since their evolution contributes only a global phase.

\subsubsection{Fermi--Hubbard model}
For the Fermi--Hubbard Hamiltonian in Eq.~\eqref{eq:fermi_hubbard_hamiltonian}, the elementary terms follow directly from its physical decomposition into nearest-neighbor hopping and on-site interaction contributions. For each nearest-neighbor bond $\langle r,r'\rangle$ and spin $\sigma\in\Sigma$, we define the hopping term
\begin{equation}
    H_{r r'\sigma}^{\mathrm{hop}}
    =
    -t
    \left(
    a_{r,\sigma}^{\dagger} a_{r',\sigma}
    +
    a_{r',\sigma}^{\dagger} a_{r,\sigma}
    \right),
\end{equation}
and for each lattice site $r\in \mathcal{S}$ the on-site interaction term
\begin{equation}
    H_r^{\mathrm{int}}
    =
    U n_{r,\uparrow} n_{r,\downarrow}.
\end{equation}
These are individually Hermitian and constitute the terms $H_{\nu}$ used in the product formula.

For the rectangular lattices considered here, let $r=(x,y)$ with $x \in \{1, \ldots, L_x\}$ and $y \in \{1, \ldots, L_y\}$.
We partition the horizontal bonds into
\begin{equation}
    \mathcal E_{\mathrm h}^{(p)}
    =
    \left\{
    \bigl((x,y), (x+1,y)\bigr):
    1 \leq x<L_x, \;
    1 \leq y\leq L_y, \;
    (x-1) \bmod 2=p
    \right\},
\end{equation}
and the vertical bonds into
\begin{equation}
    \mathcal E_{\mathrm v}^{(p)}
    =
    \left\{
    \bigl((x,y), (x,y+1)\bigr):
    1 \leq x \leq L_x,\;
    1 \leq y<L_y,\;
    (y-1) \bmod 2=p
    \right\},
\end{equation}
for $p \in \{0,1\}$. Each class is a matching of the lattice, so its hopping terms have disjoint fermionic-mode support. This horizontal/vertical even--odd partitioning provides a natural local ordering of the kinetic part of the Hamiltonian and is closely related to standard lattice product-formula decompositions \citep{Schubert_Mendl_2023}.

The hopping terms are ordered by the sequence
\begin{equation}
    \mathcal E_{\mathrm{h}}^{(0)}
    \; \rightarrow \;
    \mathcal E_{\mathrm{h}}^{(1)}
    \; \rightarrow \;
    \mathcal E_{\mathrm{v}}^{(0)}
    \; \rightarrow \;
    \mathcal E_{\mathrm{v}}^{(1)}.
\end{equation}
Within each class, nearest-neighbor pairs are ordered lexicographically by $(y,x)$ using the left or lower endpoint, with spin-up terms preceding spin-down terms for each pair. After all hopping terms, the on-site interaction terms are ordered lexicographically by $(y,x)$.

\subsubsection{Molecular Hamiltonians}
For the molecular Hamiltonian in Eq.~\eqref{eq:molecular_hamiltonian}, we retain the standard separation into one-body and two-body contributions and collect terms related by Hermitian conjugation into elementary Hermitian terms. This gives a decomposition close to the original second-quantized interactions without introducing an additional Hamiltonian factorization.

For the one-body contribution, diagonal terms are
\begin{equation}
    H_{pp}^{(1)}
    =
    h_{pp}a_p^\dagger a_p,
\end{equation}
while for $p<q$ the conjugate pair is collected as
\begin{equation}
    H_{pq}^{(1)}
    =
    h_{pq}a_p^\dagger a_q
    +
    h_{qp}a_q^\dagger a_p.
\end{equation}
Hermiticity of the one-body coefficient matrix implies $h_{qp} = h_{pq}^{*}$.

The two-body contribution is treated analogously. Each non-self-adjoint fermionic monomial is collected with its Hermitian-conjugate contribution already present in Eq.~\eqref{eq:molecular_hamiltonian}, while a self-adjoint monomial forms a Hermitian term by itself. For each conjugate pair, the lexicographically smaller canonical index tuple is used as its representative and determines its position within the two-body ordering.

The ordered molecular decomposition consists first of all one-body terms and then of all two-body terms, with lexicographic ordering of the corresponding representative index tuples within each class. This provides a deterministic, mapping-independent benchmark convention rather than an optimization of the finite-step Trotter error. More sophisticated term orderings and Hamiltonian fragmentations can change the Trotter error and constitute complementary simulation optimizations \citep{Tranter2019, MartinezMartinez2023}.

\subsection{Hardware-Aware Pauli-Rotation Synthesis}
\label{app:tree_pauli_synthesis}

Before circuit synthesis, each mapped Pauli operator is expressed in physical hardware coordinates using the fixed placement $\pi$ defined in Sec.~\ref{subsec:hardware_configuration}. For
\begin{equation}
    P_\mu
    =
    \bigotimes_{q=1}^{N} P_{\mu,q},
\end{equation}
let
\begin{equation}
    S_\mu
    =
    \left\{
        \pi(q):
        P_{\mu, q}\neq I
    \right\}
    \subseteq V_{\mathrm{hw}}
\end{equation}
denote its physical support.

For $|S_\mu|>1$, we construct a deterministic tree
\begin{equation}
    T_\mu
    =
    \bigl(V_\mu,E_\mu\bigr)
\end{equation}
on the hardware graph such that $S_\mu\subseteq V_\mu$ and $E_\mu\subseteq E_{\mathrm{hw}}$. Vertices in $V_\mu\setminus S_\mu$ are Steiner vertices used to connect nonlocal Pauli supports.

The tree is obtained using an exact Steiner-tree search whenever the configured search limit permits it. Otherwise, we use a deterministic shortest-path Steiner approximation. The root is chosen from the physical support according to a fixed rule, and all shortest-path, tree, and traversal ties are broken according to the physical-qubit index.

To synthesize
\begin{equation}
    \exp\!\left(-i\theta_\mu P_\mu\right),
    \qquad
    \theta_\mu=\Delta t\, \alpha_\mu ,
\end{equation}
we first rotate each nonidentity Pauli axis to the $Z$ basis. We then reversibly extend the parity onto any required Steiner vertices and accumulate the full parity onto the chosen root along $T_\mu$. An $R_Z(2\theta_\mu)$ rotation is applied to the root, followed by the inverse parity computation and inverse basis changes. Supports of size one require only the corresponding single-qubit basis change and $R_Z$ rotation.

If $k_\mu = |S_\mu|$ and
$m_\mu = |E_\mu|$, the tree construction uses
\begin{equation}
    2\bigl(2m_\mu-k_\mu+1\bigr)
    \label{eq:tree_pauli_cnot_cost}
\end{equation}
CNOT gates for the reversible parity computation and uncomputation. This expression refers to the actual hardware tree used for synthesis, including its Steiner vertices, rather than to an MST defined only on pairwise terminal distances.

No generic routing step is applied after this construction. Every emitted CNOT gate already acts on an edge of $G_{\mathrm{hw}}$. Intermediate Steiner vertices are restored by the inverse computation and are not treated as additional fermion--to--qubit encoding qubits.

\subsection{Transpilation and Circuit Metrics}
\label{app:trotter_transpilation}

The Pauli-rotation synthesis described above already produces a circuit in physical hardware coordinates. The previously chosen placement $\pi$ has therefore been applied before transpilation, and the physical circuit is passed to the compiler with the identity layout. Qiskit is not allowed to choose a new logical-to-physical placement.

The primary compilation uses the abstract gate basis
\begin{equation}
    \left\{
        R_Z,\,
        SX,\,
        X,\,
        \mathrm{CX}
    \right\}.
\end{equation}
The coupling map is the hardware graph defined in Sec.~\ref{subsec:hardware_configuration}, with two-qubit edges treated as bidirectional. Since Qiskit's \texttt{CouplingMap} is directed, each hardware edge is supplied in both directions. The coupling map therefore constrains two-qubit adjacency without imposing a preferred CX orientation.
No backend calibration data, noise-adaptive placement, or instruction scheduling is supplied.

Routing is explicitly disabled because the tree-synthesis stage already guarantees that every CX gate acts on an edge of the hardware graph. Consequently, a circuit requiring a non-native two-qubit interaction is treated as invalid rather than repaired through SWAP insertion. As an additional consistency check, every transpiled CX is verified to act on an edge of $G_{\mathrm{hw}}$.

No barriers are inserted between consecutive Pauli rotations. After basis translation, we apply Qiskit's preset transpilation at optimization level~1. This permits light local simplification while keeping the prescribed placement, routing policy, and product-formula structure fixed.

We retain circuit metrics at two stages:
\begin{enumerate}
    \item the hardware-native tree circuit before compiler optimization; and
    \item the circuit after the fixed level-1 transpilation.
\end{enumerate}
The primary reported circuit metrics are the CX count and two-qubit depth. Since CX is the only two-qubit operation in the target basis, the two-qubit gate count is identical to the CX count. Two-qubit depth is defined as the depth of the circuit restricted to two-qubit operations. Total circuit depth and single-qubit gate counts are reported as additional metrics.

The benchmark uses a single fixed transpiler seed for reproducibility. Since the placement and routing stages are fixed, compiler-seed variation is not included as an additional statistical degree of freedom. Statistical variation reported for the primary results therefore arises from independent optimization runs rather than from repeated compilation of the same circuit.

\section{Complete Benchmark Results}
\label{app:complete_results}

This appendix reports the complete benchmark results underlying the condensed comparisons presented in the main text. Tables~\ref{tab:hubbard_scaling_mean_pauli_weight}--\ref{tab:hubbard_scaling_max_pauli_weight} give the structural results for the Fermi--Hubbard lattices. Tables~\ref{tab:molecular_scaling_mean_pauli_weight}--\ref{tab:molecular_scaling_max_pauli_weight} and~\ref{tab:molecular_scaling_631g_mean_pauli_weight}--\ref{tab:molecular_scaling_631g_max_pauli_weight} give the corresponding molecular results for STO-3G and 6-31G, respectively. Tables~\ref{tab:trotter_hubbard_grid_full}--\ref{tab:trotter_molecular_heavy_hex_full} report the hardware-aware Trotter results, including surrogate costs, two-qubit gate counts, and two-qubit depths before and after compilation.

For the structural benchmarks, all evaluated mode enumerations are retained rather than selecting only the best deterministic enumeration of each mapping family as in the condensed main-text tables. Random enumerations are reported as the mean and sample standard deviation over the prescribed random seeds, while the rows labeled SIC report the best result across successful optimizer runs for each objective. Boldface and underlining denote the best and second-best results for a given benchmark instance.

\begin{table*}[htbp]
\caption{Comparison of mappings for the Fermi--Hubbard model using mean Pauli weight.}
\label{tab:hubbard_scaling_mean_pauli_weight}

\begingroup
\setlength{\tabcolsep}{4pt}
\renewcommand{\arraystretch}{0.96}

\centering
\tablebodyfont
\begin{adjustbox}{max width=\linewidth}
\begin{tabular}{llrrrrr}
\toprule

Mapping & Enumeration & \multicolumn{5}{c}{Lattice size} \\[-0.3ex]
\cmidrule(lr){3-7}
 & & $5\times5$ & $10\times10$ & $15\times15$ & $20\times20$ & $25\times25$ \\[0.4ex]

\midrule

\multicolumn{2}{l}{\textit{Modes} $N$} & 50 & 200 & 450 & 800 & 1250 \\
\multicolumn{2}{l}{\textit{Terms} $T$} & 235 & 1020 & 2355 & 4240 & 6675 \\[0.4ex]

\midrule

JW & Row-major, int. & 5.191 & 8.863 & 12.510 & 16.151 & 19.790 \\
 & Row-major, blk. & $\underline{3.149}$ & 4.980 & 6.803 & 8.623 & 10.442 \\
 & Snake, int. & 5.191 & 8.863 & 12.510 & 16.151 & 19.790 \\
 & Snake, blk. & $\underline{3.149}$ & 4.980 & 6.803 & 8.623 & 10.442 \\
 & Random, int. & 12.075 & 47.961 & 106.307 & 195.875 & 300.939 \\[-0.6ex]
 & & \stdval{0.982} & \stdval{2.170} & \stdval{0.901} & \stdval{4.274} & \stdval{6.057} \\[0.8pt]
 & Random, blk. & 6.591 & 24.529 & 53.701 & 98.485 & 151.017 \\[-0.6ex]
 & & \stdval{0.491} & \stdval{1.085} & \stdval{0.451} & \stdval{2.137} & \stdval{3.028} \\[0.8pt]
\midrule

BK & Row-major, int. & 4.668 & 5.601 & 6.215 & 6.487 & 6.787 \\
 & Row-major, blk. & 3.915 & 4.716 & 5.241 & 5.504 & 5.777 \\
 & Snake, int. & 4.464 & 5.381 & 5.883 & 6.254 & 6.508 \\
 & Snake, blk. & 3.753 & 4.514 & 4.932 & 5.279 & 5.511 \\
 & Random, int. & 5.984 & 8.840 & 10.487 & 11.763 & 12.399 \\[-0.6ex]
 & & \stdval{0.279} & \stdval{0.128} & \stdval{0.096} & \stdval{0.090} & \stdval{0.062} \\[0.8pt]
 & Random, blk. & 5.334 & 8.028 & 9.503 & 10.898 & 11.737 \\[-0.6ex]
 & & \stdval{0.172} & \stdval{0.101} & \stdval{0.092} & \stdval{0.069} & \stdval{0.074} \\[0.8pt]
\midrule

TT & Row-major, int. & 4.426 & 4.992 & 5.386 & 5.704 & 5.815 \\
 & Row-major, blk. & 3.826 & 4.300 & 4.707 & 4.844 & 4.990 \\
 & Snake, int. & 4.298 & 4.829 & 5.217 & 5.448 & 5.602 \\
 & Snake, blk. & 3.630 & $\underline{4.143}$ & $\underline{4.463}$ & $\underline{4.672}$ & $\underline{4.832}$ \\
 & Random, int. & 5.212 & 6.969 & 8.097 & 8.887 & 9.481 \\[-0.6ex]
 & & \stdval{0.106} & \stdval{0.048} & \stdval{0.072} & \stdval{0.048} & \stdval{0.051} \\[0.8pt]
 & Random, blk. & 4.889 & 6.520 & 7.765 & 8.525 & 9.164 \\[-0.6ex]
 & & \stdval{0.093} & \stdval{0.049} & \stdval{0.084} & \stdval{0.039} & \stdval{0.038} \\[0.8pt]
\midrule

Parity & Row-major, int. & 5.387 & 9.055 & 12.699 & 16.339 & 19.977 \\
 & Row-major, blk. & 3.557 & 5.369 & 7.183 & 8.999 & 10.816 \\
 & Snake, int. & 5.387 & 9.055 & 12.699 & 16.339 & 19.977 \\
 & Snake, blk. & 3.557 & 5.369 & 7.183 & 8.999 & 10.816 \\
 & Random, int. & 12.266 & 48.152 & 106.496 & 196.062 & 301.126 \\[-0.6ex]
 & & \stdval{0.982} & \stdval{2.171} & \stdval{0.901} & \stdval{4.274} & \stdval{6.057} \\[0.8pt]
 & Random, blk. & 6.994 & 24.916 & 54.081 & 98.861 & 151.390 \\[-0.6ex]
 & & \stdval{0.491} & \stdval{1.086} & \stdval{0.451} & \stdval{2.137} & \stdval{3.028} \\[0.8pt]
\midrule

HATT & Row-major, int. & 3.936 & \textemdash & \textemdash & \textemdash & \textemdash \\
 & Row-major, blk. & 4.094 & \textemdash & \textemdash & \textemdash & \textemdash \\
 & Snake, int. & 3.936 & \textemdash & \textemdash & \textemdash & \textemdash \\
 & Snake, blk. & 4.149 & \textemdash & \textemdash & \textemdash & \textemdash \\
 & Random, int. & 3.998 & \textemdash & \textemdash & \textemdash & \textemdash \\[-0.6ex]
 & & \stdval{0.119} & \textemdash & \textemdash & \textemdash & \textemdash \\[0.8pt]
 & Random, blk. & 4.252 & \textemdash & \textemdash & \textemdash & \textemdash \\[-0.6ex]
 & & \stdval{0.255} & \textemdash & \textemdash & \textemdash & \textemdash \\[0.8pt]
\midrule

SIC & Snake, blk. & $\mathbf{2.983}$ & $\mathbf{3.748}$ & $\mathbf{4.201}$ & $\mathbf{4.597}$ & $\mathbf{4.753}$ \\

\midrule

\multicolumn{2}{l}{\textit{SIC reduction} (\%)} & 5.3 & 9.5 & 5.9 & 1.6 & 1.6 \\

\bottomrule
\end{tabular}
\end{adjustbox}

\endgroup
\end{table*}
\begin{table*}[htbp]
\caption{Comparison of mappings for the Fermi--Hubbard model using coefficient-weighted mean Pauli weight.}
\label{tab:hubbard_scaling_coefficient_weighted_mean_pauli_weight}

\begingroup
\setlength{\tabcolsep}{4pt}
\renewcommand{\arraystretch}{0.96}

\centering
\tablebodyfont
\begin{adjustbox}{max width=\linewidth}
\begin{tabular}{llrrrrr}
\toprule

Mapping & Enumeration & \multicolumn{5}{c}{Lattice size} \\[-0.3ex]
\cmidrule(lr){3-7}
 & & $5\times5$ & $10\times10$ & $15\times15$ & $20\times20$ & $25\times25$ \\[0.4ex]

\midrule

\multicolumn{2}{l}{\textit{Modes} $N$} & 50 & 200 & 450 & 800 & 1250 \\
\multicolumn{2}{l}{\textit{Terms} $T$} & 235 & 1020 & 2355 & 4240 & 6675 \\[0.4ex]

\midrule

JW & Row-major, int. & 4.258 & 7.152 & 10.020 & 12.882 & 15.743 \\
 & Row-major, blk. & $\underline{2.710}$ & 4.152 & 5.584 & 7.015 & 8.444 \\
 & Snake, int. & 4.258 & 7.152 & 10.020 & 12.882 & 15.743 \\
 & Snake, blk. & $\underline{2.710}$ & 4.152 & 5.584 & 7.015 & 8.444 \\
 & Random, int. & 9.476 & 37.364 & 82.922 & 152.961 & 235.236 \\[-0.6ex]
 & & \stdval{0.745} & \stdval{1.677} & \stdval{0.700} & \stdval{3.331} & \stdval{4.729} \\[0.8pt]
 & Random, blk. & 5.319 & 19.258 & 42.035 & 77.054 & 118.191 \\[-0.6ex]
 & & \stdval{0.372} & \stdval{0.839} & \stdval{0.350} & \stdval{1.665} & \stdval{2.364} \\[0.8pt]
\midrule

BK & Row-major, int. & 4.003 & 4.778 & 5.274 & 5.496 & 5.736 \\
 & Row-major, blk. & 3.594 & 4.245 & 4.665 & 4.877 & 5.094 \\
 & Snake, int. & 3.848 & 4.608 & 5.016 & 5.314 & 5.518 \\
 & Snake, blk. & 3.471 & 4.089 & 4.425 & 4.702 & 4.886 \\
 & Random, int. & 5.001 & 7.281 & 8.593 & 9.608 & 10.118 \\[-0.6ex]
 & & \stdval{0.211} & \stdval{0.099} & \stdval{0.075} & \stdval{0.070} & \stdval{0.049} \\[0.8pt]
 & Random, blk. & 4.670 & 6.805 & 7.977 & 9.081 & 9.747 \\[-0.6ex]
 & & \stdval{0.130} & \stdval{0.078} & \stdval{0.071} & \stdval{0.054} & \stdval{0.058} \\[0.8pt]
\midrule

TT & Row-major, int. & 3.877 & 4.355 & 4.679 & 4.935 & 5.027 \\
 & Row-major, blk. & 3.526 & 3.920 & 4.251 & 4.363 & 4.480 \\
 & Snake, int. & 3.781 & 4.229 & 4.548 & 4.736 & 4.860 \\
 & Snake, blk. & 3.377 & $\underline{3.798}$ & $\underline{4.061}$ & $\underline{4.229}$ & $\underline{4.357}$ \\
 & Random, int. & 4.474 & 5.882 & 6.786 & 7.416 & 7.889 \\[-0.6ex]
 & & \stdval{0.080} & \stdval{0.037} & \stdval{0.056} & \stdval{0.037} & \stdval{0.039} \\[0.8pt]
 & Random, blk. & 4.332 & 5.635 & 6.627 & 7.231 & 7.738 \\[-0.6ex]
 & & \stdval{0.071} & \stdval{0.038} & \stdval{0.065} & \stdval{0.030} & \stdval{0.030} \\[0.8pt]
\midrule

Parity & Row-major, int. & 4.561 & 7.450 & 10.315 & 13.175 & 16.034 \\
 & Row-major, blk. & 3.335 & 4.753 & 6.176 & 7.602 & 9.029 \\
 & Snake, int. & 4.561 & 7.450 & 10.315 & 13.175 & 16.034 \\
 & Snake, blk. & 3.335 & 4.753 & 6.176 & 7.602 & 9.029 \\
 & Random, int. & 9.775 & 37.661 & 83.216 & 153.254 & 235.528 \\[-0.6ex]
 & & \stdval{0.744} & \stdval{1.678} & \stdval{0.700} & \stdval{3.331} & \stdval{4.729} \\[0.8pt]
 & Random, blk. & 5.941 & 19.858 & 42.627 & 77.641 & 118.775 \\[-0.6ex]
 & & \stdval{0.372} & \stdval{0.839} & \stdval{0.350} & \stdval{1.665} & \stdval{2.364} \\[0.8pt]
\midrule

HATT & Row-major, int. & 3.442 & \textemdash & \textemdash & \textemdash & \textemdash \\
 & Row-major, blk. & 3.568 & \textemdash & \textemdash & \textemdash & \textemdash \\
 & Snake, int. & 3.442 & \textemdash & \textemdash & \textemdash & \textemdash \\
 & Snake, blk. & 3.603 & \textemdash & \textemdash & \textemdash & \textemdash \\
 & Random, int. & 3.494 & \textemdash & \textemdash & \textemdash & \textemdash \\[-0.6ex]
 & & \stdval{0.091} & \textemdash & \textemdash & \textemdash & \textemdash \\[0.8pt]
 & Random, blk. & 3.698 & \textemdash & \textemdash & \textemdash & \textemdash \\[-0.6ex]
 & & \stdval{0.196} & \textemdash & \textemdash & \textemdash & \textemdash \\[0.8pt]
\midrule

SIC & Snake, blk. & $\mathbf{2.697}$ & $\mathbf{3.407}$ & $\mathbf{3.803}$ & $\mathbf{4.118}$ & $\mathbf{4.319}$ \\

\midrule

\multicolumn{2}{l}{\textit{SIC reduction} (\%)} & 0.5 & 10.3 & 6.3 & 2.6 & 0.8 \\

\bottomrule
\end{tabular}
\end{adjustbox}

\endgroup
\end{table*}
\begin{table*}[htbp]
\caption{Comparison of mappings for the Fermi--Hubbard model using maximum Pauli weight.}
\label{tab:hubbard_scaling_max_pauli_weight}

\begingroup
\setlength{\tabcolsep}{4pt}
\renewcommand{\arraystretch}{0.96}

\centering
\tablebodyfont
\begin{adjustbox}{max width=\linewidth}
\begin{tabular}{llrrrrr}
\toprule

Mapping & Enumeration & \multicolumn{5}{c}{Lattice size} \\[-0.3ex]
\cmidrule(lr){3-7}
 & & $5\times5$ & $10\times10$ & $15\times15$ & $20\times20$ & $25\times25$ \\[0.4ex]

\midrule

\multicolumn{2}{l}{\textit{Modes} $N$} & 50 & 200 & 450 & 800 & 1250 \\
\multicolumn{2}{l}{\textit{Terms} $T$} & 235 & 1020 & 2355 & 4240 & 6675 \\[0.4ex]

\midrule

JW & Row-major, int. & 11.000 & 21.000 & 31.000 & 41.000 & 51.000 \\
 & Row-major, blk. & $\mathbf{6.000}$ & 11.000 & $\underline{16.000}$ & 21.000 & 26.000 \\
 & Snake, int. & 19.000 & 39.000 & 59.000 & 79.000 & 99.000 \\
 & Snake, blk. & 10.000 & 20.000 & 30.000 & 40.000 & 50.000 \\
 & Random, int. & 45.000 & 183.400 & 435.800 & 782.200 & 1225.400 \\[-0.6ex]
 & & \stdval{3.162} & \stdval{5.177} & \stdval{7.694} & \stdval{8.556} & \stdval{12.992} \\[0.8pt]
 & Random, blk. & 23.000 & 92.200 & 218.400 & 391.600 & 613.200 \\[-0.6ex]
 & & \stdval{1.581} & \stdval{2.588} & \stdval{3.847} & \stdval{4.278} & \stdval{6.496} \\[0.8pt]
\midrule

BK & Row-major, int. & 11.000 & 15.000 & 17.000 & $\underline{19.000}$ & $\underline{19.000}$ \\
 & Row-major, blk. & 11.000 & 15.000 & 17.000 & $\underline{19.000}$ & $\underline{19.000}$ \\
 & Snake, int. & 11.000 & 15.000 & 17.000 & $\underline{19.000}$ & $\underline{19.000}$ \\
 & Snake, blk. & 11.000 & 15.000 & 17.000 & $\underline{19.000}$ & $\underline{19.000}$ \\
 & Random, int. & 11.000 & 15.000 & 17.000 & $\underline{19.000}$ & $\underline{19.000}$ \\[-0.6ex]
 & & \stdval{0.000} & \stdval{0.000} & \stdval{0.000} & \stdval{0.000} & \stdval{0.000} \\[0.8pt]
 & Random, blk. & 11.000 & 15.000 & 17.000 & $\underline{19.000}$ & $\underline{19.000}$ \\[-0.6ex]
 & & \stdval{0.000} & \stdval{0.000} & \stdval{0.000} & \stdval{0.000} & \stdval{0.000} \\[0.8pt]
\midrule

TT & Row-major, int. & 8.000 & $\underline{10.000}$ & $\mathbf{12.000}$ & $\mathbf{13.000}$ & $\mathbf{14.000}$ \\
 & Row-major, blk. & 9.000 & $\underline{10.000}$ & 17.000 & $\mathbf{13.000}$ & $\mathbf{14.000}$ \\
 & Snake, int. & 8.000 & $\underline{10.000}$ & $\mathbf{12.000}$ & $\mathbf{13.000}$ & $\mathbf{14.000}$ \\
 & Snake, blk. & 9.000 & $\underline{10.000}$ & 17.000 & $\mathbf{13.000}$ & $\mathbf{14.000}$ \\
 & Random, int. & 8.000 & $\underline{10.000}$ & $\mathbf{12.000}$ & $\mathbf{13.000}$ & $\mathbf{14.000}$ \\[-0.6ex]
 & & \stdval{0.000} & \stdval{0.000} & \stdval{0.000} & \stdval{0.000} & \stdval{0.000} \\[0.8pt]
 & Random, blk. & 9.000 & $\underline{10.000}$ & 17.000 & $\mathbf{13.000}$ & $\mathbf{14.000}$ \\[-0.6ex]
 & & \stdval{0.000} & \stdval{0.000} & \stdval{0.000} & \stdval{0.000} & \stdval{0.000} \\[0.8pt]
\midrule

Parity & Row-major, int. & 12.000 & 22.000 & 32.000 & 42.000 & 52.000 \\
 & Row-major, blk. & $\underline{7.000}$ & 12.000 & 17.000 & 22.000 & 27.000 \\
 & Snake, int. & 20.000 & 40.000 & 60.000 & 80.000 & 100.000 \\
 & Snake, blk. & 11.000 & 21.000 & 31.000 & 41.000 & 51.000 \\
 & Random, int. & 46.000 & 184.400 & 436.800 & 783.200 & 1226.400 \\[-0.6ex]
 & & \stdval{3.162} & \stdval{5.177} & \stdval{7.694} & \stdval{8.556} & \stdval{12.992} \\[0.8pt]
 & Random, blk. & 24.000 & 93.200 & 219.400 & 392.600 & 614.200 \\[-0.6ex]
 & & \stdval{1.581} & \stdval{2.588} & \stdval{3.847} & \stdval{4.278} & \stdval{6.496} \\[0.8pt]
\midrule

HATT & Row-major, int. & 8.000 & \textemdash & \textemdash & \textemdash & \textemdash \\
 & Row-major, blk. & 9.000 & \textemdash & \textemdash & \textemdash & \textemdash \\
 & Snake, int. & 8.000 & \textemdash & \textemdash & \textemdash & \textemdash \\
 & Snake, blk. & 9.000 & \textemdash & \textemdash & \textemdash & \textemdash \\
 & Random, int. & 9.200 & \textemdash & \textemdash & \textemdash & \textemdash \\[-0.6ex]
 & & \stdval{0.447} & \textemdash & \textemdash & \textemdash & \textemdash \\[0.8pt]
 & Random, blk. & 9.000 & \textemdash & \textemdash & \textemdash & \textemdash \\[-0.6ex]
 & & \stdval{0.707} & \textemdash & \textemdash & \textemdash & \textemdash \\[0.8pt]
\midrule

SIC & Snake, blk. & $\mathbf{6.000}$ & $\mathbf{9.000}$ & $\mathbf{12.000}$ & $\mathbf{13.000}$ & $\mathbf{14.000}$ \\

\midrule

\multicolumn{2}{l}{\textit{SIC reduction} (\%)} & 0.0 & 10.0 & 0.0 & 0.0 & 0.0 \\

\bottomrule
\end{tabular}
\end{adjustbox}

\endgroup
\end{table*}

\begin{table*}[htbp]
\caption{Comparison of mappings for STO-3G molecules using mean Pauli weight.}
\label{tab:molecular_scaling_mean_pauli_weight}

\begingroup
\setlength{\tabcolsep}{4pt}
\renewcommand{\arraystretch}{1.0}

\centering
\tablebodyfont
\begin{adjustbox}{max width=\linewidth}
\begin{tabular}{llrrrrrrr}
\toprule

Mapping & Enumeration & \multicolumn{7}{c}{Molecule (STO-3G)} \\[-0.3ex]
\cmidrule(lr){3-9}
 & & H$_2$ & LiH & H$_2$O & CH$_4$ & O$_2$ & NaF & CO$_2$ \\[0.4ex]

\midrule

\multicolumn{2}{l}{\textit{Modes} $N$} & 4 & 12 & 14 & 18 & 20 & 28 & 30 \\
\multicolumn{2}{l}{\textit{Terms} $T$} & 14 & 630 & 1085 & 6891 & 2950 & 24262 & 16169 \\[0.4ex]

\midrule

JW & Canonical & $\underline{2.286}$ & 5.156 & 5.836 & 7.056 & 7.588 & 10.179 & 10.670 \\
 & QAP & $\underline{2.286}$ & 4.724 & 5.788 & 7.158 & 7.113 & 12.902 & 11.078 \\
 & Random & 2.286 & 6.083 & 6.946 & 8.952 & 9.532 & 12.910 & 13.641 \\[-0.6ex]
 & & \stdval{0.000} & \stdval{0.159} & \stdval{0.118} & \stdval{0.053} & \stdval{0.067} & \stdval{0.145} & \stdval{0.149} \\[0.8pt]
\midrule

BK & Canonical & 2.429 & 5.810 & 6.053 & 7.348 & 7.711 & 9.007 & 8.904 \\
 & QAP & 2.429 & $\underline{4.505}$ & 5.594 & 7.071 & 7.296 & 9.375 & 9.142 \\
 & Random & 2.429 & 5.999 & 6.541 & 7.634 & 8.075 & 9.624 & 9.752 \\[-0.6ex]
 & & \stdval{0.000} & \stdval{0.130} & \stdval{0.107} & \stdval{0.056} & \stdval{0.080} & \stdval{0.050} & \stdval{0.061} \\[0.8pt]
\midrule

Parity & Canonical & 2.429 & 5.438 & 6.060 & 7.186 & 7.698 & 10.264 & 10.749 \\
 & QAP & 2.429 & 4.994 & 5.955 & 8.005 & 7.235 & 12.447 & 11.148 \\
 & Random & 2.371 & 6.335 & 7.104 & 8.979 & 9.586 & 12.953 & 13.687 \\[-0.6ex]
 & & \stdval{0.078} & \stdval{0.163} & \stdval{0.135} & \stdval{0.041} & \stdval{0.056} & \stdval{0.147} & \stdval{0.146} \\[0.8pt]
\midrule

TT & Canonical & 2.571 & 5.613 & 6.136 & 7.215 & 6.928 & 8.550 & 8.582 \\
 & QAP & 2.571 & 5.286 & 5.720 & 6.711 & 7.033 & 8.395 & 8.228 \\
 & Random & 2.571 & 5.711 & 6.076 & 7.228 & 7.390 & 8.553 & 8.727 \\[-0.6ex]
 & & \stdval{0.000} & \stdval{0.148} & \stdval{0.112} & \stdval{0.026} & \stdval{0.051} & \stdval{0.045} & \stdval{0.020} \\[0.8pt]
\midrule

HATT & Canonical & $\underline{2.286}$ & 4.524 & $\mathbf{5.031}$ & 6.716 & 6.682 & $\underline{7.964}$ & 8.333 \\
\midrule

SIC & Canonical & $\mathbf{1.857}$ & 4.825 & 5.282 & $\underline{6.322}$ & $\underline{6.404}$ & $\mathbf{7.683}$ & $\mathbf{7.917}$ \\
 & QAP & $\mathbf{1.857}$ & $\mathbf{4.473}$ & $\underline{5.076}$ & $\mathbf{6.298}$ & $\mathbf{6.263}$ & 8.625 & $\underline{8.131}$ \\

\midrule

\multicolumn{2}{l}{\textit{SIC reduction} (\%)} & 18.8 & 0.7 & -0.9 & 6.1 & 6.3 & 3.5 & 3.8 \\

\bottomrule
\end{tabular}
\end{adjustbox}

\endgroup
\end{table*}
\begin{table*}[htbp]
\caption{Comparison of mappings for STO-3G molecules using coefficient-weighted mean Pauli weight.}
\label{tab:molecular_scaling_coefficient_weighted_mean_pauli_weight}

\begingroup
\setlength{\tabcolsep}{4pt}
\renewcommand{\arraystretch}{1.0}

\centering
\tablebodyfont
\begin{adjustbox}{max width=\linewidth}
\begin{tabular}{llrrrrrrr}
\toprule

Mapping & Enumeration & \multicolumn{7}{c}{Molecule (STO-3G)} \\[-0.3ex]
\cmidrule(lr){3-9}
 & & H$_2$ & LiH & H$_2$O & CH$_4$ & O$_2$ & NaF & CO$_2$ \\[0.4ex]

\midrule

\multicolumn{2}{l}{\textit{Modes} $N$} & 4 & 12 & 14 & 18 & 20 & 28 & 30 \\
\multicolumn{2}{l}{\textit{Terms} $T$} & 14 & 630 & 1085 & 6891 & 2950 & 24262 & 16169 \\[0.4ex]

\midrule

JW & Canonical & $\underline{1.771}$ & $\underline{2.339}$ & 2.204 & 3.815 & 2.401 & 3.225 & 3.839 \\
 & QAP & $\underline{1.771}$ & $\mathbf{2.179}$ & $\mathbf{1.974}$ & $\underline{3.485}$ & $\mathbf{2.165}$ & 2.901 & $\underline{3.299}$ \\
 & Random & 1.771 & 2.566 & 2.547 & 4.732 & 3.184 & 4.114 & 5.611 \\[-0.6ex]
 & & \stdval{0.000} & \stdval{0.063} & \stdval{0.066} & \stdval{0.175} & \stdval{0.105} & \stdval{0.112} & \stdval{0.143} \\[0.8pt]
\midrule

BK & Canonical & 2.324 & 3.205 & 3.277 & 4.569 & 3.301 & 3.780 & 4.529 \\
 & QAP & 2.324 & 2.769 & 2.398 & 4.078 & 2.946 & 3.283 & 3.852 \\
 & Random & 2.240 & 3.481 & 3.093 & 4.630 & 3.660 & 4.043 & 5.020 \\[-0.6ex]
 & & \stdval{0.076} & \stdval{0.182} & \stdval{0.212} & \stdval{0.098} & \stdval{0.180} & \stdval{0.214} & \stdval{0.082} \\[0.8pt]
\midrule

Parity & Canonical & 2.302 & 3.312 & 2.965 & 4.551 & 3.231 & 4.105 & 4.643 \\
 & QAP & 2.293 & 3.172 & 2.885 & 4.486 & 3.084 & 3.741 & 4.124 \\
 & Random & 2.242 & 3.610 & 3.479 & 5.506 & 4.047 & 5.093 & 6.440 \\[-0.6ex]
 & & \stdval{0.054} & \stdval{0.063} & \stdval{0.065} & \stdval{0.213} & \stdval{0.111} & \stdval{0.114} & \stdval{0.162} \\[0.8pt]
\midrule

TT & Canonical & 2.194 & 3.793 & 2.738 & 4.852 & 3.096 & 3.733 & 4.415 \\
 & QAP & 2.185 & 3.227 & 2.419 & 3.958 & 2.988 & 2.971 & 3.873 \\
 & Random & 2.142 & 3.284 & 3.502 & 4.585 & 3.431 & 3.804 & 4.737 \\[-0.6ex]
 & & \stdval{0.029} & \stdval{0.152} & \stdval{0.329} & \stdval{0.201} & \stdval{0.196} & \stdval{0.201} & \stdval{0.191} \\[0.8pt]
\midrule

HATT & Canonical & $\underline{1.771}$ & 2.749 & 2.433 & 4.507 & 3.243 & 3.503 & 4.277 \\
\midrule

SIC & Canonical & $\mathbf{1.685}$ & $\underline{2.339}$ & $\underline{2.175}$ & 3.623 & $\underline{2.380}$ & $\underline{2.845}$ & 3.469 \\
 & QAP & $\mathbf{1.685}$ & $\mathbf{2.179}$ & $\mathbf{1.974}$ & $\mathbf{3.430}$ & $\mathbf{2.165}$ & $\mathbf{2.661}$ & $\mathbf{3.219}$ \\

\midrule

\multicolumn{2}{l}{\textit{SIC reduction} (\%)} & 4.9 & 0.0 & 0.0 & 1.6 & 0.0 & 8.3 & 2.4 \\

\bottomrule
\end{tabular}
\end{adjustbox}

\endgroup
\end{table*}
\begin{table*}[htbp]
\caption{Comparison of mappings for STO-3G molecules using maximum Pauli weight.}
\label{tab:molecular_scaling_max_pauli_weight}

\begingroup
\setlength{\tabcolsep}{4pt}
\renewcommand{\arraystretch}{1.0}

\centering
\tablebodyfont
\begin{adjustbox}{max width=\linewidth}
\begin{tabular}{llrrrrrrr}
\toprule

Mapping & Enumeration & \multicolumn{7}{c}{Molecule (STO-3G)} \\[-0.3ex]
\cmidrule(lr){3-9}
 & & H$_2$ & LiH & H$_2$O & CH$_4$ & O$_2$ & NaF & CO$_2$ \\[0.4ex]

\midrule

\multicolumn{2}{l}{\textit{Modes} $N$} & 4 & 12 & 14 & 18 & 20 & 28 & 30 \\
\multicolumn{2}{l}{\textit{Terms} $T$} & 14 & 630 & 1085 & 6891 & 2950 & 24262 & 16169 \\[0.4ex]

\midrule

JW & Canonical & $\underline{4.000}$ & 12.000 & 14.000 & 18.000 & 20.000 & 28.000 & 30.000 \\
 & QAP & $\underline{4.000}$ & 10.000 & 12.000 & 18.000 & 18.000 & 28.000 & 29.000 \\
 & Random & 4.000 & 12.000 & 14.000 & 18.000 & 20.000 & 28.000 & 30.000 \\[-0.6ex]
 & & \stdval{0.000} & \stdval{0.000} & \stdval{0.000} & \stdval{0.000} & \stdval{0.000} & \stdval{0.000} & \stdval{0.000} \\[0.8pt]
\midrule

BK & Canonical & $\underline{4.000}$ & 10.000 & 10.000 & $\underline{12.000}$ & 13.000 & 14.000 & 14.000 \\
 & QAP & $\underline{4.000}$ & 8.000 & 10.000 & $\underline{12.000}$ & 13.000 & 14.000 & 14.000 \\
 & Random & 4.000 & 10.000 & 10.000 & 12.000 & 13.000 & 14.000 & 14.000 \\[-0.6ex]
 & & \stdval{0.000} & \stdval{0.000} & \stdval{0.000} & \stdval{0.000} & \stdval{0.000} & \stdval{0.000} & \stdval{0.000} \\[0.8pt]
\midrule

Parity & Canonical & $\underline{4.000}$ & 12.000 & 14.000 & 18.000 & 20.000 & 28.000 & 30.000 \\
 & QAP & $\underline{4.000}$ & 10.000 & 12.000 & 18.000 & 20.000 & 28.000 & 29.000 \\
 & Random & 4.000 & 12.000 & 14.000 & 18.000 & 20.000 & 28.000 & 30.000 \\[-0.6ex]
 & & \stdval{0.000} & \stdval{0.000} & \stdval{0.000} & \stdval{0.000} & \stdval{0.000} & \stdval{0.000} & \stdval{0.000} \\[0.8pt]
\midrule

TT & Canonical & $\underline{4.000}$ & 8.000 & $\underline{9.000}$ & $\mathbf{10.000}$ & $\mathbf{10.000}$ & $\mathbf{11.000}$ & $\mathbf{11.000}$ \\
 & QAP & $\underline{4.000}$ & 8.000 & $\underline{9.000}$ & $\mathbf{10.000}$ & $\mathbf{10.000}$ & $\mathbf{11.000}$ & $\mathbf{11.000}$ \\
 & Random & 4.000 & 8.000 & 9.000 & 10.000 & 10.000 & 11.000 & 11.000 \\[-0.6ex]
 & & \stdval{0.000} & \stdval{0.000} & \stdval{0.000} & \stdval{0.000} & \stdval{0.000} & \stdval{0.000} & \stdval{0.000} \\[0.8pt]
\midrule

HATT & Canonical & $\underline{4.000}$ & $\underline{7.000}$ & $\mathbf{8.000}$ & $\mathbf{10.000}$ & $\underline{11.000}$ & $\underline{12.000}$ & $\mathbf{11.000}$ \\
\midrule

SIC & Canonical & $\mathbf{3.000}$ & 8.000 & $\mathbf{8.000}$ & $\mathbf{10.000}$ & $\mathbf{10.000}$ & $\mathbf{11.000}$ & $\underline{13.000}$ \\
 & QAP & $\mathbf{3.000}$ & $\mathbf{6.000}$ & $\mathbf{8.000}$ & $\mathbf{10.000}$ & $\mathbf{10.000}$ & 13.000 & $\mathbf{11.000}$ \\

\midrule

\multicolumn{2}{l}{\textit{SIC reduction} (\%)} & 25.0 & 14.3 & 0.0 & 0.0 & 0.0 & 0.0 & 0.0 \\

\bottomrule
\end{tabular}
\end{adjustbox}

\endgroup
\end{table*}

\begin{table*}[htbp]
\caption{Comparison of mappings for 6-31G molecules using mean Pauli weight.}
\label{tab:molecular_scaling_631g_mean_pauli_weight}

\begingroup
\setlength{\tabcolsep}{4pt}
\renewcommand{\arraystretch}{1.0}

\centering
\tablebodyfont
\begin{adjustbox}{max width=\linewidth}
\begin{tabular}{llrrrrrrr}
\toprule

Mapping & Enumeration & \multicolumn{7}{c}{Molecule (6-31G)} \\[-0.3ex]
\cmidrule(lr){3-9}
 & & H$_2$ & LiH & H$_2$O & CH$_4$ & O$_2$ & NaF & CO$_2$ \\[0.4ex]

\midrule

\multicolumn{2}{l}{\textit{Modes} $N$} & 8 & 22 & 26 & 34 & 36 & 44 & 54 \\
\multicolumn{2}{l}{\textit{Terms} $T$} & 184 & 8757 & 12731 & 103763 & 34654 & 156978 & 183029 \\[0.4ex]

\midrule

JW & Canonical & 3.957 & 8.436 & 9.666 & 11.745 & 12.506 & 14.859 & 17.756 \\
 & QAP & $\underline{3.913}$ & 8.183 & 9.286 & 11.878 & 12.040 & 17.603 & 21.059 \\
 & Random & 4.539 & 10.415 & 11.821 & 15.545 & 16.175 & 19.446 & 23.450 \\[-0.6ex]
 & & \stdval{0.068} & \stdval{0.152} & \stdval{0.343} & \stdval{0.074} & \stdval{0.062} & \stdval{0.074} & \stdval{0.051} \\[0.8pt]
\midrule

BK & Canonical & 4.109 & 8.262 & 8.684 & 9.608 & 10.179 & 11.381 & 11.906 \\
 & QAP & 4.109 & 7.912 & 8.335 & 10.092 & 10.171 & 11.549 & 11.605 \\
 & Random & 4.539 & 8.460 & 9.135 & 10.288 & 10.603 & 11.680 & 12.573 \\[-0.6ex]
 & & \stdval{0.029} & \stdval{0.062} & \stdval{0.093} & \stdval{0.014} & \stdval{0.011} & \stdval{0.022} & \stdval{0.016} \\[0.8pt]
\midrule

Parity & Canonical & 4.087 & 8.564 & 9.786 & 11.803 & 12.563 & 14.910 & 17.797 \\
 & QAP & 4.043 & 8.284 & 9.380 & 11.914 & 12.097 & 15.820 & 21.091 \\
 & Random & 4.600 & 10.502 & 11.902 & 15.559 & 16.199 & 19.470 & 23.471 \\[-0.6ex]
 & & \stdval{0.073} & \stdval{0.162} & \stdval{0.349} & \stdval{0.075} & \stdval{0.063} & \stdval{0.074} & \stdval{0.050} \\[0.8pt]
\midrule

TT & Canonical & 4.533 & 7.490 & 8.242 & 8.988 & 9.255 & 10.066 & 10.703 \\
 & QAP & 4.337 & 7.401 & 7.698 & 8.922 & 8.991 & $\underline{10.043}$ & $\underline{10.555}$ \\
 & Random & 4.578 & 7.666 & 8.179 & 9.300 & 9.469 & 10.164 & 10.856 \\[-0.6ex]
 & & \stdval{0.063} & \stdval{0.079} & \stdval{0.084} & \stdval{0.019} & \stdval{0.023} & \stdval{0.017} & \stdval{0.009} \\[0.8pt]
\midrule

HATT & Canonical & 4.174 & $\underline{7.032}$ & $\mathbf{7.119}$ & \textemdash & \textemdash & \textemdash & \textemdash \\
\midrule

SIC & Canonical & 3.935 & $\mathbf{6.857}$ & 7.325 & $\mathbf{8.518}$ & $\underline{8.691}$ & $\mathbf{9.506}$ & $\mathbf{10.435}$ \\
 & QAP & $\mathbf{3.707}$ & 7.079 & $\underline{7.320}$ & $\underline{8.850}$ & $\mathbf{8.491}$ & 10.539 & 11.381 \\

\midrule

\multicolumn{2}{l}{\textit{SIC reduction} (\%)} & 5.3 & 2.5 & -2.8 & 4.5 & 5.6 & 5.3 & 1.1 \\

\bottomrule
\end{tabular}
\end{adjustbox}

\endgroup
\end{table*}
\begin{table*}[htbp]
\caption{Comparison of mappings for 6-31G molecules using coefficient-weighted mean Pauli weight.}
\label{tab:molecular_scaling_631g_coefficient_weighted_mean_pauli_weight}

\begingroup
\setlength{\tabcolsep}{4pt}
\renewcommand{\arraystretch}{1.0}

\centering
\tablebodyfont
\begin{adjustbox}{max width=\linewidth}
\begin{tabular}{llrrrrrrr}
\toprule

Mapping & Enumeration & \multicolumn{7}{c}{Molecule (6-31G)} \\[-0.3ex]
\cmidrule(lr){3-9}
 & & H$_2$ & LiH & H$_2$O & CH$_4$ & O$_2$ & NaF & CO$_2$ \\[0.4ex]

\midrule

\multicolumn{2}{l}{\textit{Modes} $N$} & 8 & 22 & 26 & 34 & 36 & 44 & 54 \\
\multicolumn{2}{l}{\textit{Terms} $T$} & 184 & 8757 & 12731 & 103763 & 34654 & 156978 & 183029 \\[0.4ex]

\midrule

JW & Canonical & $\underline{2.269}$ & 3.566 & 5.200 & 7.379 & 6.539 & 5.517 & 9.799 \\
 & QAP & $\mathbf{2.120}$ & $\underline{3.015}$ & 4.339 & 7.038 & 5.351 & 4.860 & 9.100 \\
 & Random & 2.471 & 4.485 & 6.599 & 10.240 & 9.824 & 8.209 & 15.511 \\[-0.6ex]
 & & \stdval{0.073} & \stdval{0.174} & \stdval{0.490} & \stdval{0.166} & \stdval{0.253} & \stdval{0.368} & \stdval{0.318} \\[0.8pt]
\midrule

BK & Canonical & 3.168 & 4.355 & 5.376 & 6.739 & 6.317 & 5.315 & 7.684 \\
 & QAP & 2.998 & 3.670 & 4.750 & 6.516 & 5.647 & 4.641 & 6.692 \\
 & Random & 3.130 & 4.487 & 5.760 & 7.328 & 7.180 & 5.671 & 8.981 \\[-0.6ex]
 & & \stdval{0.098} & \stdval{0.092} & \stdval{0.058} & \stdval{0.056} & \stdval{0.083} & \stdval{0.181} & \stdval{0.044} \\[0.8pt]
\midrule

Parity & Canonical & 3.013 & 4.530 & 5.958 & 8.024 & 7.213 & 6.407 & 10.428 \\
 & QAP & 2.893 & 3.936 & 5.083 & 7.642 & 6.073 & 5.292 & 9.741 \\
 & Random & 3.187 & 5.440 & 7.431 & 10.883 & 10.534 & 9.173 & 16.160 \\[-0.6ex]
 & & \stdval{0.073} & \stdval{0.169} & \stdval{0.504} & \stdval{0.165} & \stdval{0.258} & \stdval{0.373} & \stdval{0.316} \\[0.8pt]
\midrule

TT & Canonical & 2.897 & 3.971 & 5.237 & 6.327 & 5.978 & 4.913 & 7.167 \\
 & QAP & 2.777 & 3.718 & 4.453 & 5.899 & 5.243 & $\underline{4.148}$ & $\underline{6.549}$ \\
 & Random & 2.907 & 4.097 & 5.349 & 6.627 & 6.505 & 5.387 & 7.881 \\[-0.6ex]
 & & \stdval{0.113} & \stdval{0.070} & \stdval{0.216} & \stdval{0.082} & \stdval{0.183} & \stdval{0.227} & \stdval{0.098} \\[0.8pt]
\midrule

HATT & Canonical & 2.669 & 3.682 & $\underline{4.220}$ & \textemdash & \textemdash & \textemdash & \textemdash \\
\midrule

SIC & Canonical & $\underline{2.269}$ & 3.353 & 4.365 & $\mathbf{5.782}$ & $\underline{5.223}$ & 4.172 & 6.582 \\
 & QAP & $\mathbf{2.120}$ & $\mathbf{2.972}$ & $\mathbf{4.000}$ & $\underline{5.847}$ & $\mathbf{4.622}$ & $\mathbf{4.056}$ & $\mathbf{6.527}$ \\

\midrule

\multicolumn{2}{l}{\textit{SIC reduction} (\%)} & 0.0 & 1.4 & 5.2 & 2.0 & 11.8 & 2.2 & 0.3 \\

\bottomrule
\end{tabular}
\end{adjustbox}

\endgroup
\end{table*}
\begin{table*}[htbp]
\caption{Comparison of mappings for 6-31G molecules using maximum Pauli weight.}
\label{tab:molecular_scaling_631g_max_pauli_weight}

\begingroup
\setlength{\tabcolsep}{4pt}
\renewcommand{\arraystretch}{1.0}

\centering
\tablebodyfont
\begin{adjustbox}{max width=\linewidth}
\begin{tabular}{llrrrrrrr}
\toprule

Mapping & Enumeration & \multicolumn{7}{c}{Molecule (6-31G)} \\[-0.3ex]
\cmidrule(lr){3-9}
 & & H$_2$ & LiH & H$_2$O & CH$_4$ & O$_2$ & NaF & CO$_2$ \\[0.4ex]

\midrule

\multicolumn{2}{l}{\textit{Modes} $N$} & 8 & 22 & 26 & 34 & 36 & 44 & 54 \\
\multicolumn{2}{l}{\textit{Terms} $T$} & 184 & 8757 & 12731 & 103763 & 34654 & 156978 & 183029 \\[0.4ex]

\midrule

JW & Canonical & 8.000 & 22.000 & 26.000 & 34.000 & 36.000 & 44.000 & 54.000 \\
 & QAP & 8.000 & 21.000 & 24.000 & 34.000 & 36.000 & 44.000 & 54.000 \\
 & Random & 8.000 & 22.000 & 26.000 & 34.000 & 36.000 & 44.000 & 54.000 \\[-0.6ex]
 & & \stdval{0.000} & \stdval{0.000} & \stdval{0.000} & \stdval{0.000} & \stdval{0.000} & \stdval{0.000} & \stdval{0.000} \\[0.8pt]
\midrule

BK & Canonical & $\underline{7.000}$ & 13.000 & $\underline{14.000}$ & $\underline{15.000}$ & 16.000 & 17.000 & 18.000 \\
 & QAP & $\underline{7.000}$ & 13.000 & $\underline{14.000}$ & $\underline{15.000}$ & 16.000 & 17.000 & 18.000 \\
 & Random & 7.000 & 13.000 & $\underline{14.000}$ & $\underline{15.000}$ & 16.000 & 17.000 & 18.000 \\[-0.6ex]
 & & \stdval{0.000} & \stdval{0.000} & \stdval{0.000} & \stdval{0.000} & \stdval{0.000} & \stdval{0.000} & \stdval{0.000} \\[0.8pt]
\midrule

Parity & Canonical & 8.000 & 22.000 & 26.000 & 34.000 & 36.000 & 44.000 & 54.000 \\
 & QAP & 8.000 & 21.000 & 24.000 & 34.000 & 36.000 & 44.000 & 54.000 \\
 & Random & 8.000 & 22.000 & 26.000 & 34.000 & 36.000 & 44.000 & 54.000 \\[-0.6ex]
 & & \stdval{0.000} & \stdval{0.000} & \stdval{0.000} & \stdval{0.000} & \stdval{0.000} & \stdval{0.000} & \stdval{0.000} \\[0.8pt]
\midrule

TT & Canonical & $\underline{7.000}$ & $\mathbf{10.000}$ & $\mathbf{11.000}$ & $\mathbf{12.000}$ & $\mathbf{12.000}$ & $\mathbf{13.000}$ & $\mathbf{14.000}$ \\
 & QAP & $\underline{7.000}$ & $\mathbf{10.000}$ & $\mathbf{11.000}$ & $\mathbf{12.000}$ & $\mathbf{12.000}$ & $\mathbf{13.000}$ & $\mathbf{14.000}$ \\
 & Random & 7.000 & 10.000 & 11.000 & 12.000 & 12.000 & 13.000 & 14.000 \\[-0.6ex]
 & & \stdval{0.000} & \stdval{0.000} & \stdval{0.000} & \stdval{0.000} & \stdval{0.000} & \stdval{0.000} & \stdval{0.000} \\[0.8pt]
\midrule

HATT & Canonical & $\mathbf{6.000}$ & $\underline{11.000}$ & $\mathbf{11.000}$ & \textemdash & \textemdash & \textemdash & \textemdash \\
\midrule

SIC & Canonical & $\mathbf{6.000}$ & $\mathbf{10.000}$ & $\mathbf{11.000}$ & $\mathbf{12.000}$ & $\underline{14.000}$ & $\mathbf{13.000}$ & $\mathbf{14.000}$ \\
 & QAP & $\mathbf{6.000}$ & 12.000 & $\mathbf{11.000}$ & $\mathbf{12.000}$ & $\mathbf{12.000}$ & $\underline{15.000}$ & $\underline{17.000}$ \\

\midrule

\multicolumn{2}{l}{\textit{SIC reduction} (\%)} & 0.0 & 0.0 & 0.0 & 0.0 & 0.0 & 0.0 & 0.0 \\

\bottomrule
\end{tabular}
\end{adjustbox}

\endgroup
\end{table*}

\begin{table*}[htbp]
\caption{
    Complete hardware-aware Trotter results on the grid coupling graph
    for the Fermi--Hubbard benchmark instances.
    $C_{\mathrm{MST}}$ denotes the unweighted total MST surrogate.
    Raw and compiled CX counts and two-qubit depths are reported before
    and after the fixed Qiskit transpilation procedure, respectively.
    Best and second-best values within each instance are indicated by
    boldface and underlining, respectively.
    A dash denotes an unavailable result.
}
\label{tab:trotter_hubbard_grid_full}

\begingroup
\setlength{\tabcolsep}{4pt}
\renewcommand{\arraystretch}{1.0}

\centering
\tablebodyfont
\begin{adjustbox}{max width=\linewidth}
\begin{tabular}{llrrrrr}
\toprule

Instance
& Mapping
& $C_{\mathrm{MST}}$
& Raw CX
& Comp.\ CX
& Raw $D_{2q}$
& Comp.\ $D_{2q}$
\\

\midrule

FH $5\times5$
& JW
& \underline{1970}
& \underline{1970}
& \underline{1654}
& \textbf{499}
& \textbf{433}
\\
& BK
& 3742
& 3674
& 3314
& 1871
& 1760
\\
& Parity
& 2534
& 2534
& 2248
& 834
& 695
\\
& TT
& 5300
& 5116
& 4386
& 2813
& 2553
\\
& HATT
& 6648
& 6328
& 5358
& 3908
& 3572
\\
& Bonsai--hom.
& 2828
& 2828
& 2764
& 1480
& 1455
\\
& Bonsai--het.
& 2712
& 2712
& 2644
& 1565
& 1544
\\
& SIC--MST
& \textbf{1746}
& \textbf{1763}
& \textbf{1500}
& \underline{573.5}
& \underline{463}
\\

\midrule

FH $10\times10$
& JW
& \underline{16040}
& \underline{16040}
& \underline{12180}
& \textbf{1853}
& \textbf{1502}
\\
& BK
& 29068
& 28192
& 21556
& 12649
& 10805
\\
& Parity
& 18256
& 18256
& 14712
& \underline{2358}
& 1932
\\
& TT
& 52876
& 51300
& 42280
& 25552
& 23423
\\
& HATT
& --
& --
& --
& --
& --
\\
& Bonsai--hom.
& 21336
& 21336
& 21072
& 9051
& 9018
\\
& Bonsai--het.
& 21562
& 21562
& 21310
& 10082
& 10043
\\
& SIC--MST
& \textbf{12600}
& \textbf{12600}
& \textbf{9670}
& 2500.5
& \underline{1901}
\\

\bottomrule
\end{tabular}
\end{adjustbox}

\endgroup
\end{table*}
\begin{table*}[htbp]
\caption{
    Complete hardware-aware Trotter results on the heavy-hex coupling
    graph for the Fermi--Hubbard benchmark instances.
    $C_{\mathrm{MST}}$ denotes the unweighted total MST surrogate.
    Raw and compiled CX counts and two-qubit depths are reported before
    and after the fixed Qiskit transpilation procedure, respectively.
    Best and second-best values within each instance are indicated by
    boldface and underlining, respectively.
    A dash denotes an unavailable result.
}
\label{tab:trotter_hubbard_heavy_hex_full}

\begingroup
\setlength{\tabcolsep}{4pt}
\renewcommand{\arraystretch}{1.0}

\centering
\tablebodyfont
\begin{adjustbox}{max width=\linewidth}
\begin{tabular}{llrrrrr}
\toprule

Instance
& Mapping
& $C_{\mathrm{MST}}$
& Raw CX
& Comp.\ CX
& Raw $D_{2q}$
& Comp.\ $D_{2q}$
\\

\midrule

FH $5\times5$
& JW
& 6758
& 6598
& 5780
& 4054
& 3800
\\
& BK
& 8522
& 8218
& 7430
& 4719
& 4445
\\
& Parity
& 8014
& 7746
& 7158
& 4656
& 4456
\\
& TT
& 8000
& 7620
& 6564
& 4163
& 3832
\\
& HATT
& 8776
& 8336
& 6984
& 5082
& 4472
\\
& Bonsai--hom.
& 3372
& 3372
& 3316
& 2026
& 2017
\\
& Bonsai--het.
& \underline{3354}
& \underline{3354}
& \underline{3300}
& \underline{1874}
& \underline{1868}
\\
& SIC--MST
& \textbf{2882}
& \textbf{3279}
& \textbf{2868}
& \textbf{1602.5}
& \textbf{1505.5}
\\

\midrule

FH $10\times10$
& JW
& 64624
& 63400
& 50446
& 30603
& 27677
\\
& BK
& 81432
& 78796
& 69410
& 40908
& 38592
\\
& Parity
& 73348
& 71584
& 62212
& 38867
& 36660
\\
& TT
& 80536
& 76396
& 65840
& 38191
& 34856
\\
& HATT
& --
& --
& --
& --
& --
\\
& Bonsai--hom.
& 28042
& \underline{28042}
& 27866
& 13916
& 13888
\\
& Bonsai--het.
& \underline{27106}
& \textbf{27106}
& \underline{26876}
& \underline{12902}
& \underline{12872}
\\
& SIC--MST
& \textbf{26110}
& 28070
& \textbf{23115}
& \textbf{10409}
& \textbf{9604}
\\

\bottomrule
\end{tabular}
\end{adjustbox}

\endgroup
\end{table*}
\begin{table*}[htbp]
\caption{
    Complete hardware-aware Trotter results on the grid coupling graph
    for the molecular STO-3G benchmark instances.
    $C_{\mathrm{MST}}$ denotes the unweighted total MST surrogate.
    Raw and compiled CX counts and two-qubit depths are reported before
    and after the fixed Qiskit transpilation procedure, respectively.
    Best and second-best values within each instance are indicated
    by boldface and underlining, respectively.
}
\label{tab:trotter_molecular_grid_full}

\begingroup
\setlength{\tabcolsep}{4pt}
\renewcommand{\arraystretch}{1.0}

\centering
\tablebodyfont
\begin{adjustbox}{max width=\linewidth}
\begin{tabular}{llrrrrr}
\toprule

Instance
& Mapping
& $C_{\mathrm{MST}}$
& Raw CX
& Comp.\ CX
& Raw $D_{2q}$
& Comp.\ $D_{2q}$
\\

\midrule

H$_2$
& JW
& 44 & 236 & 236 & 234 & 234
\\
& BK
& 52 & 266 & 228 & 250 & 212
\\
& Parity
& 52 & 266 & 216 & 247 & \underline{200}
\\
& TT
& 52 & 280 & 268 & 279 & 267
\\
& HATT
& 44 & 236 & 236 & 234 & 234
\\
& Bonsai--hom.
& \underline{36} & \underline{218} & \underline{210} & 212 & 204
\\
& Bonsai--het.
& 40 & \textbf{214} & 212 & \underline{208} & 206
\\
& SIC
& \textbf{28} & 224 & \textbf{187}
& \textbf{202} & \textbf{178.5}
\\

\midrule

LiH
& JW
& 6684 & 42340 & \underline{34754} & 32751 & \underline{29802}
\\
& BK
& 8424 & 52510 & 46740 & 41040 & 38449
\\
& Parity
& \underline{6632} & \underline{41552} & 37180
& \underline{32215} & 29911
\\
& TT
& 9012 & 56900 & 46962 & 43329 & 39168
\\
& HATT
& 6828 & 42136 & 35010 & 35239 & 32012
\\
& Bonsai--hom.
& 7040 & 44424 & 40436 & 35004 & 33454
\\
& Bonsai--het.
& 7004 & 44500 & 38914 & 35807 & 33742
\\
& SIC
& \textbf{5832} & \textbf{36017} & \textbf{31807}
& \textbf{29213.5} & \textbf{27487}
\\

\midrule

H$_2$O
& JW
& \underline{13054} & \underline{92752} & \textbf{74472}
& \underline{74002} & \underline{66539}
\\
& BK
& 16292 & 111212 & 98334 & 83817 & 79630
\\
& Parity
& 13312 & 94104 & 85374 & 74148 & 69382
\\
& TT
& 18106 & 127232 & 103584 & 95323 & 89474
\\
& HATT
& 14026 & 95908 & 82250 & 78055 & 71810
\\
& Bonsai--hom.
& 14086 & 103232 & 90734 & 75892 & 72647
\\
& Bonsai--het.
& 13910 & 101622 & 87236 & 74850 & 70825
\\
& SIC
& \textbf{11734} & \textbf{81440} & \underline{74612}
& \textbf{68811.5} & \textbf{65906.5}
\\

\midrule

CH$_4$
& JW
& \underline{100578} & \underline{864332} & \textbf{708984}
& \underline{703853} & \textbf{641513}
\\
& BK
& 126000 & 1044890 & 916150 & 785080 & 744452
\\
& Parity
& 103630 & 884126 & 797432 & 705293 & 664341
\\
& TT
& 153294 & 1298536 & 1005930 & 929139 & 845558
\\
& HATT
& 151872 & 1330606 & 1030650 & 947128 & 852034
\\
& Bonsai--hom.
& 108486 & 1009248 & 876820 & 733346 & 692500
\\
& Bonsai--het.
& 106680 & 990110 & 838056 & 713119 & 672329
\\
& SIC
& \textbf{92878} & \textbf{804446} & \underline{727814}
& \textbf{678557.5} & \underline{645379}
\\

\bottomrule
\end{tabular}
\end{adjustbox}

\endgroup
\end{table*}
\begin{table*}[htbp]
\caption{
    Complete hardware-aware Trotter results on the heavy-hex coupling
    graph for the molecular STO-3G benchmark instances.
    $C_{\mathrm{MST}}$ denotes the unweighted total MST surrogate.
    Raw and compiled CX counts and two-qubit depths are reported before
    and after the fixed Qiskit transpilation procedure, respectively.
    Best and second-best values within each instance are indicated
    by boldface and underlining, respectively.
}
\label{tab:trotter_molecular_heavy_hex_full}

\begingroup
\setlength{\tabcolsep}{4pt}
\renewcommand{\arraystretch}{1.0}

\centering
\tablebodyfont
\begin{adjustbox}{max width=\linewidth}
\begin{tabular}{llrrrrr}
\toprule

Instance
& Mapping
& $C_{\mathrm{MST}}$
& Raw CX
& Comp.\ CX
& Raw $D_{2q}$
& Comp.\ $D_{2q}$
\\

\midrule

H$_2$
& JW
& \underline{52} & \underline{260} & \underline{260} & 257 & 257
\\
& BK
& \underline{52} & 286 & \underline{260} & 266 & \underline{248}
\\
& Parity
& 60 & 350 & 320 & 327 & 307
\\
& TT
& 56 & 292 & 282 & 289 & 279
\\
& HATT
& \underline{52} & \underline{260} & \underline{260}
& \underline{255} & 255
\\
& Bonsai--hom.
& 76 & 390 & 362 & 360 & 340
\\
& Bonsai--het.
& 60 & 302 & 296 & 295 & 291
\\
& SIC
& \textbf{36} & \textbf{192} & \textbf{168}
& \textbf{183.5} & \textbf{161}
\\

\midrule

LiH
& JW
& 13340 & 82204 & 64532 & 60555 & 53517
\\
& BK
& 13192 & 77922 & 65614 & 61147 & 55198
\\
& Parity
& 13380 & 80004 & 70566 & 56948 & 52710
\\
& TT
& 11328 & 67552 & 56508 & 51004 & 45911
\\
& HATT
& 9588 & 56464 & 47606 & 45140 & 40647
\\
& Bonsai--hom.
& 9476 & 58060 & 51296 & 44910 & 42234
\\
& Bonsai--het.
& \underline{9124} & \underline{56072} & \underline{46872}
& \textbf{42880} & \underline{39442}
\\
& SIC
& \textbf{8916} & \textbf{55222} & \textbf{46229}
& \underline{43027.5} & \textbf{39129.5}
\\

\midrule

H$_2$O
& JW
& 27554 & 189168 & 141738 & 130961 & 115049
\\
& BK
& 27992 & 185440 & 148228 & 130620 & 116073
\\
& Parity
& 27404 & 186664 & 162008 & 129006 & 119985
\\
& TT
& 23238 & 159544 & 127444 & 110349 & 98881
\\
& HATT
& 20426 & 139856 & 109808 & 100227 & 88806
\\
& Bonsai--hom.
& 17742 & 125354 & 106640 & 89057 & 84356
\\
& Bonsai--het.
& \underline{17256} & \underline{121700} & \underline{100014}
& \underline{87113} & \underline{81081}
\\
& SIC
& \textbf{15904} & \textbf{112368} & \textbf{94781}
& \textbf{82599} & \textbf{76980.5}
\\

\midrule

CH$_4$
& JW
& 222762 & 1828644 & 1248006 & 1228086 & 1035811
\\
& BK
& 204848 & 1725170 & 1353380 & 1170788 & 1050074
\\
& Parity
& 217606 & 1773554 & 1475794 & 1159027 & 1079449
\\
& TT
& 193854 & 1667788 & 1323750 & 1108529 & 1005317
\\
& HATT
& 185440 & 1599878 & 1228022 & 1059887 & 937883
\\
& Bonsai--hom.
& 133478 & 1213014 & 1045634 & 907970 & 849912
\\
& Bonsai--het.
& \underline{130922} & \underline{1183184} & \underline{981158}
& \underline{895789} & \underline{828797}
\\
& SIC
& \textbf{125628} & \textbf{1132250} & \textbf{929972}
& \textbf{857152} & \textbf{781696}
\\

\bottomrule
\end{tabular}
\end{adjustbox}

\endgroup
\end{table*}

\clearpage
\end{appendices}

\bibliography{f2q-v5-embedded-references}

\end{document}